\documentclass{article}
\usepackage{iclr2027_conference,times}
\usepackage[T1]{fontenc}
\usepackage{iftex}
\ifPDFTeX
\usepackage[utf8]{inputenc}
\fi
\usepackage{amsmath,amssymb,mathtools,amsthm}
\newtheorem{theorem}{Theorem}
\newtheorem{proposition}{Proposition}
\usepackage{microtype,ragged2e,xurl}
\usepackage{graphicx,booktabs,longtable,array,calc,placeins,float,needspace}
\usepackage{colortbl}
\usepackage[skins,breakable]{tcolorbox}

\definecolor{DepthBestBlue}{HTML}{C8E9F7}
\newcommand{\PaperTableStyle}{%
  \setlength{\tabcolsep}{4pt}%
  \renewcommand{\arraystretch}{1.10}%
  \setlength{\LTleft}{0pt}%
  \setlength{\LTright}{0pt}%
  \setlength{\LTcapwidth}{\linewidth}%
}
\usepackage{etoc} %
\providecommand{\etocsetlinestyle}{\etocsetstyle}
\usepackage{hyperref,url}
\hypersetup{hidelinks,pdfauthor={Runpu Wang, Zongxi Li, Haoran Xie},pdftitle={TRIM: Training-Free Retrieval from Intermediate Model States}}
\newcommand{\AttentionSquared}{\texorpdfstring{Attention\textsuperscript{2}}{Attention2}}

\ifPDFTeX
\DeclareUnicodeCharacter{2212}{\ensuremath{-}}
\DeclareUnicodeCharacter{00D7}{\ensuremath{\times}}
\DeclareUnicodeCharacter{2264}{\ensuremath{\le}}
\DeclareUnicodeCharacter{2265}{\ensuremath{\ge}}
\DeclareUnicodeCharacter{03B1}{\ensuremath{\alpha}}
\DeclareUnicodeCharacter{03BC}{\ensuremath{\mu}}
\DeclareUnicodeCharacter{2192}{\ensuremath{\to}}
\fi
\title{TRIM: Training-Free Retrieval from \\Intermediate Model States}
\author{Runpu Wang\qquad Zongxi Li\qquad Haoran Xie\\
\normalfont Lingnan University, Hong Kong}
\iclrfinalcopy
\begin{document}
\etocdepthtag.toc{main}
\ifXeTeX\fi
\raggedbottom
\maketitle
\pagestyle{plain}

\begin{abstract}

Intermediate layers of LLMs often perform surprisingly poorly in dense retrieval when read out as a single vector, raising a fundamental question: do these layers lack retrieval-relevant information, or is the information present but not yet accessible to the native representation? We introduce training-free retrieval from intermediate model states (TRIM), a framework combining theoretical analysis and retrieval interventions to investigate this question without training or modifying the underlying model. First, we bypass single-vector pooling and perform token-level matching on shallow states. Surprisingly, even very shallow layers recover substantial retrieval performance despite near-zero performance with the native readout, revealing that retrieval-relevant evidence is already present but remains distributed across tokens. We then ask whether this evidence can be recovered into a single vector. Re-aggregating token states using the model's own attention substantially improves retrieval at middle depths, showing that insufficient aggregation is a major bottleneck. Finally, we find that the remaining gap can be largely explained by the geometry of the resulting embedding space: a training-free geometric calibration increasingly recovers retrieval quality at deeper layers. Together, these results reveal a depth-dependent transition in intermediate representations, i.e., from distributed retrieval evidence, to incomplete aggregation, to geometric mismatch. Building on this observation, we introduce a fully training-free early-exit retrieval pipeline that combines attention-based readout with geometric calibration. Without updating the backbone or using relevance labels, it retains 91.6\% of full-depth nDCG@10 across seven datasets while reducing query encoding time by 26.8–30.5\% in our timed setting. Our findings suggest that the poor retrieval performance of intermediate LLM states is not simply due to missing retrieval information, but to how that information is progressively aggregated and geometrically organized across depth.

\end{abstract}

\section{Introduction}\label{introduction}

Large language models (LLMs) are increasingly used for dense retrieval, where queries and documents are encoded into vectors and ranked by similarity \citep{dpr,e5mistral,qwen3}, but their retrieval quality comes with substantial encoding cost because every transformer block is executed before the final embedding is produced. Early exit offers a natural way to reduce this cost by using an intermediate layer as the retrieval representation \citep{deebert}. At full depth, Qwen3-Embedding-4B takes its embedding from the last non-padding token. %
When queries and documents both exit at layer 22 of 36, applying the same rule (\emph{native pooling}) retains 2.2\% of full-depth nDCG@10 on average across SciFact, NFCorpus and FiQA. %
Do these states lack matching information, or does the last-token readout miss evidence distributed across tokens? Even when pooling captures that evidence, the resulting vector may still rank documents poorly because of its geometry. Distinguishing these possibilities is important for both early exit and understanding how retrieval representations emerge across model depth.%

We approach this question through a sequence of training-free\footnote{Here, training-free means keeping the backbone frozen and using no gradient-based optimization or relevance labels. Geometric calibration fits a closed-form map on unlabeled anchors.} diagnostic probes, each designed to remove one possible bottleneck. We first examine whether retrieval-relevant evidence is already present in intermediate token states. To bypass the single-vector readout entirely, we apply token-level MaxSim matching directly to frozen intermediate states, following the late-interaction principle of ColBERT \citep{colbert}. At layer 8 of E5-Mistral-7B, token-level matching retains 74.0\% of full-depth nDCG@10 on the same three datasets, compared with 1.8\% for native pooling at that layer. Thus, weak dense retrieval at an intermediate layer does not imply that the layer lacks retrieval-relevant information. Instead, substantial matching evidence is already available, but remains distributed across token states rather than being effectively expressed by a single vector.

This leads to another important question of how to recover this evidence from native readout. We hypothesize that intermediate token states have not yet been aggregated in a way that preserves the information needed for retrieval. We therefore introduce \AttentionSquared{} Readout, a training-free readout that re-aggregates the token states using the model's own attention from its designated pooling position. %
For example, at layer 20 of E5-Mistral-7B, retention increases from 40.9\% with native pooling to 67.0\% with \AttentionSquared{} alone, and to 96.5\% when combined with geometric calibration. %
Across models, the attention-based readout is most beneficial at intermediate depths, where calibration alone leaves substantial retrieval quality unrecovered. These results suggest that aggregation, rather than information availability, is a major bottleneck in intermediate-layer retrieval.

Yet aggregation does not unfold the whole picture. As the exit approaches the final layer, the attention-based readout becomes less important, while geometric calibration becomes increasingly effective. %
At later exits, calibration alone can recover more than 90\% of full-depth retrieval performance and, in some cases, approach or exceed the full-depth reference. This depth-dependent behavior reveals a broader pattern that the bottleneck of retrieval changes with depth. %
At shallow depths, useful evidence is present but distributed across tokens; at intermediate depths, insufficient aggregation becomes a dominant obstacle; toward the final layer, the remaining discrepancy is increasingly a matter of scoring geometry. These effects may overlap across depths and architectures rather than follow universal boundaries, but together explain why native intermediate representations retrieve poorly. %

This perspective also reveals an important distinction between representation fidelity and retrieval utility. %
Although a natural strategy is to make an intermediate representation resemble its full-depth counterpart, retrieval depends on the relative ordering of document scores rather than reconstruction error. Indeed, our controlled experiments show that analytic scaling can improve retrieval while increasing anchor cosine reconstruction error in all twelve tested settings. %
This explains why small representation changes can alter rankings and why closer reconstruction need not improve retrieval. 
The above observations lead to a practical consequence: intermediate layers can be made useful for retrieval without retraining the model. We combine \AttentionSquared{} Readout with geometric calibration fitted offline on unlabeled anchors, yielding a training-free early-exit pipeline over a frozen backbone. The resulting query-side early exit can also operate directly against an existing full-depth document index, leaving stored document vectors untouched and eliminating collection-wide re-encoding. At layer 25 of Qwen3-Embedding-4B, our approach retains 91.6\% of full-depth nDCG@10 across seven datasets while reducing batch-one query encoding time by 26.8–30.5\% on an A800, including the additional readout, calibration, and normalization costs.

Our contributions are threefold. First, we introduce TRIM, a framework that combines three training-free methods with ranking analysis to study how retrieval evidence is aggregated and geometrically organized across model depth. Second, we demonstrate retrieval recovery across four embedding models, covering both early exit on queries and documents and query-only early exit with an unchanged full-depth index. Third, we explain why matching full-depth embeddings more closely need not improve retrieval, and derive a tight bound on query error for preserving document rankings in a fixed index.

\section{Related work}\label{related-work}
\paragraph{Depth-adaptive embeddings and early exit.}
Matryoshka Representation Learning \citep{mrl} trains nested embedding dimensions, and ESE \citep{ese} extends this adaptivity to depth, training shallow layers to express salient information. Early exits have also been trained for classification, generation and answer ranking \citep{deebert,layerskip,cascade}. Even without such training, intermediate layers can yield stronger text embeddings than the final layer \citep{layerbylayer}, and training-free Token Prepending (TP; \citealp{tp}) exits at a validation-selected intermediate layer. We instead study readout and scoring at a frozen retrieval embedder's early exits against shallow or existing full-depth indexes.

\paragraph{Pooling token evidence.}
E5-Mistral \citep{e5mistral}, GTE-Qwen2 \citep{gte} and Qwen3-Embedding \citep{qwen3} use a designated-position, full-depth single-vector readout. ColBERT and ColBERTv2 \citep{colbert,colbertv2} use token-level MaxSim; SMART \citep{smart2026} applies late interaction to frozen multimodal embedding models and examines different layers. Methods that keep one vector alter the input or information flow \citep{prompteol,echo,llm2vec,tp,kvembedding} or learn an attention-based pooler \citep{nvembed}. Training-free Ditto weights tokens by diagonal attention \citep{ditto}, hierarchical TP (HTP) uses mean pooling \citep{htp}, and AlignedWVA aggregates value vectors across layers using last-token attention and output projections \citep{alignedwva2026}. \AttentionSquared{} re-pools block-output states at the exit; TRIM compares this readout with token matching and geometric recovery, including fixed-index reuse. FastE \citep{faste} uses readout attention to select states for later layers; we use it for the exit representation.

\paragraph{Scoring geometry and index compatibility.}
Similarity also depends on geometry: anisotropic embedding spaces degrade sentence similarity, which contrastive learning can alleviate \citep{xu2023contrastive}, but the embedders we study apply this objective only at full depth. Index compatibility can be learned through shallow-query distillation against a fixed document encoder \citep{querydistill} or backward-compatible retrieval training \citep{l2r}; Drift-Adapter \citep{drift} instead fits paired-embedding adapters, including closed-form Procrustes, to map a new model's queries into a legacy index without retraining. Within one model, the Tuned Lens \citep{tunedlens} trains affine probes on intermediate states to predict the final-layer distribution. Our calibration instead maps a frozen embedder's exit to its own full-depth space using unlabeled anchors; we test this closed-form map alone and after re-pooling, and analyze ranking effects.

\section{TRIM: Diagnosing Intermediate-Layer Retrieval}
\label{sec:method}\label{retrieval-with-earlier-layers}
\begin{figure}[!t]\centering
\includegraphics[width=0.89\linewidth]{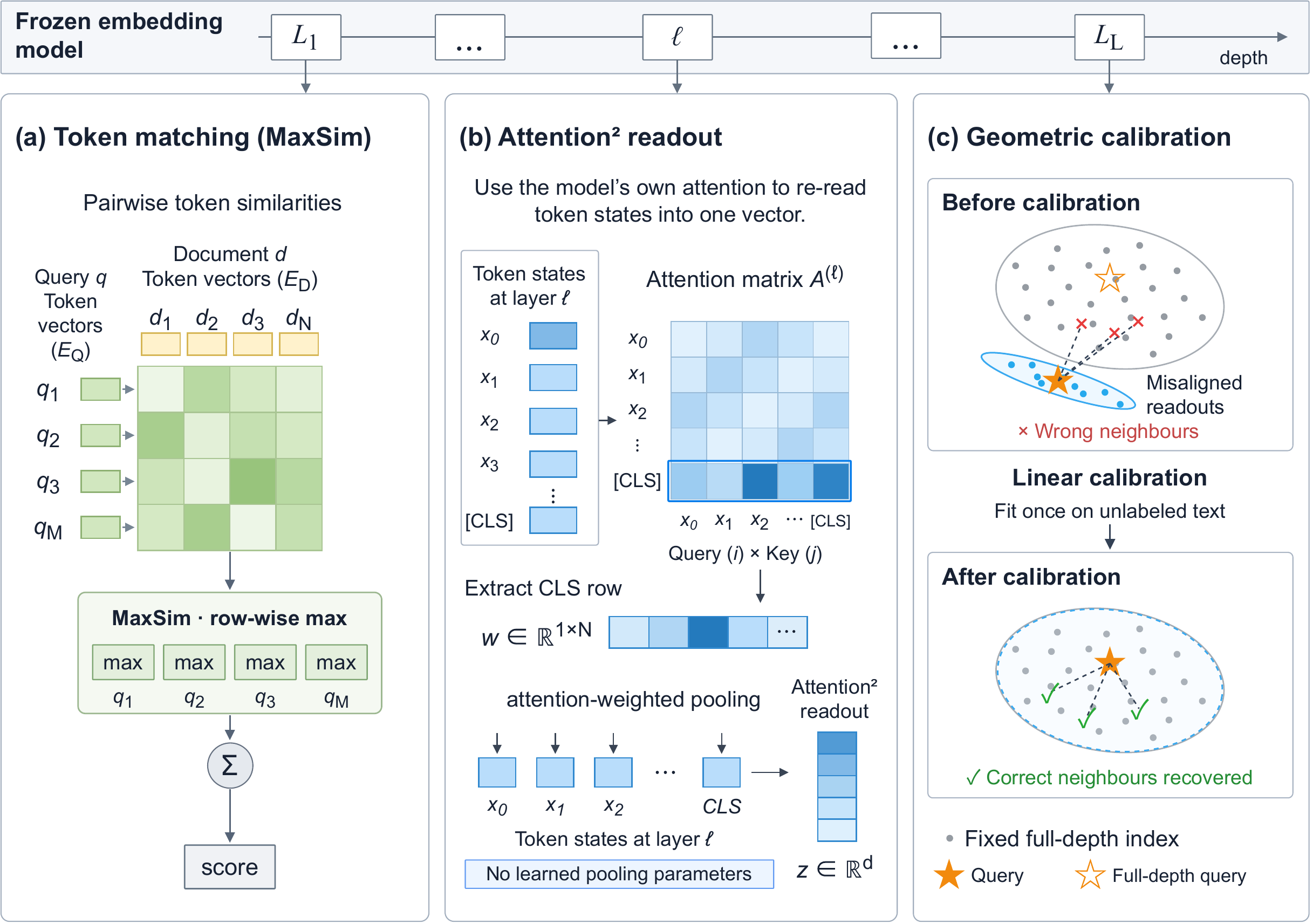}
\caption{\textbf{Retrieval from frozen intermediate states.} (a) MaxSim matches individual tokens. (b) \AttentionSquared{} pools block outputs using the highlighted attention row (CLS here). (c) Calibration aligns a pooled vector with the full-depth space and can follow (b). The illustrated depth ranges can overlap.}\label{fig:overview}
\end{figure}

In TRIM (training-free retrieval from intermediate model states), we hold the encoder fixed (Figure~\ref{fig:overview}). The exit $\ell$ is the last executed block of an $L$-block encoder. A readout converts the exit states into retrieval vectors. MaxSim matches tokens directly, \AttentionSquared{} pools block outputs into one vector, and calibration aligns pooled vectors with the full-depth space. We compare rebuilt and reused document indexes and derive conditions for preserving document order in a fixed index.

\subsection{Evidence availability: token matching with MaxSim}
\label{sec:token-matching}
Each query token finds its most similar document token. MaxSim sums these best inner products. Both sides exit at $\ell$. Let $q_i^{(\ell)}$ and $t_j^{(\ell)}$ be unit vectors at the scored query and document positions $I_q,I_d$. The score is
\begin{equation}
\label{eq:maxsim}
S_{\mathrm{token}}(q,d)
=\sum_{i\in I_q}\max_{j\in I_d}
\left\langle q_i^{(\ell)},t_j^{(\ell)}\right\rangle.
\end{equation}
For a convex combination of query tokens, the best inner product over document tokens is bounded above by the weighted sum of the query tokens' individual maxima (Appendix~\ref{token-matching-before-pooling}). Proposition~\ref{prop:fit} gives the best centered-score fit attainable by one query vector on a fixed dense index. Section~\ref{method:threshold} relates score errors to document order.

\subsection{Aggregation: \AttentionSquared{} Readout}
\label{method:a2r}
Can one vector recover the evidence exposed by token matching? The original readout takes the state at position $p$, the last non-padding token in Qwen and Mistral or CLS in BGE. This position can attend to the whole input. \AttentionSquared{} reuses its attention weights for a second aggregation, now over the same block's output states.

In head $h$ of block $\ell$, $a_{pj}^{(\ell,h)}$ weights key position $j$ from query position $p$. Averaging over $H$ heads gives $w_j=H^{-1}\sum_{h=1}^H a_{pj}^{(\ell,h)}$. For input $x$, we pool outputs $h_j^{(\ell)}$ over the valid positions $\mathcal V_\ell(p)$ visible to $p$ under the attention mask.
\begin{equation}
\label{eq:a2r}
u_\ell^{\mathrm{Attention}^2}(x)
=\operatorname{Normalize}\Bigl(\sum_{j\in\mathcal V_\ell(p)}w_j h_j^{(\ell)}\Bigr).
\end{equation}
This readout has no fitted parameters (Appendix~\ref{app:name}). We retain scaled dot-product attention and include the cost of recomputing row $p$ from query and key projections in our timing (Appendix~\ref{app:a2r-details}).

\subsection{Geometry: calibration of native pooling}
\label{method:calib}
To isolate the contribution of geometry, we hold the model's original pooling rule fixed. Encoding the same $n$ unlabeled texts at exit $\ell$ and at full depth gives paired rows of $X,Z$. Centering by their means $\mu_x,\mu_z$ gives $X_c,Z_c$. For exit dimension $d_x$, $S_{xx}=X_c^\top X_c/(n-1)$ and $S_{xz}=X_c^\top Z_c/(n-1)$, one ridge solve gives
\begin{equation}
\label{eq:ridge}
W=(S_{xx}+\lambda I)^{-1}S_{xz},\qquad
\lambda=0.01\max\bigl\{\operatorname{tr}(S_{xx})/d_x,\,10^{-8}\bigr\}.
\end{equation}
For exit readout $u_\ell(x)$, the scale $\hat\alpha$ is set by the centered energies of the full-depth and mapped anchors. Restoring the target mean and normalizing gives
\begin{equation}
\label{eq:calib}
f_\ell(x)=\operatorname{Normalize}\bigl(\hat\alpha\,W^\top(u_\ell(x)-\mu_x)+\mu_z\bigr),\qquad
\hat\alpha=\frac{\sqrt{\|Z_c\|_F^2/n}}{\sqrt{\operatorname{tr}(W^\top S_{xx}W)}}.
\end{equation}
Appendix~\ref{app:calib} gives the fit and scaling conventions. For \AttentionSquared{} we fit a separate map to its pooled vectors.

\paragraph{Why the scale changes rankings.}
Write $y=W^\top(u_\ell(x)-\mu_x)$ for the mapped, centered query and $m=\mu_z$. For a fixed document vector $d_j$, $\alpha>0$ and $\alpha y+m\ne0$,
\begin{equation}
\label{eq:scale-rank}
\bigl\langle\operatorname{Normalize}(\alpha y+m),d_j\bigr\rangle
=\frac{\alpha}{\|\alpha y+m\|}\bigl(y^\top d_j+\alpha^{-1}m^\top d_j\bigr).
\end{equation}
All documents share the positive prefactor. Scale controls the weight of the query-independent preference $m^\top d_j$ relative to $y^\top d_j$, so each pair can reverse order at most once (Proposition~\ref{prop:scale}). Retrieval can improve as anchor cosine error increases (Section~\ref{sec:scale-exp}).

\subsection{Retrieval settings and composition}
\label{method:modes}
Fix a single-vector readout and its optional calibration. For an intermediate exit $\ell<L$, let $v_\ell(x)$ be the resulting embedding of text $x$. At full depth, $v_L(x)$ denotes the model's original pooled embedding. Rebuilding uses the exit on both sides. Reuse keeps full-depth document vectors.
\begin{equation}\label{eq:modes}
S_{\mathrm{rebuild}}(q,d)=(v_\ell(q))^\top v_\ell(d),
\qquad
S_{\mathrm{reuse}}(q,d)=(v_\ell(q))^\top v_L(d).
\end{equation}
MaxSim requires a token index. In a rebuilt dense index, a shared map weights directions through $WW^\top$ in the centered inner product $(u_q-\mu_x)^\top WW^\top(u_d-\mu_x)$ before rescaling, mean restoration and normalization (Appendix~\ref{app:bilateral-theory}). Section~\ref{sec:composition} compares original pooling and \AttentionSquared{} with and without calibration at matched exits. Unlabeled anchors can select the calibrated readout offline at a fixed exit (Appendix~\ref{app:offline-selection}).

\subsection{Ranking stability under query approximation}
\label{method:threshold}\label{sec:theory}\label{what-the-methods-preserve-and-change}
In index reuse, document $D_j$ has stored vector $d_j=v_L(D_j)$. If the full-depth query $z=v_L(q)$ ranks $i$ above $j$, its margin is $\gamma_{ij}=z^\top(d_i-d_j)>0$. The exit query $v_\ell(q)=z+e$ preserves the order exactly when $\gamma_{ij}+e^\top(d_i-d_j)>0$. Query normalization and a common score shift preserve order. For $N$ document vectors with mean $\bar d$ and covariance $C_D$, $E_D(e)$ is the variance of the score shifts.
\begin{equation}
\label{eq:score-error-energy}
C_D=\frac{1}{N}\sum_{j=1}^{N}(d_j-\bar d)(d_j-\bar d)^\top,
\qquad
E_D(e)=e^\top C_D e.
\end{equation}
\begin{theorem}[Exact threshold for preserving specified orders]
\label{thm:threshold}
For a nonempty set $\mathcal P$ of positive-margin pairs and the Moore--Penrose pseudoinverse $C_D^\dagger$, let
\begin{equation}
\label{eq:threshold}
r_*=\min_{(i,j)\in\mathcal P}
\frac{\gamma_{ij}}{\sqrt{(d_i-d_j)^\top C_D^\dagger(d_i-d_j)}}.
\end{equation}
For $0\le r<r_*$, every error with $E_D(e)\le r^2$ preserves all orders in $\mathcal P$. For $r>r_*$, some such error reverses a required pair. At $r=r_*$ a tie is attainable.
\end{theorem}
For $\Delta=d_i-d_j$, Cauchy--Schwarz gives $|e^\top\Delta|\le\sqrt{E_D(e)}\sqrt{\Delta^\top C_D^\dagger\Delta}$ since $\Delta$ lies in the range of $C_D$. An error proportional to $-C_D^\dagger\Delta$ attains the bound (Appendix~\ref{app:threshold}). Pairs across the cutoff protect top-$K$ membership, and adjacent pairs protect within-list order. Full-depth scores supply the margins for this offline diagnostic. Even on a fixed index with fixed relevance labels, relative centered score error can tend to zero while nDCG@10 falls from $1$ to $0$ (Theorem~\ref{thm:counterexample}, Appendix~\ref{app:counterexample}).

\newif\ifExpSideBySide
\ExpSideBySidetrue   %
\begingroup
\renewcommand{\topfraction}{0.92}
\renewcommand{\bottomfraction}{0.85}
\renewcommand{\textfraction}{0.08}
\renewcommand{\floatpagefraction}{0.90}
\setlength{\textfloatsep}{10pt plus 2pt minus 2pt}
\setlength{\intextsep}{10pt plus 2pt minus 2pt}
\section{Experiments}\label{experiments}
We examine TRIM across depth (Sections~\ref{results:independent}--\ref{sec:extensions}), in index reuse and transfer (Sections~\ref{results:geometry}--\ref{sec:msmarco-scale}), and through reconstruction and ranking (Section~\ref{sec:scale-exp}).

\subsection{Setup}\label{sec:display-depths}
\paragraph{Models and document settings.}
Depth studies use Qwen3-Embedding-4B (36 layers), e5-mistral-7b-instruct (32 layers) and Qwen3-Embedding-0.6B (28 layers); GTE-Qwen2-7B-instruct (28 layers) adds a fourth decoder, and BGE-large, BGE-base and e5-base-v2 are encoder extensions. \emph{Both sides shallow} encodes queries and documents to the same exit and rebuilds the index on the full SciFact, NFCorpus and FiQA corpora from BEIR \citep{beir} (240/258/518 test queries). \emph{Deep-index reuse} keeps full-depth native document vectors and changes only the query; it adds SciDocs, TREC-COVID, Touch\'{e} and Quora (seven datasets). Seven-dataset evaluation uses 9,895 test queries and configuration selection 2,475 development queries.

\paragraph{Preparation.}
MaxSim and independent \AttentionSquared{} involve no fitting. Analytic-scale ridge calibration uses 45,000 unlabeled anchors from the three core corpora (5,000 held out for diagnostics); each model--readout--exit map serves all seven datasets, with \AttentionSquared{}\,+\,calibration fitted separately by the same recipe. No evaluation query or relevance label enters any fit. Anchors are in-corpus for the three core datasets, out-of-corpus for the other four and MS~MARCO.

\paragraph{Metric.}
We report mean retention across datasets, giving each dataset equal weight:
\begin{equation}\label{eq:retention-exp}
R(c)=\frac{1}{B}\sum_{b=1}^{B}\frac{U_b(c)}{U_b(F)},
\end{equation}
Here, $B$ is the number of evaluated datasets, and $U_b(c)$ is the mean nDCG@10 over test queries in dataset $b$ under configuration $c$. $F$ denotes the same model's native full-depth reference within the same study (published-score qualification: Appendix~\ref{internal-reference-consistency-and-published-score-qualification}). We report retention as a percentage. Table~\ref{tab:depth-strategies} also reports absolute macro nDCG@10; retention differences are given in percentage points (pp).

\paragraph{Reading the tables.}
Tables~\ref{tab:depth-strategies}--\ref{tab:geometry-only} show representative exits selected retrospectively; complete depth results and paired intervals are in Figure~\ref{fig:depth} and Appendix~\ref{app:depth-framework}. Table~\ref{tab:quality-cost-main} reports the separate timed study with its own full-depth reference.

\subsection{TRIM across depth: evidence, aggregation and geometry}
\label{results:independent}\label{very-shallow-retrieval-with-maxsim}
{Among the three strategies under the fixed fitting recipe, token matching leads early} and the calibrated attention readout at intermediate exits; calibrated native pooling catches up or leads later, depending on the model (Table~\ref{tab:depth-strategies}, Figure~\ref{fig:depth}; queries and documents at the same exit).

\begin{table}[!htb]\centering\small
\caption{\textbf{TRIM across depth under three recovery strategies.} Both sides use the same exit on three datasets. Cells give macro nDCG@10 (retained \%). Native is uncalibrated; the attention strategy includes geometric calibration.}\label{tab:depth-strategies}
\PaperTableStyle\setlength{\tabcolsep}{0pt}\renewcommand{\arraystretch}{1.02}
\newcommand{\MainDepthValue}[2]{\makebox[2.7em][r]{#1}\hspace{0.55em}\makebox[3.1em][r]{(#2)}}
\newcommand{\MainDepthHead}[1]{\makebox[6.35em][c]{#1}}
\begin{tabular*}{\linewidth}{@{\extracolsep{\fill}}p{0.14\linewidth}p{0.06\linewidth}*{4}{>{\centering\arraybackslash}p{0.20\linewidth}}@{}}\toprule
Model & Exit & \MainDepthHead{Native} & \MainDepthHead{MaxSim} & \MainDepthHead{\shortstack{\AttentionSquared{} +\\calibration}} & \MainDepthHead{\shortstack{Native pooling +\\calibration}} \\
\midrule
\textbf{Qwen 4B} & 8/36 & \MainDepthValue{0.006}{1.4} & \cellcolor{DepthBestBlue}\textbf{\MainDepthValue{0.389}{65.4}} & \MainDepthValue{0.041}{6.9} & \MainDepthValue{0.070}{11.8} \\
 & 10/36 & \MainDepthValue{0.006}{1.4} & \cellcolor{DepthBestBlue}\textbf{\MainDepthValue{0.417}{70.8}} & \MainDepthValue{0.078}{12.9} & \MainDepthValue{0.074}{12.6} \\
 & 12/36 & \MainDepthValue{0.006}{1.6} & \cellcolor{DepthBestBlue}\textbf{\MainDepthValue{0.422}{71.9}} & \MainDepthValue{0.166}{28.8} & \MainDepthValue{0.097}{16.7} \\
\addlinespace[2pt]
 & 20/36 & \MainDepthValue{0.008}{1.9} & \MainDepthValue{0.336}{56.2} & \cellcolor{DepthBestBlue}\textbf{\MainDepthValue{0.384}{65.2}} & \MainDepthValue{0.147}{24.9} \\
 & 22/36 & \MainDepthValue{0.010}{2.2} & \MainDepthValue{0.344}{57.5} & \cellcolor{DepthBestBlue}\textbf{\MainDepthValue{0.464}{80.3}} & \MainDepthValue{0.196}{32.8} \\
 & 24/36 & \MainDepthValue{0.050}{8.3} & \MainDepthValue{0.391}{65.9} & \cellcolor{DepthBestBlue}\textbf{\MainDepthValue{0.496}{85.2}} & \MainDepthValue{0.449}{76.0} \\
\addlinespace[2pt]
 & 30/36 & \MainDepthValue{0.486}{82.8} & \MainDepthValue{0.469}{80.6} & \cellcolor{DepthBestBlue}\textbf{\MainDepthValue{0.539}{93.3}} & \MainDepthValue{0.535}{92.5} \\
 & 31/36 & \MainDepthValue{0.488}{83.1} & \MainDepthValue{0.472}{81.1} & \cellcolor{DepthBestBlue}\textbf{\MainDepthValue{0.538}{93.0}} & \MainDepthValue{0.537}{92.8} \\
 & 33/36 & \MainDepthValue{0.505}{86.6} & \MainDepthValue{0.483}{83.1} & \MainDepthValue{0.538}{93.3} & \cellcolor{DepthBestBlue}\textbf{\MainDepthValue{0.540}{93.6}} \\
\midrule
\textbf{Mistral} & 8/32 & \MainDepthValue{0.006}{1.8} & \cellcolor{DepthBestBlue}\textbf{\MainDepthValue{0.384}{74.0}} & \MainDepthValue{0.231}{43.9} & \MainDepthValue{0.160}{32.0} \\
 & 9/32 & \MainDepthValue{0.007}{2.0} & \cellcolor{DepthBestBlue}\textbf{\MainDepthValue{0.369}{70.9}} & \MainDepthValue{0.284}{55.5} & \MainDepthValue{0.158}{31.3} \\
 & 10/32 & \MainDepthValue{0.007}{1.9} & \cellcolor{DepthBestBlue}\textbf{\MainDepthValue{0.349}{66.8}} & \MainDepthValue{0.233}{44.8} & \MainDepthValue{0.152}{30.3} \\
\addlinespace[2pt]
 & 14/32 & \MainDepthValue{0.006}{1.7} & \MainDepthValue{0.262}{49.6} & \cellcolor{DepthBestBlue}\textbf{\MainDepthValue{0.349}{69.6}} & \MainDepthValue{0.152}{30.3} \\
 & 18/32 & \MainDepthValue{0.018}{4.1} & \MainDepthValue{0.345}{65.8} & \cellcolor{DepthBestBlue}\textbf{\MainDepthValue{0.466}{90.4}} & \MainDepthValue{0.348}{68.0} \\
 & 20/32 & \MainDepthValue{0.196}{40.9} & \MainDepthValue{0.412}{79.1} & \cellcolor{DepthBestBlue}\textbf{\MainDepthValue{0.497}{96.5}} & \MainDepthValue{0.465}{90.6} \\
\addlinespace[2pt]
 & 22/32 & \MainDepthValue{0.435}{85.0} & \MainDepthValue{0.432}{83.1} & \MainDepthValue{0.494}{95.8} & \cellcolor{DepthBestBlue}\textbf{\MainDepthValue{0.505}{98.3}} \\
 & 26/32 & \MainDepthValue{0.486}{95.4} & \MainDepthValue{0.434}{83.9} & \MainDepthValue{0.495}{96.8} & \cellcolor{DepthBestBlue}\textbf{\MainDepthValue{0.512}{99.8}} \\
 & 30/32 & \MainDepthValue{0.508}{99.1} & \MainDepthValue{0.414}{79.8} & \MainDepthValue{0.508}{99.2} & \cellcolor{DepthBestBlue}\textbf{\MainDepthValue{0.517}{100.9}} \\
\midrule
\textbf{Qwen 0.6B} & 8/28 & \MainDepthValue{0.005}{1.5} & \cellcolor{DepthBestBlue}\textbf{\MainDepthValue{0.382}{74.4}} & \MainDepthValue{0.073}{14.7} & \MainDepthValue{0.030}{6.0} \\
 & 20/28 & \MainDepthValue{0.065}{12.3} & \MainDepthValue{0.401}{78.8} & \cellcolor{DepthBestBlue}\textbf{\MainDepthValue{0.424}{84.6}} & \MainDepthValue{0.269}{52.0} \\
 & 27/28 & \MainDepthValue{0.450}{89.7} & \MainDepthValue{0.443}{88.3} & \MainDepthValue{0.469}{94.2} & \cellcolor{DepthBestBlue}\textbf{\MainDepthValue{0.473}{94.7}} \\
\bottomrule\end{tabular*}
\par\smallskip\begin{minipage}{\linewidth}\footnotesize\raggedright Exit is executed blocks / total blocks. Blue marks the highest observed retention in each row, not statistical significance. Each calibrated readout has its own map; the ridge floor can over-regularize low-variance attention readouts (Appendix~\ref{app:ridge-floor-note}). Full-depth macro nDCG: Qwen 4B 0.5763, Mistral 0.5180, Qwen 0.6B 0.4933. Complete grids and intervals are provided in Appendix~\ref{app:depth-framework}.
\end{minipage}\end{table}

\paragraph{Shallow exits: accessible token evidence.}
Under the fixed recipe, MaxSim leads both calibrated strategies early: 71.9\% at Qwen L12 versus 28.8\% for \AttentionSquared{}\,+\,calibration and 16.7\% for calibrated native pooling; Qwen 0.6B L8 reaches 74.4\%. Without fitting, Mistral's first-twelve-layer peak is L6/32: 76.1\% (0.3966 macro nDCG@10); single-block retention is 51.4--65.1\% across the three models. Its lead over both calibrated strategies is significant at every exit from L8 to L12 on both Qwen models and from L8 to L10 on Mistral (simultaneous intervals, Appendix~\ref{app:shallow-three}). Useful token evidence remains despite weak native pooling. In matched Qwen 4B controls, macro nDCG@10 rises from 0.275 with input-embedding MaxSim to 0.389/0.422 at L8/L12 (Appendix~\ref{app:lexical-input-controls}). Removing the ridge floor raises Qwen 4B L8/L12 \AttentionSquared{} retention to 32.8\%/54.1\%; calibrated content mean reaches 64.2\%/69.1\% in the matched rerun (Appendix~\ref{app:ridge-floor-note}).

\paragraph{Middle exits: re-aggregation adds to calibration.}
In Table~\ref{tab:depth-strategies}, \AttentionSquared{}\,+\,calibration leads from L20 on both Qwen models and from L14 to L21 on Mistral (the lead alternates in point estimate over L11--L13). At L20, retention is 65.2\%, 96.5\% and 84.6\% on Qwen 4B, Mistral and Qwen 0.6B; native calibration alone gives only 24.9\% on Qwen 4B and 52.0\% on Qwen 0.6B.

\paragraph{Late exits: recovery through calibration.}
At later exits, calibrated native pooling leads on Mistral from L22 (98.3\% vs.\ 95.8\%) and Qwen 0.6B from L26; Qwen 4B's dense strategies converge (0.3~pp apart at L33, no stable ordering afterwards). These late differences are point estimates. There is no universal switching layer; the readout for a given exit is an empirical, model-dependent choice.

\begin{figure}[t]\centering
\includegraphics[width=\linewidth]{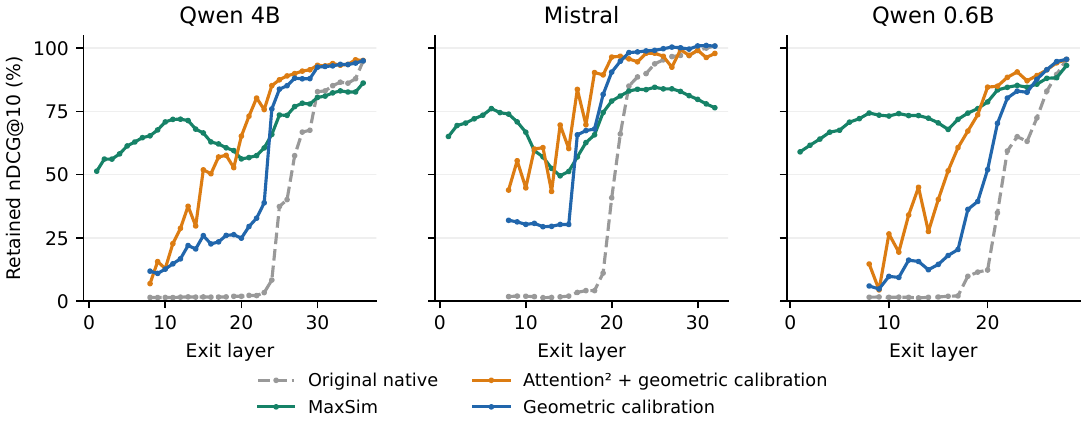}
\caption{\textbf{From token matching to calibrated dense retrieval.} Both sides shallow, three datasets; every measured exit for the strategies of Table~\ref{tab:depth-strategies}. The attention curve includes calibration; calibrated curves start at L8. Lines connect measured points without smoothing.}\label{fig:depth}
\end{figure}

\subsection{Complementary effects of readout and calibration}\label{sec:extensions}
\label{results:bilateral}\label{sec:composition}\label{results:raw-aar}
{Changing the readout recovers retrieval that calibrating the native vector leaves unrecovered.} We compare native and \AttentionSquared{} readouts, each with and without calibration. At Qwen L22, both sides shallow, the four cells retain 2.2\% (native), 11.2\% (\AttentionSquared{} only), 32.8\% (calibration only) and 80.3\% (both): the joint gain exceeds the sum of the separate gains. At Mistral L20, retention rises from 40.9\% with native pooling to 67.0\% with Attention\textsuperscript{2} alone, 90.6\% with calibration alone, and 96.5\% with both. Calibration recovers most of the gap, with re-pooling adding a further gain. At Qwen L22, the readout gain remains even when calibration uses no anchors from the evaluated corpus (Table~\ref{tab:anchor-source-budget}).

Table~\ref{tab:composition} reveals a clear depth pattern, where re-pooling helps most at intermediate layers, but its benefit fades toward the final layer. This suggests that attention-based re-pooling is especially useful at intermediate depths. With document inputs matched, replacing shallow documents with full-depth native documents changes retention by about 0.3~pp at Qwen L22 and Mistral L20 (Appendix~\ref{app:document-control}). Figure~\ref{fig:readout-gain} shows the complete depth trend.

\ifExpSideBySide
\begin{table}[!htb]\footnotesize
\begin{minipage}[t]{0.485\linewidth}\centering
\caption{\textbf{The attention readout adds quality under the same calibration recipe.} Three-dataset nDCG retention (\%). Queries and documents exit together; both readouts are calibrated.}\label{tab:composition}
\end{minipage}\hfill
\begin{minipage}[t]{0.485\linewidth}\centering
\caption{\textbf{Calibrating native queries while reusing the document index.} Seven-dataset nDCG retention (\%). Native pooling in both columns; only the second is calibrated.}\label{tab:geometry-only}
\end{minipage}
\par\vspace{4pt}\nointerlineskip
\PaperTableStyle\footnotesize\setlength{\tabcolsep}{1.5pt}\renewcommand{\arraystretch}{1.00}
\newsavebox{\PairedTableLeft}
\newsavebox{\PairedTableRight}
\newlength{\PairedTableRowGap}
\begin{lrbox}{\PairedTableLeft}\begin{minipage}{0.485\linewidth}
\begin{tabular*}{\linewidth}{@{\extracolsep{\fill}}llrrr@{}}\toprule
 & & \multicolumn{2}{c}{Encode both sides} & \\
\cmidrule(lr){3-4}
Model & Exit & Native & \AttentionSquared{} & Gain (pp) \\
\midrule
\textbf{Qwen 4B} & 16/36 & 22.6 & 50.4 & +27.8 \\
 & 22/36 & 32.8 & 80.3 & +47.5 \\
 & 30/36 & 92.5 & 93.3 & +0.7 \\
\midrule
\textbf{Mistral} & 14/32 & 30.3 & 69.6 & +39.3 \\
 & 20/32 & 90.6 & 96.5 & +6.0 \\
 & 26/32 & 99.8 & 96.8 & $-3.0$ \\
\midrule
\textbf{Qwen 0.6B} & 16/28 & 18.0 & 51.5 & +33.5 \\
 & 20/28 & 52.0 & 84.6 & +32.6 \\
 & 27/28 & 94.7 & 94.2 & $-0.5$ \\
\midrule
\textbf{GTE} & 10/28 & 20.3 & 68.8 & +48.5 \\
 & 16/28 & 30.2 & 79.3 & +49.1 \\
 & 22/28 & 77.6 & 86.3 & +8.7 \\
\bottomrule\end{tabular*}
\end{minipage}\end{lrbox}
\begin{lrbox}{\PairedTableRight}\begin{minipage}{0.485\linewidth}
\begin{tabular*}{\linewidth}{@{\extracolsep{\fill}}llrrr@{}}\toprule
 & & \multicolumn{2}{c}{Native query} & \\
\cmidrule(lr){3-4}
Model & Exit & Original & Calibrated & Gain (pp) \\
\midrule
\textbf{Qwen 4B} & 18/36 & 0.7 & 26.3 & +25.6 \\
 & 24/36 & 5.9 & 77.2 & +71.3 \\
 & 30/36 & 77.1 & 96.0 & +18.8 \\
\midrule
\textbf{Mistral} & 16/32 & 5.1 & 42.7 & +37.6 \\
 & 21/32 & 36.0 & 85.6 & +49.6 \\
 & 26/32 & 69.6 & 95.3 & +25.7 \\
\midrule
\textbf{Qwen 0.6B} & 16/28 & 1.2 & 20.3 & +19.1 \\
 & 20/28 & 8.2 & 64.9 & +56.7 \\
 & 26/28 & 92.0 & 97.7 & +5.7 \\
\bottomrule\end{tabular*}
\end{minipage}\end{lrbox}
\setlength{\PairedTableRowGap}{\dimexpr(\ht\PairedTableLeft+\dp\PairedTableLeft-\ht\PairedTableRight-\dp\PairedTableRight)/9\relax}
\begin{minipage}[t]{0.485\linewidth}\vspace{0pt}\usebox{\PairedTableLeft}\end{minipage}\hfill
\begin{minipage}[t]{0.485\linewidth}\vspace{0pt}
\begin{tabular*}{\linewidth}{@{\extracolsep{\fill}}llrrr@{}}\toprule
 & & \multicolumn{2}{c}{Native query} & \\
\cmidrule(lr){3-4}
Model & Exit & Original & Calibrated & Gain (pp) \\
\midrule
\textbf{Qwen 4B} & 18/36 & 0.7 & 26.3 & +25.6 \\[\PairedTableRowGap]
 & 24/36 & 5.9 & 77.2 & +71.3 \\[\PairedTableRowGap]
 & 30/36 & 77.1 & 96.0 & +18.8 \\[\PairedTableRowGap]
\midrule
\textbf{Mistral} & 16/32 & 5.1 & 42.7 & +37.6 \\[\PairedTableRowGap]
 & 21/32 & 36.0 & 85.6 & +49.6 \\[\PairedTableRowGap]
 & 26/32 & 69.6 & 95.3 & +25.7 \\[\PairedTableRowGap]
\midrule
\textbf{Qwen 0.6B} & 16/28 & 1.2 & 20.3 & +19.1 \\[\PairedTableRowGap]
 & 20/28 & 8.2 & 64.9 & +56.7 \\[\PairedTableRowGap]
 & 26/28 & 92.0 & 97.7 & +5.7 \\[\PairedTableRowGap]
\bottomrule\end{tabular*}
\end{minipage}
\par\smallskip
\begin{minipage}[t]{0.485\linewidth}\raggedright\scriptsize
Gain: \AttentionSquared{} minus native, calculated before rounding; each readout has its own map. All exits: Appendix~\ref{app:depth-framework}. Index reuse: Table~\ref{tab:composed-deep-three}; input-matched controls: Appendix~\ref{app:document-control}.
\end{minipage}\hfill
\begin{minipage}[t]{0.485\linewidth}\raggedright\scriptsize
Documents stay at full depth. Gains are calculated before rounding. All exits and absolute scores: Appendix~\ref{app:depth-framework}.
\end{minipage}
\end{table}
\else
\begin{table}[!htb]\centering\small
\caption{\textbf{The attention readout adds quality under the same calibration recipe.} Three-dataset nDCG retention (\%). Queries and documents exit together; both readouts are calibrated.}\label{tab:composition}
\PaperTableStyle\setlength{\tabcolsep}{3pt}\renewcommand{\arraystretch}{1.04}
\begin{tabular*}{\linewidth}{@{\extracolsep{\fill}}llrrr@{}}\toprule
 & & \multicolumn{2}{c}{Encode both sides} & \\
\cmidrule(lr){3-4}
Model & Exit & Native & \AttentionSquared{} & Gain (pp) \\
\midrule
\textbf{Qwen 4B} & 16/36 & 22.6 & 50.4 & +27.8 \\
 & 22/36 & 32.8 & 80.3 & +47.5 \\
 & 30/36 & 92.5 & 93.3 & +0.7 \\
\midrule
\textbf{Mistral} & 14/32 & 30.3 & 69.6 & +39.3 \\
 & 20/32 & 90.6 & 96.5 & +6.0 \\
 & 26/32 & 99.8 & 96.8 & $-3.0$ \\
\midrule
\textbf{Qwen 0.6B} & 16/28 & 18.0 & 51.5 & +33.5 \\
 & 20/28 & 52.0 & 84.6 & +32.6 \\
 & 27/28 & 94.7 & 94.2 & $-0.5$ \\
\midrule
\textbf{GTE} & 10/28 & 20.3 & 68.8 & +48.5 \\
 & 16/28 & 30.2 & 79.3 & +49.1 \\
 & 22/28 & 77.6 & 86.3 & +8.7 \\
\bottomrule\end{tabular*}
\par\smallskip\begin{minipage}{\linewidth}\footnotesize\raggedright Gain: \AttentionSquared{} minus native, calculated before rounding; each readout has its own map. All exits: Appendix~\ref{app:depth-framework}. Index reuse: Table~\ref{tab:composed-deep-three}; input-matched controls: Appendix~\ref{app:document-control}.
\end{minipage}\end{table}
\fi

\subsection{Early-exit queries against an unchanged full-depth index}
\label{results:geometry}\label{intermediate-retrieval-with-self-read}\label{results:cost}
{Using TRIM's single-vector methods, calibrated early-exit queries recover most of the full-depth quality without re-encoding documents}, and the saving survives the cost of the readout and map.

\paragraph{Calibrating the native query.}
Table~\ref{tab:geometry-only} shows that calibration becomes increasingly effective with depth, recovering much of the lost quality at middle and later exits but remaining insufficient earlier, where re-pooling is still needed (Section~\ref{sec:composition}). This distinguishes the roles of aggregation and geometry: re-pooling improves how token evidence is compressed into a query vector, whereas calibration improves how that vector ranks documents.

\ifExpSideBySide\else
\begin{table}[!htb]\centering\small
\caption{\textbf{Calibrating native queries while reusing the document index.} Seven-dataset nDCG retention (\%). Both columns use native pooling; only the second applies geometric calibration.}\label{tab:geometry-only}
\PaperTableStyle\renewcommand{\arraystretch}{1.04}
\begin{tabular*}{\linewidth}{@{\extracolsep{\fill}}llrrr@{}}\toprule
Model & Exit & Original & Calibrated & Gain (pp) \\
\midrule
\textbf{Qwen 4B} & 18/36 & 0.7 & 26.3 & +25.6 \\
 & 24/36 & 5.9 & 77.2 & +71.3 \\
 & 30/36 & 77.1 & 96.0 & +18.8 \\
\midrule
\textbf{Mistral} & 16/32 & 5.1 & 42.7 & +37.6 \\
 & 21/32 & 36.0 & 85.6 & +49.6 \\
 & 26/32 & 69.6 & 95.3 & +25.7 \\
\midrule
\textbf{Qwen 0.6B} & 16/28 & 1.2 & 20.3 & +19.1 \\
 & 20/28 & 8.2 & 64.9 & +56.7 \\
 & 26/28 & 92.0 & 97.7 & +5.7 \\
\bottomrule\end{tabular*}
\par\smallskip\begin{minipage}{\linewidth}\footnotesize\raggedright Documents stay at full depth. Gains are calculated before rounding. All exits and absolute scores: Appendix~\ref{app:depth-framework}.
\end{minipage}\end{table}
\fi

\paragraph{Measured quality--efficiency trade-off.}
At Qwen L25, \AttentionSquared{}\,+\,calibration retains 91.6\% of full-depth nDCG@10 and over 94\% of both Recall@100 and Recall@1000, while reducing query-encoding time by 26.8--30.5\% relative to same-length full-depth encoding. Across all nine timed configurations, the measured reduction ranges from 12.3\% to 40.1\% (Table~\ref{tab:quality-cost-main}). Timing includes early-exit encoding, readout, calibration and normalization; tokenization, content-mask preparation, transfer and index search are excluded. Full timing details and offline costs are in Appendices~\ref{app:timing} and~\ref{app:cost-accounting}.

\begin{table}[!htbp]\centering\small
\caption{\textbf{Quality and measured encoding savings for \AttentionSquared{} + calibration.} All nine timed server configurations, seven datasets, A800 at batch one; each input length uses its own full-depth timing reference.}\label{tab:quality-cost-main}
\PaperTableStyle\setlength{\tabcolsep}{3pt}\renewcommand{\arraystretch}{1.02}
\begin{tabular*}{\linewidth}{@{\extracolsep{\fill}}llrrrrr@{}}\toprule
 &  & \multicolumn{3}{c}{Retrieval quality retained (\%)} & \multicolumn{2}{c}{Encoding time saved (\%)} \\
\cmidrule(lr){3-5}\cmidrule(lr){6-7}
Model & Exit & nDCG@10 & Recall@100 & Recall@1000 & 32 tokens & 128 tokens \\
\midrule
Qwen 4B & 22/36 & 81.0 & 87.8 & 93.5 & 37.2 & 33.8 \\
 & 24/36 & 89.4 & 92.8 & 96.2 & 31.5 & 30.0 \\
 & 25/36 & 91.6 & 94.8 & 96.9 & 30.5 & 26.8 \\
\midrule
Mistral & 18/32 & 83.7 & 89.1 & 95.3 & 40.1 & 40.0 \\
 & 20/32 & 89.1 & 93.1 & 96.5 & 34.2 & 29.9 \\
 & 22/32 & 91.1 & 94.2 & 95.8 & 26.2 & 24.4 \\
\midrule
GTE & 16/28 & 85.3 & 91.3 & 96.8 & 37.2 & 38.2 \\
 & 21/28 & 85.3 & 92.0 & 96.7 & 17.3 & 22.0 \\
 & 23/28 & 92.8 & 95.8 & 98.3 & 12.3 & 13.1 \\
\bottomrule\end{tabular*}
\par\smallskip\begin{minipage}{\linewidth}\footnotesize\raggedright Timed path: forward pass to the exit, readout, map and normalization. Run separately from Table~\ref{tab:geometry-only}, with its own full-depth reference. Intervals and absolute metrics: Appendix~\ref{app:complete}; timing distributions and the cross-length inversion of absolute times: Appendix~\ref{app:timing}.\end{minipage}
\end{table}

\paragraph{End-to-end retrieval.}
We timed Qwen 4B on an A100 with batches of eight queries and exact Flat search on the existing CPU indexes of full-depth document vectors. Compared with full depth, calibrated \AttentionSquared{} at L25 cut mean batch time by 24.1\% on SciFact (41.87 to 31.79\,ms) and 26.3\% on NFCorpus (30.05 to 22.15\,ms). Throughput rose by 31.7\% and 35.7\%, respectively. On Natural Questions, where approximate IVF-Flat search on CPU took most of the retrieval time, calibrated last-token pooling at L32 reduced batch time and increased throughput by about 1.7\% each.

\paragraph{Comparison with training-free alternatives.}
\AttentionSquared{} is both effective and lightweight: it adds no learned pooling parameters and recomputes only the pooling-position attention row, while calibration is fitted offline. At Qwen L25, it improves calibrated content-mean pooling by 6.05~pp across seven datasets; on Quora at Qwen L27, it retains 96.5\% of full-depth nDCG@10 and exceeds HTP, the strongest tested external alternative, by 0.95~pp, with both gains significant after correction. Its overhead is included in the measured early-exit savings above. Content mean and HTP remain competitive on Mistral (Table~\ref{tab:pool-all}; Appendix~\ref{app:neighbors}).

\FloatBarrier
\subsection{Scale and architecture}\label{sec:msmarco-scale}\label{sec:encoder-ftae}
The benefit of \AttentionSquared{} extends beyond the settings used in our main experiments. On the 8.8M-passage MS~MARCO index, \AttentionSquared{} with calibration retains 83.1\% of full-depth MRR@10 at Qwen L24, compared with 52.0\% for calibrated native pooling. Both maps are fitted using only BEIR anchors. The gain also transfers to CLS-pooled encoders: on BGE-large, replacing calibrated CLS pooling with calibrated \AttentionSquared{} raises nDCG@10 retention from 13.4\% to 62.3\% at L20, with \AttentionSquared{} reaching 97.0\% at L23. Frozen terminal attention, a map-free encoder readout, also recovers intermediate-layer retrieval on BGE-base and e5-base-v2 (Appendix~\ref{app:encoder-ftae}), extending the evidence-availability result to encoders. These results show that the readout gain is not specific to either a small index or a particular pooling architecture; the best exit, however, remains model- and dataset-dependent (Appendix~\ref{app:detailed-extensions}).

\subsection{Better Reconstruction Does Not Imply Better Retrieval}
\label{sec:scale-exp}
We now test the distinction between representation fidelity and retrieval utility. We change only the calibration scale $\alpha$, keeping the fitted map and means fixed. The analytic scale improves the retrieval point estimate in all 12 tested settings, with nine gains remaining significant after correction, even though cosine reconstruction error increases on both fitting and held-out anchors in all 12. The same mismatch appears within individual queries: on Quora at Qwen L22, 928 of the 1,098 queries with higher nDCG also have larger cosine and centered-score errors. Better reconstruction is therefore not a reliable proxy for better retrieval. TRIM's ranking analysis explains why: retrieval depends on whether score changes alter document rankings, not on reconstruction error alone (see Proposition~\ref{prop:scale}; Theorems~\ref{thm:threshold} and~\ref{thm:counterexample}; Figure~\ref{fig:scale-geometry}; Appendix~\ref{app:scale-detail}).

\FloatBarrier
\endgroup

\section{Conclusion}\label{discussion-and-conclusion}
TRIM shows that weak intermediate-layer retrieval need not indicate missing information: shallow token states already support retrieval, re-aggregation improves calibrated single vectors at middle exits, and calibration alone often recovers later-layer quality. With the encoder frozen, MaxSim bypasses pooling, \AttentionSquared{} re-aggregates evidence without fitted parameters, and calibration adjusts scoring geometry. Their value varies with depth, document representation and preparation cost. These complementary roles support depth-aware choices, not universally disjoint winning ranges.

\section{Limitations}\label{sec:limitations}
The depth grid is a transparent summary of existing experiments, not a prospective exit policy. Appendix~\ref{app:added-maxsim-cost} measures MaxSim query cost on two corpora. Document-ingestion time remains unmeasured. Matched small-encoder timing and throughput, and independent new-domain tests remain open (quality comparisons: Appendix~\ref{app:small}).

\label{maintextend}
\clearpage
\section*{AI Use Statement}
Generative AI was primarily utilized to support manuscript preparation, assisting with language refinement and the verification of presented experimental results and tables. Generative AI was also used to search for and identify relevant literature. The authors oversaw all research directions, conducted the analyses, and assume full responsibility for the content and conclusions.
\section*{Reproducibility Statement}
Proofs and statistical procedures are in Appendix~\ref{proofs-and-reproducibility-details}. Model inputs and evaluation settings are in Appendix~\ref{app:a2r-details}; bilateral controls, scale analyses and complete depth results are in Appendices~\ref{app:bilateral}--\ref{app:depth-framework}.
\begingroup
\RaggedRight
\bibliography{references}
\endgroup
\bibliographystyle{iclr2027_conference}
\clearpage
\appendix
\setcounter{topnumber}{4}
\setcounter{bottomnumber}{3}
\setcounter{totalnumber}{6}
\renewcommand{\topfraction}{0.92}
\renewcommand{\bottomfraction}{0.85}
\renewcommand{\textfraction}{0.08}
\renewcommand{\floatpagefraction}{0.80}
\setlength{\LTpre}{6pt}
\setlength{\LTpost}{6pt}
\makeatletter
\setlength{\@fptop}{0pt}
\setlength{\@fpsep}{12pt plus 2pt minus 2pt}
\setlength{\@fpbot}{0pt plus 1fil}
\makeatother
\etocdepthtag.toc{appendix}
\begingroup
\hypersetup{linktoc=all}
\setlength{\parskip}{0pt}
\etocsettagdepth{main}{none}
\etocsettagdepth{appendix}{subsection}
\etocsettocdepth{subsection}
\etocsettocstyle{\section*{Appendix contents}}{}
\etocsetlinestyle{section}{}{}{%
  \par\addvspace{0.6\baselineskip}\noindent
  \textbf{\makebox[1.5em][l]{\etocnumber}\etocname}%
  \nobreak\hfill\textbf{\etocpage}\par
}{}
\etocsetlinestyle{subsection}{}{}{%
  \par\noindent\hangindent=3.8em\hangafter=1
  \hspace*{1.5em}\makebox[2.3em][l]{\etocnumber}\etocname
  \nobreak\dotfill\etocpage\par
}{}
\tableofcontents
\endgroup
\clearpage

\newcommand{\AppendixTableStyle}{%
  \PaperTableStyle
  \setlength{\LTleft}{\fill}%
  \setlength{\LTright}{\fill}%
}
\setlength{\LTpre}{4pt}\setlength{\LTpost}{4pt}
\section{Proofs and evaluation details}\label{proofs-and-reproducibility-details}

Complete depth results are in Appendix~\ref{app:depth-framework}; readout controls and timing in Appendix~\ref{app:complete}; document controls in Appendix~\ref{app:bilateral}; encoder extensions in Appendix~\ref{app:encoder-ftae}. The proofs below connect token aggregation and calibrated geometry to retrieval scores and ranking stability.

\subsection{Token matching before pooling}\label{token-matching-before-pooling}

Pooling forces all query tokens to use the same document-token match. For query weights $\beta_i\ge0$ with $\sum_i\beta_i=1$,
\begin{equation}
\label{eq:maxsim-pooling-bound}
\max_j\left\langle\sum_i\beta_i q_i,t_j\right\rangle
\le
\sum_i\beta_i\max_j\langle q_i,t_j\rangle.
\end{equation}
For each document token $t_j$, every term $\langle q_i,t_j\rangle$ is bounded by its individual maximum. Summing with nonnegative weights and maximizing over $j$ proves the inequality. Equality holds exactly when one document token maximizes every positively weighted term: the nonnegative gaps must all vanish. MaxSim retains the ability of different query tokens to match different document tokens. The bound concerns matching scores; document-dependent gaps and vector normalization prevent it from implying a retrieval-ranking guarantee.

\subsection{The best score fit available to a single query vector}\label{the-best-score-fit-available-to-a-single-query-vector}

A fixed document index can produce only score vectors in the span of its columns. The proof separates a desired score vector into the part this index can produce and the remaining error.

Fix dense document matrix \(D\) and desired score vector \(s\), such as a MaxSim score vector on the same document identities. Let \(J=I-\mathbf1\mathbf1^\top/N\), \(D_c=JD\) and \(s_c=Js\). The exact unconstrained score-fit statement is
\begin{proposition}[Best score fit with one vector]
\label{prop:fit}
Let $P_{D_c}$ be the orthogonal projector onto the column space of $D_c$, i.e., the set of vectors of the form $D_cv$. Then
\begin{equation}
\label{eq:single-vector-fit}
\min_{v\in\mathbb R^d}\|D_c v-s_c\|_2^2
=
\|(I-P_{D_c})s_c\|_2^2.
\end{equation}
\end{proposition}

Orthogonally decompose

\[s_c=P_{D_c}s_c+(I-P_{D_c})s_c.\]

Since \(D_cv-P_{D_c}s_c\) lies in \(\operatorname{col}(D_c)\) and the second component lies in its orthogonal complement,

\[\|D_cv-s_c\|_2^2
=\|D_cv-P_{D_c}s_c\|_2^2
+\|(I-P_{D_c})s_c\|_2^2.\]

The first term can be zero by choosing a least-squares solution. This proves Proposition~\ref{prop:fit}. Restricting \(v\) to normalized vectors or to the output of a fitted readout cannot lower the unconstrained minimum. The result concerns \textbf{centered numerical scores}, not the ability to reproduce rankings: two score vectors can differ outside a linear subspace and still induce identical total rankings. It also does not imply that every shallow layer has a nonzero or large projection residual.

\Needspace{12\baselineskip}
\subsection{\AttentionSquared{} and ridge calibration}\label{self-read-and-ridge-calibration}\label{app:calib}

We give the attention weights and the closed-form calibration parameters used in the experiments.

\paragraph{Attention weights.}
Let $p$ be the designated pooling position, $\mathcal V_\ell(p)$ its valid attention positions, and $\mathbf Q_p^{(\ell,h)},\mathbf K_j^{(\ell,h)}$ the query and key vectors of head $h$ with dimension $d_h$. The weights used in Equation~\ref{eq:a2r} are
\begin{equation}
\label{eq:a2r-weights}
\begin{aligned}
a_{pj}^{(\ell,h)}
&=\operatorname{softmax}_{j\in\mathcal V_\ell(p)}
\left(
\frac{\langle \mathbf Q_p^{(\ell,h)},\mathbf K_j^{(\ell,h)}\rangle}{\sqrt{d_h}}
\right),\\
w_j&=\frac{1}{H}\sum_{h=1}^{H}a_{pj}^{(\ell,h)}.
\end{aligned}
\end{equation}

\paragraph{Calibration parameters.}
The ridge penalty and analytic scale are defined in Equations~\ref{eq:ridge} and~\ref{eq:calib}. In implementation, the scale denominator is bounded below by $10^{-12}$. The covariance uses $n-1$, whereas target energy uses $n$; when this numerical guard is inactive, $\hat\alpha=\sqrt{(n-1)/n}\,\|Z_c\|_F/\|X_cW\|_F$.

For row-oriented anchor matrices, consider

\[\mathcal L_{\mathrm{ridge}}(W,\mathbf b)=\frac{1}{n-1}\|XW+\mathbf1\mathbf b^\top-Z\|_F^2+\lambda\|W\|_F^2.\]

The unpenalized intercept satisfies \(\mathbf b=\mu_z-W^\top\mu_x\). Substitution yields the centered objective. Differentiating gives

\[S_{xx}W+\lambda W=S_{xz}.\]

For \(\lambda>0\), \(S_{xx}+\lambda I\) is positive definite and the solution is unique. This solution minimizes the pre-normalization ridge loss. The scale in Equation~\ref{eq:calib} matches centered energy; retrieval quality is evaluated separately.

\Needspace{8\baselineskip}
\subsection{Calibration scale and document preference}\label{calibration-scale-and-document-preference}

With $y=W^\top(u_\ell(x)-\mu_x)$ and $m=\mu_z$, for $\alpha>0$ and $\alpha y+m\ne0$, the pairwise consequence is
\begin{proposition}[Why calibration scale can change a ranking]
\label{prop:scale}
For a document pair $(i,j)$, let $\Delta_{ij}=d_i-d_j$, $a_{ij}=y^\top\Delta_{ij}$ and $c_{ij}=m^\top\Delta_{ij}$. Their order is determined by the sign of $\alpha a_{ij}+c_{ij}$. If $a_{ij}\ne0$, the pair can change order at most once for $\alpha>0$, at $\alpha=-c_{ij}/a_{ij}$ when this value is positive.
\end{proposition}

Equation~\ref{eq:scale-rank} factors the normalized score into a positive prefactor common to all documents and $y^\top d_j+\alpha^{-1}m^\top d_j$. Thus the sign of a pairwise score difference is the sign of $\alpha a_{ij}+c_{ij}$, proving Proposition~\ref{prop:scale}, including ties. If $a_{ij}=0$, the pair never crosses and ties at every scale exactly when $c_{ij}=0$.

If \(C_Dm=0\), then \(m^\top C_Dm=N^{-1}\sum_j[m^\top(d_j-\bar d)]^2=0\), so the document preference is constant across the index. Removing it cannot change ranks, and positive scales are equivalent. Otherwise the preference can affect ranking. 

\Needspace{10\baselineskip}
\subsection{Exact threshold for preserving document order}\label{exact-threshold-for-preserving-document-order}\label{app:threshold}

The ranking threshold compares each pair's score gap with its sensitivity to query error. The sensitivity is sometimes called a leverage term. The proof shows both that errors below the threshold are safe and that an error at the threshold can create a tie.

For additive error \(e\),

\[\frac1N\sum_j[e^\top(d_j-\bar d)]^2=e^\top C_De.\]

The uncentered error additionally contains \((e^\top\bar d)^2\). That term shifts every document score by the same amount for the query and has zero rank effect.

Let \(v_j=d_j-\bar d\). The range of \(C_D=N^{-1}\sum_jv_jv_j^\top\) is the span of the \(v_j\), because its null space is their common orthogonal complement. Therefore every \(\Delta=d_i-d_j=v_i-v_j\) belongs to its range. Applying Cauchy--Schwarz on that range,

\[|e^\top\Delta|
=|\langle C_D^{1/2}e,C_D^{\dagger/2}\Delta\rangle|
\le\sqrt{e^\top C_De}\sqrt{\Delta^\top C_D^\dagger\Delta}.\]

For a strict reference pair with margin \(\gamma>0\), the perturbed margin is at least \(\gamma-r\sqrt{\Delta^\top C_D^\dagger\Delta}\). All specified margins stay positive when \(r<r_*\). For a minimizing pair, choose

\[e_*=-\frac{r C_D^\dagger\Delta}
{\sqrt{\Delta^\top C_D^\dagger\Delta}}.\]

Then \(e_*^\top C_De_*=r^2\) and its pairwise change attains the negative bound. At \(r=r_*\) the pair ties; above it, it reverses. This proves Theorem~\ref{thm:threshold}. Since each required margin is positive, its document difference is nonzero and its leverage denominator is positive.

The threshold is exact over the additive-error ellipsoid; a model may realize only a subset of these errors. Boundary ties follow the declared document-ID rule. The proof uses the exact pseudoinverse, since truncating positive eigenvalues can discard ranking-relevant directions.

\Needspace{8\baselineskip}
\subsection{A small-error example with maximal nDCG loss}\label{a-small-error-example-with-maximal-ndcg-loss}\label{app:counterexample}

For $\rho(e,z)=e^\top C_De/(z^\top C_Dz)$ with positive denominator, the following result shows why a margin condition is essential.
\begin{theorem}[Small score error need not preserve nDCG]
\label{thm:counterexample}
There exists a fixed index of unit document vectors with positive-definite $C_D$ and fixed binary relevance labels for which a sequence of unit query pairs $(z,z+e)$ satisfies $\rho(e,z)\rightarrow 0$, while nDCG@10 falls from $1$ to $0$.
\end{theorem}

This construction keeps the documents and their relevance fixed. Only the query changes. As scores approach ties, increasingly small changes can move the relevant document out of the top ten.

Take twelve fixed unit documents in \(\mathbb R^3\):

\[d_j=(\cos(j\pi/30),\sin(j\pi/30),0),\quad j=0,\ldots,10,
\qquad d_{11}=(0,0,-1).\]

Only \(d_0\) is relevant. For \(0<\epsilon<1/2\), let

\[z_\epsilon=(\epsilon,0,\sqrt{1-\epsilon^2}),\qquad
\hat z_\epsilon=(-\epsilon,0,\sqrt{1-\epsilon^2}).\]

Both queries are unit vectors. The first eleven document scores are strictly decreasing under \(z_\epsilon\) and strictly increasing under \(\hat z_\epsilon\). The last document is below all eleven under both queries. Hence \(d_0\) moves from rank one to rank eleven, and nDCG@10 drops from one to zero without ties.

Three distinct arc points affinely span the plane containing the arc, and \(d_{11}\) lies outside it. Thus the centered covariance is positive definite. The error is \(e_\epsilon=(-2\epsilon,0,0)\), so

\[e_\epsilon^\top C_De_\epsilon=4\epsilon^2(C_D)_{11}\to0,
\qquad z_\epsilon^\top C_Dz_\epsilon\to(C_D)_{33}=11/144>0.\]

Hence $\rho(e_\epsilon,z_\epsilon)\to0$, while the nDCG loss remains maximal. This proves Theorem~\ref{thm:counterexample}: vanishing error permits maximal loss as queries approach a ranking boundary, consistent with the margin condition in Theorem~\ref{thm:threshold}.

\subsection{An empirical heuristic for two calibrated readouts}\label{optional-selection-between-native-pooling-and-self-read}\label{app:offline-selection}
At a fixed exit and document index, we test whether unlabeled anchors can select between calibrated native pooling and calibrated \AttentionSquared{}. Five-fold cross-fitting fits a separate ridge map for each candidate on four anchor folds and evaluates it on the fifth. For candidate $a$ and held-out anchor $i$, define

\[
\tilde z_{a,i}=\operatorname{Normalize}\!\left(\beta_a W_a^\top(x_{a,i}-\mu_a)+\mu_z\right),\qquad
\beta_a^2=\frac{\sum_{i\in V}\|z_i-\mu_z\|^2}{\sum_{i\in V}\|W_a^\top(x_{a,i}-\mu_a)\|^2},
\]
Here $\beta_a>0$, $V$ is the evaluated anchor fold, and means/maps come from the other folds. Pool the centered score energies across folds and choose
\[
\widehat R_a=\frac{\sum_{i,j}[(d_j-\bar d)^\top(\tilde z_{a,i}-z_i)]^2}
{\sum_{i,j}[(d_j-\bar d)^\top z_i]^2},\qquad
a^*=\arg\min_{a\in\{\mathrm{native},\AttentionSquared\}}\widehat R_a.
\]
The choice is stored per index and exit; fitting and selection are offline, with no relevance labels or query-time decision. The diagnostic scale $\beta_a$ is used only in the selection criterion. Retrieval in Table~\ref{tab:offline-selection} uses unit-scale calibration, $\alpha=1$.

\begin{table}[!htbp]\centering\small
\caption{\textbf{Two-readout heuristic across tested depths.} Seven-dataset native/\AttentionSquared{} comparison with deployed $\alpha=1$. A decision is one dataset--exit pair.}\label{tab:offline-selection}
\AppendixTableStyle\renewcommand{\arraystretch}{1.00}
\begin{tabular*}{\linewidth}{@{\extracolsep{\fill}}lcccc@{}}\toprule
Model & \shortstack{Dataset--exit\\decisions} & \shortstack{Higher-nDCG\\readout selected} & \shortstack{Agreement\\(\%)} & \shortstack{Lower-nDCG selections\\with interval excluding zero} \\
\midrule
Qwen 4B & 175 & 147 & 84.0 & 7 \\
Mistral & 147 & 136 & 92.5 & 5 \\
Qwen 0.6B & 119 & 108 & 90.8 & 1 \\
\bottomrule\end{tabular*}
\par\smallskip\begin{minipage}{\linewidth}\footnotesize\raggedright Agreement is with the higher measured nDCG point estimate. The last column uses the original pointwise paired intervals, not a new family-adjusted test.\end{minipage}
\end{table}

The heuristic selects the higher-nDCG readout in 391/441 decisions (88.7\%); 13 selections favor the lower-quality arm with pointwise intervals excluding zero. This agreement is empirical and limited to these two calibrated readouts. Theorem~\ref{thm:counterexample} shows why centered score error alone gives no general ranking guarantee. The heuristic does not choose MaxSim or the main-table exits.

\subsection{Evaluation and uncertainty}\label{experimental-conventions-retained-in-this-revision}\label{app:protocol}
The bilateral depth study, seven-dataset index-reuse study and Quora readout comparison use separate maps and full-depth references. Their scores are compared within each study. Inputs and readouts are specified in Appendix~\ref{app:a2r-details}; the complete timing protocol is in Appendix~\ref{app:timing}.

All intervals pair queries within each dataset and hold fitted maps fixed. Bilateral comparisons use 5,000 stratified bootstrap replicates with fixed full-depth denominator means. The seven-dataset comparison uses 10,000 replicates and resamples the full-depth denominator; its pooling intervals adjust over eighteen comparisons. The twelve-cell scale-gain analysis uses a twelve-comparison adjustment. The eight-configuration scale-control analysis uses 20,000 replicates, with sixteen comparisons against fixed scale/mean removal and eight separate comparisons against unit scale. Quora neighboring-readout intervals adjust over three selected families; the Mistral and anchor-source supplements state their own interval procedures beside their tables. These are separate statistical families, conditional on the evaluated datasets and fitted maps. The bootstrap does not include variation from refitting the maps.

\paragraph{Full-depth references.}\label{internal-reference-consistency-and-published-score-qualification}
Retained quality is relative to our measured full-depth runs under the stated inputs, rather than a reproduced leaderboard result. Different studies retain their own denominators.

\Needspace{10\baselineskip}
\subsection{Encoding cost and amortization}

\label{app:cost-accounting}

Let $Q$ be the number of queries and $M$ the number of documents that are ingested or refreshed. Let $t_L^q,t_\ell^q$ denote full- and shallow-depth query encoding time, and define $t_L^d,t_\ell^d$ analogously for documents. The chosen readout and any calibration are included in these times, while anchor encoding and map fitting are collected in $C_{\mathrm{prep}}$. Independent MaxSim and \AttentionSquared{} need no calibration anchors; building their document indexes still has a cost. Relative to full-depth encoding, rebuild mode has net encoding-time benefit
\begin{equation}
\label{eq:cost-both}
Q(t_L^q-t_\ell^q)+M(t_L^d-t_\ell^d)-C_{\mathrm{prep}},
\end{equation}
before any one-time index migration or construction cost. In reuse mode, if $c$ is the unchanged per-query work outside the encoder, then
\begin{equation}
\label{eq:cost-reuse}
s_{\mathrm{enc}}=1-\frac{t_\ell^q}{t_L^q},
\qquad
s_{\mathrm{total}}
=s_{\mathrm{enc}}\frac{t_L^q}{t_L^q+c}.
\end{equation}
We measure query encoding time; document-ingestion savings in rebuild mode are not measured. Both dense modes store $O(Nd)$ values. A dense calibration map costs $O(d^2)$ per vector and $O(nd^2+d^3)$ to fit. MaxSim stores multiple token vectors per document, approximately $O(N\bar T_d d_t)$ values, and therefore trades higher storage and scoring cost for token-level matching flexibility. Layer fractions report skipped transformer blocks; they should not be interpreted as measured latency or memory savings.

\section{Experimental settings and complete comparisons}\label{app:complete}
Unless marked raw, the readouts below include geometric calibration. Independent, uncalibrated readouts are reported in Appendix~\ref{app:depth-framework}.

\subsection{Models, coordinates, data and fitting}\label{app:a2r-details}
We use Qwen3-Embedding-4B and 0.6B, e5-mistral-7b-instruct, and \href{https://huggingface.co/Alibaba-NLP/gte-Qwen2-7B-instruct}{gte-Qwen2-7B-instruct}. Their full depths and embedding dimensions are 36/2560, 28/1024, 32/4096 and 28/3584, respectively. The seven-dataset study uses maximum length 192, BF16 encoding and FP32 vector normalization, with encoding batches of 4 (target models) and 24 (0.6B). GTE source vectors are stored in FP16 before conversion to FP32 for calibration.

Queries and query-like document anchors use the instruction ``Given a web search query, retrieve relevant passages that answer the query,'' formatted as \texttt{Instruct: [instruction]} followed by a newline and \texttt{Query: [text]}. Qwen places the text directly after the colon, uses tokenizer special tokens and right padding, with no extra EOS. Mistral and GTE insert a space before the text, append EOS and left-pad; GTE disables automatic special tokens and uses bidirectional attention. Native pooling takes the last valid token. Intermediate states are measured before final-model normalization.

Content mean averages text-span tokens, excluding prompts, special tokens and padding; valid mean includes every non-padding token. Empty content uses \AttentionSquared{}. For \AttentionSquared{}, we retain the backbone attention implementation and compute only the pooling-position row from its Q/K projections, respecting normalization, positional encoding and grouped-query attention. Its head average weights the block-output states. Each readout is L2-normalized and receives its own ridge map (Appendix~\ref{app:calib}).

{\small\AppendixTableStyle\renewcommand{\arraystretch}{1.00}
\begin{longtable}{@{\extracolsep{\fill}}lccc@{}}
\caption{Anchor composition. The held-out rows are diagnostics only.}\label{tab:anchors}\\
\toprule
Anchor corpus & Total anchors & Fitting anchors & Held-out anchors \\\midrule\endfirsthead
\multicolumn{4}{l}{\tablename~\thetable{} (continued)}\\
\toprule
Anchor corpus & Total anchors & Fitting anchors & Held-out anchors \\\midrule\endhead
\bottomrule\endfoot
SciFact & 3883 & 3510 & 373 \\*
NFCorpus & 2725 & 2449 & 276 \\*
FiQA & 43392 & 39041 & 4351 \\
\end{longtable}}

Of 50,000 unlabeled document anchors, 45,000 fit each map and 5,000 are held out. One map per model, exit and readout serves all seven datasets. Four datasets supply no anchors but retain equal weight in the macro average; they were seen during the project and are not new blind test domains.

{\small\AppendixTableStyle\renewcommand{\arraystretch}{1.00}
\begin{longtable}{@{\extracolsep{\fill}}lcc@{}}
\caption{Query splits shared across target-model evaluations.}\label{tab:splits}\\
\toprule
Dataset & Development queries & Test queries \\\midrule\endfirsthead
\multicolumn{3}{l}{\tablename~\thetable{} (continued)}\\
\toprule
Dataset & Development queries & Test queries \\\midrule\endhead
\bottomrule\endfoot
SciFact & 60 & 240 \\*
NFCorpus & 65 & 258 \\*
FiQA & 130 & 518 \\*
SciDocs & 200 & 800 \\*
TREC-COVID & 10 & 40 \\*
Touch\'{e}-2020 & 10 & 39 \\*
Quora & 2000 & 8000 \\
\end{longtable}}

FP32 inner-product scores are ordered by descending score and then descending document-ID string to resolve ties, including at the top-1000 boundary. We report nDCG@10 and Recall@100/1000. Bootstrap procedures are given in Appendix~\ref{app:protocol}.

\paragraph{Calibration cost.}
Each map stores $d_xd_z$ entries, two means and a scale. The Qwen 4B matrix occupies 25 MiB in FP32. Fitting a map to 45,000 precomputed anchor pairs takes 1.97--2.40 s on an RTX 5080; anchor encoding and retrieval evaluation are excluded. The complete query-encoding measurements use an A800-SXM4-40GB (Appendix~\ref{app:timing}).

Supplementary Mistral L1--L7 single-vector measurements use an RTX 5080 (Table~\ref{tab:depth-all-mistral}). At L12, differences from the archived evaluation are below 0.006 nDCG per dataset, with some query rankings differing.

\subsection{Absolute metrics and aggregation sensitivity}\label{app:metrics}\label{app:reuse-detail}
Tables~\ref{tab:metrics-qwen}--\ref{tab:metrics-gte} use analytic-scale ridge calibration except for the full-depth native reference. The small encoder is Qwen3-Embedding-0.6B at full depth, calibrated separately to each target index. Scores average datasets equally; retention averages per-dataset ratios to the target model\textquotesingle s full-depth reference (1.0000 = 100\%).

{\small\AppendixTableStyle\renewcommand{\arraystretch}{1.00}
\begin{longtable}{@{\extracolsep{\fill}}lcccccc@{}}
\caption{Qwen 4B: seven-dataset retrieval against the full-depth document index. All query readouts except the full-depth reference include calibration. Retention is a ratio; 1.0000 denotes 100\%.}\label{tab:metrics-qwen}\\
\toprule
 & \multicolumn{2}{c}{nDCG@10} & \multicolumn{2}{c}{Recall@100} & \multicolumn{2}{c}{Recall@1000} \\
\cmidrule(lr){2-3}\cmidrule(lr){4-5}\cmidrule(lr){6-7}
Readout and exit & Score & \shortstack{Retention\\(ratio)} & Score & \shortstack{Retention\\(ratio)} & Score & \shortstack{Retention\\(ratio)} \\\midrule\endfirsthead
\multicolumn{7}{l}{\tablename~\thetable{} (continued)}\\
\toprule
 & \multicolumn{2}{c}{nDCG@10} & \multicolumn{2}{c}{Recall@100} & \multicolumn{2}{c}{Recall@1000} \\
\cmidrule(lr){2-3}\cmidrule(lr){4-5}\cmidrule(lr){6-7}
Readout and exit & Score & \shortstack{Retention\\(ratio)} & Score & \shortstack{Retention\\(ratio)} & Score & \shortstack{Retention\\(ratio)} \\\midrule\endhead
\bottomrule\endfoot
Full-depth native & 0.5456 & 1.0000 & 0.6275 & 1.0000 & 0.8442 & 1.0000 \\*
Qwen 0.6B + calibration & 0.4812 & 0.8630 & 0.5853 & 0.9086 & 0.8135 & 0.9583 \\*
Native pooling L22 & 0.1964 & 0.3353 & 0.4060 & 0.5508 & 0.6581 & 0.7459 \\
\AttentionSquared{} L22 & 0.4541 & 0.8097 & 0.5752 & 0.8780 & 0.7991 & 0.9355 \\
Valid-token mean L22 & 0.1957 & 0.3190 & 0.3487 & 0.4892 & 0.5820 & 0.6688 \\
Content-token mean L22 & 0.4402 & 0.7922 & 0.5697 & 0.8638 & 0.7913 & 0.9238 \\
Native pooling L24 & 0.4355 & 0.7760 & 0.5662 & 0.8559 & 0.7889 & 0.9225 \\
\AttentionSquared{} L24 & 0.4946 & 0.8944 & 0.5975 & 0.9279 & 0.8178 & 0.9622 \\
Valid-token mean L24 & 0.2760 & 0.4595 & 0.4341 & 0.6269 & 0.6650 & 0.7680 \\
Content-token mean L24 & 0.4684 & 0.8416 & 0.5811 & 0.8934 & 0.8034 & 0.9412 \\
Native pooling L25 & 0.4744 & 0.8529 & 0.5946 & 0.9142 & 0.8140 & 0.9555 \\
\AttentionSquared{} L25 & 0.5047 & 0.9157 & 0.6081 & 0.9475 & 0.8234 & 0.9694 \\
Valid-token mean L25 & 0.3264 & 0.5597 & 0.4807 & 0.7026 & 0.7030 & 0.8146 \\
Content-token mean L25 & 0.4761 & 0.8552 & 0.5848 & 0.9005 & 0.8060 & 0.9455 \\
\end{longtable}}

{\small\AppendixTableStyle\renewcommand{\arraystretch}{1.00}
\begin{longtable}{@{\extracolsep{\fill}}lcccccc@{}}
\caption{Mistral 7B: seven-dataset retrieval against the full-depth document index. All query readouts except the full-depth reference include calibration. Retention is a ratio; 1.0000 denotes 100\%.}\label{tab:metrics-mistral}\\
\toprule
 & \multicolumn{2}{c}{nDCG@10} & \multicolumn{2}{c}{Recall@100} & \multicolumn{2}{c}{Recall@1000} \\
\cmidrule(lr){2-3}\cmidrule(lr){4-5}\cmidrule(lr){6-7}
Readout and exit & Score & \shortstack{Retention\\(ratio)} & Score & \shortstack{Retention\\(ratio)} & Score & \shortstack{Retention\\(ratio)} \\\midrule\endfirsthead
\multicolumn{7}{l}{\tablename~\thetable{} (continued)}\\
\toprule
 & \multicolumn{2}{c}{nDCG@10} & \multicolumn{2}{c}{Recall@100} & \multicolumn{2}{c}{Recall@1000} \\
\cmidrule(lr){2-3}\cmidrule(lr){4-5}\cmidrule(lr){6-7}
Readout and exit & Score & \shortstack{Retention\\(ratio)} & Score & \shortstack{Retention\\(ratio)} & Score & \shortstack{Retention\\(ratio)} \\\midrule\endhead
\bottomrule\endfoot
Full-depth native & 0.5075 & 1.0000 & 0.5709 & 1.0000 & 0.7776 & 1.0000 \\*
Qwen 0.6B + calibration & 0.3831 & 0.7571 & 0.5050 & 0.8491 & 0.7317 & 0.9236 \\*
Native pooling L18 & 0.2626 & 0.4995 & 0.4375 & 0.6851 & 0.6598 & 0.8135 \\
\AttentionSquared{} L18 & 0.4355 & 0.8370 & 0.5307 & 0.8906 & 0.7484 & 0.9529 \\
Valid-token mean L18 & 0.0940 & 0.1753 & 0.1857 & 0.2794 & 0.3513 & 0.4301 \\
Content-token mean L18 & 0.4134 & 0.8086 & 0.5296 & 0.8920 & 0.7473 & 0.9466 \\
Native pooling L20 & 0.3945 & 0.7558 & 0.5163 & 0.8500 & 0.7246 & 0.9108 \\
\AttentionSquared{} L20 & 0.4607 & 0.8909 & 0.5486 & 0.9310 & 0.7577 & 0.9654 \\
Valid-token mean L20 & 0.1583 & 0.3028 & 0.2457 & 0.3870 & 0.4206 & 0.5221 \\
Content-token mean L20 & 0.4508 & 0.8879 & 0.5505 & 0.9446 & 0.7591 & 0.9681 \\
Native pooling L22 & 0.4715 & 0.9138 & 0.5501 & 0.9383 & 0.7608 & 0.9690 \\
\AttentionSquared{} L22 & 0.4654 & 0.9114 & 0.5504 & 0.9416 & 0.7546 & 0.9583 \\
Valid-token mean L22 & 0.1992 & 0.3846 & 0.2892 & 0.4769 & 0.4805 & 0.6007 \\
Content-token mean L22 & 0.4566 & 0.8965 & 0.5553 & 0.9609 & 0.7635 & 0.9757 \\
\end{longtable}}

{\small\AppendixTableStyle\renewcommand{\arraystretch}{1.00}
\begin{longtable}{@{\extracolsep{\fill}}lcccccc@{}}
\caption{GTE 7B: seven-dataset retrieval against the full-depth document index. All query readouts except the full-depth reference include calibration. Retention is a ratio; 1.0000 denotes 100\%.}\label{tab:metrics-gte}\\
\toprule
 & \multicolumn{2}{c}{nDCG@10} & \multicolumn{2}{c}{Recall@100} & \multicolumn{2}{c}{Recall@1000} \\
\cmidrule(lr){2-3}\cmidrule(lr){4-5}\cmidrule(lr){6-7}
Readout and exit & Score & \shortstack{Retention\\(ratio)} & Score & \shortstack{Retention\\(ratio)} & Score & \shortstack{Retention\\(ratio)} \\\midrule\endfirsthead
\multicolumn{7}{l}{\tablename~\thetable{} (continued)}\\
\toprule
 & \multicolumn{2}{c}{nDCG@10} & \multicolumn{2}{c}{Recall@100} & \multicolumn{2}{c}{Recall@1000} \\
\cmidrule(lr){2-3}\cmidrule(lr){4-5}\cmidrule(lr){6-7}
Readout and exit & Score & \shortstack{Retention\\(ratio)} & Score & \shortstack{Retention\\(ratio)} & Score & \shortstack{Retention\\(ratio)} \\\midrule\endhead
\bottomrule\endfoot
Full-depth native & 0.5651 & 1.0000 & 0.6395 & 1.0000 & 0.8457 & 1.0000 \\*
Qwen 0.6B + calibration & 0.4839 & 0.8650 & 0.5870 & 0.8963 & 0.8097 & 0.9507 \\*
Native pooling L16 & 0.1667 & 0.2507 & 0.3660 & 0.4888 & 0.6339 & 0.7225 \\
\AttentionSquared{} L16 & 0.4864 & 0.8531 & 0.5997 & 0.9129 & 0.8231 & 0.9683 \\
Valid-token mean L16 & 0.3651 & 0.6120 & 0.5249 & 0.7854 & 0.7685 & 0.8995 \\
Content-token mean L16 & 0.4971 & 0.8714 & 0.6050 & 0.9244 & 0.8250 & 0.9704 \\
Native pooling L21 & 0.2852 & 0.4732 & 0.4888 & 0.6794 & 0.7331 & 0.8451 \\
\AttentionSquared{} L21 & 0.4913 & 0.8534 & 0.6038 & 0.9200 & 0.8223 & 0.9673 \\
Valid-token mean L21 & 0.4284 & 0.7193 & 0.5721 & 0.8513 & 0.7969 & 0.9332 \\
Content-token mean L21 & 0.5032 & 0.8834 & 0.6093 & 0.9273 & 0.8248 & 0.9699 \\
Native pooling L23 & 0.5032 & 0.8818 & 0.6134 & 0.9361 & 0.8265 & 0.9727 \\
\AttentionSquared{} L23 & 0.5305 & 0.9283 & 0.6213 & 0.9576 & 0.8334 & 0.9833 \\
Valid-token mean L23 & 0.4946 & 0.8488 & 0.6079 & 0.9276 & 0.8255 & 0.9725 \\
Content-token mean L23 & 0.5267 & 0.9299 & 0.6204 & 0.9557 & 0.8332 & 0.9825 \\
\end{longtable}}

Aggregation matters: at Qwen L25, the mean of per-dataset retention ratios is 91.57\%, while the ratio of macro nDCG means is 92.51\%. The corresponding gains over content mean are 6.05 and 5.24 pp. We use the former throughout; the absolute macro nDCG gain is 0.0286.

{\small\AppendixTableStyle\renewcommand{\arraystretch}{1.00}
\begin{longtable}{@{\extracolsep{\fill}}lccccc@{}}
\caption{Qwen 4B, layer 25: seven-dataset quality with calibrated attention and content-token mean pooling. Gain is attention minus content mean in nDCG@10 retention points, with pointwise 95\% intervals from 5,000 paired resamples per dataset and resampled full-depth denominators.}\label{tab:domain-l25}\label{tab:domain-ci}\label{app:domain-ci}\\
\toprule
Dataset & \shortstack{Test\\queries} & \shortstack{Attention\\nDCG@10} & \shortstack{Content mean\\nDCG@10} & \shortstack{Attention\\retention (ratio)} & \shortstack{Gain (pp)\\{[95\% CI]}} \\
\midrule\endfirsthead
\multicolumn{6}{l}{\tablename~\thetable{} (continued)}\\
\toprule
Dataset & \shortstack{Test\\queries} & \shortstack{Attention\\nDCG@10} & \shortstack{Content mean\\nDCG@10} & \shortstack{Attention\\retention (ratio)} & \shortstack{Gain (pp)\\{[95\% CI]}} \\
\midrule\endhead
\bottomrule\endfoot
SciFact & 240 & 0.7433 & 0.7161 & 0.9658 & 3.5329 [+0.596, +6.468] \\
NFCorpus & 258 & 0.3841 & 0.3450 & 0.9574 & 9.7343 [+6.049, +13.930] \\
FiQA & 518 & 0.5180 & 0.4677 & 0.9273 & 9.0141 [+5.916, +12.124] \\
SciDocs & 800 & 0.2111 & 0.1863 & 0.8457 & 9.9357 [+6.688, +13.354] \\
TREC-COVID & 40 & 0.5815 & 0.5622 & 0.8428 & 2.8083 [-5.540, +11.626] \\
Touch\'{e}-2020 & 39 & 0.2434 & 0.2322 & 0.9046 & 4.1481 [-5.246, +12.892] \\
Quora & 8000 & 0.8518 & 0.8235 & 0.9666 & 3.2115 [+2.786, +3.639] \\
\end{longtable}}

\begin{table}[!htbp]\centering\small
\caption{Pointwise 95\% intervals for retained nDCG@10 (\%) at the nine server configurations. Recall and timing are in Table~\ref{tab:quality-cost-main}; the paired bootstrap resamples the full-depth denominator.}\label{tab:retention-intervals}
\AppendixTableStyle\renewcommand{\arraystretch}{1.00}
\begin{tabular*}{\linewidth}{@{\extracolsep{\fill}}lcc@{}}\toprule
Model & Exit & Retained nDCG@10 [95\% interval] \\
\midrule
Qwen 4B & L22 & 81.0 [78.8, 83.1] \\
 & L24 & 89.4 [87.3, 91.5] \\
 & L25 & 91.6 [89.7, 93.4] \\
Mistral & L18 & 83.7 [81.5, 86.0] \\
 & L20 & 89.1 [87.5, 90.7] \\
 & L22 & 91.1 [89.5, 92.8] \\
GTE & L16 & 85.3 [82.8, 88.0] \\
 & L21 & 85.3 [82.9, 87.9] \\
 & L23 & 92.8 [90.2, 96.0] \\
\bottomrule\end{tabular*}
\end{table}

\subsection{Attention versus mean-pooling baselines}\label{app:pooling} Valid-token mean averages all non-padding tokens; content-token mean excludes prompts, special tokens and padding. Each readout has its own calibration map, so differences compare calibrated systems.

{\small\AppendixTableStyle\renewcommand{\arraystretch}{1.00}
\begin{longtable}{@{\extracolsep{\fill}}lclcc@{}}
\caption{Attention readout versus mean-pooling baselines on seven datasets. Differences are \AttentionSquared{} minus the named baseline in nDCG@10 retention percentage points (pp); positive values favor attention. Intervals use the eighteen-comparison Bonferroni adjustment.}\label{tab:pool-all}\\
\toprule
Model & \shortstack{Exit\\layer} & Baseline pooling & \shortstack{Retention\\difference (pp)} & \shortstack{Bonferroni-adjusted\\interval (pp)} \\\midrule\endfirsthead
\multicolumn{5}{l}{\tablename~\thetable{} (continued)}\\
\toprule
Model & \shortstack{Exit\\layer} & Baseline pooling & \shortstack{Retention\\difference (pp)} & \shortstack{Bonferroni-adjusted\\interval (pp)} \\\midrule\endhead
\bottomrule\endfoot
Qwen 4B & L22 & Valid-token mean & +49.077 & [+44.965, +52.782] \\*
Qwen 4B & L22 & Content-token mean & +1.751 & [-1.388, +4.670] \\*
Qwen 4B & L24 & Valid-token mean & +43.491 & [+39.238, +47.597] \\
Qwen 4B & L24 & Content-token mean & +5.279 & [+1.607, +8.527] \\
Qwen 4B & L25 & Valid-token mean & +35.604 & [+30.627, +40.175] \\
Qwen 4B & L25 & Content-token mean & +6.055 & [+2.945, +9.055] \\
Mistral 7B & L18 & Valid-token mean & +66.170 & [+62.318, +70.379] \\
Mistral 7B & L18 & Content-token mean & +2.841 & [-0.447, +6.670] \\
Mistral 7B & L20 & Valid-token mean & +58.803 & [+54.702, +62.953] \\
Mistral 7B & L20 & Content-token mean & +0.295 & [-2.641, +3.490] \\
Mistral 7B & L22 & Valid-token mean & +52.675 & [+48.354, +56.838] \\
Mistral 7B & L22 & Content-token mean & +1.487 & [-1.243, +4.166] \\
GTE 7B & L16 & Valid-token mean & +24.108 & [+19.796, +28.998] \\
GTE 7B & L16 & Content-token mean & -1.833 & [-4.473, +0.846] \\
GTE 7B & L21 & Valid-token mean & +13.416 & [+9.608, +18.120] \\
GTE 7B & L21 & Content-token mean & -2.994 & [-6.013, -0.305] \\
GTE 7B & L23 & Valid-token mean & +7.946 & [+4.815, +12.821] \\
GTE 7B & L23 & Content-token mean & -0.166 & [-3.737, +3.093] \\
\end{longtable}}

\subsection{Small encoder comparisons}\label{app:small} Qwen3-Embedding-0.6B runs at full depth with a separate map for each target index. These nine analytic-scale quality comparisons have unadjusted pointwise intervals; they use no test-selected recipe and have no matched cross-model timing.

{\small\AppendixTableStyle\renewcommand{\arraystretch}{1.00}
\begin{longtable}{@{\extracolsep{\fill}}lccc@{}}
\caption{Calibrated early-exit \AttentionSquared{} versus full-depth Qwen 0.6B calibrated to the same index. Differences are attention minus the small encoder in nDCG@10 retention percentage points (pp). Positive values favor attention; intervals are unadjusted.}\label{tab:small-all}\\
\toprule
Target index model & Exit layer & \shortstack{Retention\\difference (pp)} & \shortstack{Pointwise interval\\(pp; unadjusted)} \\\midrule\endfirsthead
\multicolumn{4}{l}{\tablename~\thetable{} (continued)}\\
\toprule
Target index model & Exit layer & \shortstack{Retention\\difference (pp)} & \shortstack{Pointwise interval\\(pp; unadjusted)} \\\midrule\endhead
\bottomrule\endfoot
Qwen 4B & L22 & -5.330 & [-7.801, -2.913] \\*
Qwen 4B & L24 & +3.133 & [+0.949, +5.226] \\*
Qwen 4B & L25 & +5.270 & [+3.076, +7.411] \\*
Mistral 7B & L18 & +7.997 & [+5.468, +10.647] \\*
Mistral 7B & L20 & +13.378 & [+11.007, +15.745] \\*
Mistral 7B & L22 & +15.431 & [+13.119, +17.590] \\*
GTE 7B & L16 & -1.197 & [-4.805, +1.942] \\*
GTE 7B & L21 & -1.158 & [-4.763, +1.971] \\*
GTE 7B & L23 & +6.325 & [+2.650, +9.700] \\
\end{longtable}}

\subsection{Raw and calibrated neighboring-method controls}\label{app:neighbors}

The Quora study fixes Qwen L27 and its full-depth index. Ditto varies three blocks, four heads and last/first--last pooling; Token Prepending (TP) varies three update endpoints and last/content pooling; Hierarchical Token Prepending (HTP) varies three endpoints and one/two sentence groups. Raw, unit-scale and analytic-scale variants yield 108 candidates. Each family is selected on 2,000 development queries and evaluated on 8,000 test queries; \AttentionSquared{} with analytic scaling is fixed. These are common-exit adaptations, not reproductions of the original benchmarks. The table gives development nDCG; Table~\ref{tab:neighbors} reports test comparisons with a three-family adjustment.

{\small\AppendixTableStyle\renewcommand{\arraystretch}{1.00}
\begin{tabular*}{\linewidth}{@{\extracolsep{\fill}}lcccc@{}}
\toprule
Method & Candidates & \shortstack{No\\calibration} & \shortstack{Calibration\\unit scale} & \shortstack{Calibration\\analytic scale} \\
\midrule
DITTO & 72 & 0.026 & 0.433 & 0.588 \\
TP & 18 & 0.510 & 0.839 & 0.840 \\
HTP & 18 & 0.561 & 0.850 & 0.849 \\
\bottomrule
\end{tabular*}}

The selected configurations are Ditto (block 14, head 0, first--last, $\hat\alpha$), TP (endpoint 8, content mean, $\hat\alpha$), and HTP (one group, endpoint 27, $\alpha=1$). Test results are in Table~\ref{tab:neighbors}.

\begin{table}[!htbp]\centering\small\AppendixTableStyle\renewcommand{\arraystretch}{1.00}
\caption{Qwen 4B L27 on Quora: calibration restores compatibility with the fixed full-depth index. All entries are absolute scores.}\label{tab:raw}
\begin{tabular*}{\linewidth}{@{\extracolsep{\fill}}lcccccc@{}}\toprule
 & \multicolumn{3}{c}{No calibration} & \multicolumn{3}{c}{Analytic-scale calibration} \\\cmidrule(lr){2-4}\cmidrule(lr){5-7}
Readout & nDCG@10 & \shortstack{Recall\\at 100} & \shortstack{Recall\\at 1000} & nDCG@10 & \shortstack{Recall\\at 100} & \shortstack{Recall\\at 1000} \\
\midrule
Native & 0.421986 & 0.825475 & 0.959126 & 0.825768 & 0.993458 & 0.999875 \\
\AttentionSquared{} & 0.000000 & 0.001358 & 0.010134 & 0.850112 & 0.995878 & 0.999886 \\
Content-token mean & 0.491112 & 0.883239 & 0.979819 & 0.835081 & 0.990773 & 0.999519 \\
\bottomrule\end{tabular*}\end{table}

\paragraph{Intermediate exits on Mistral.}
Table~\ref{tab:mistral-mid-neighbors} extends the comparison to L18/L20. All readouts receive their own map from the same 45,000 anchors and use $\hat\alpha$; each external family is selected by mean development nDCG over SciFact/SciDocs (60/200 queries), then evaluated on 240/800 test queries. This separate retrospective A40 run uses frozen A800 full-depth indexes. After cross-device exact replay failed, the rerun used documented deviation monitoring; it is a descriptive comparison, not a qualified replication.

\begin{table}[!htbp]\centering\small\AppendixTableStyle\renewcommand{\arraystretch}{1.00}
\caption{Mistral 7B: calibrated query readouts against the same full-depth index. Cells are test nDCG@10. TP is Token Prepending; HTP is Hierarchical Token Prepending. This retrospective panel is descriptive (protocol below).}\label{tab:mistral-mid-neighbors}
\begin{tabular*}{\linewidth}{@{\extracolsep{\fill}}lcccc@{}}\toprule
& \multicolumn{2}{c}{L18} & \multicolumn{2}{c}{L20} \\
Readout & SciFact & SciDocs & SciFact & SciDocs \\
\midrule
Native & 0.2859 & 0.0538 & 0.5748 & 0.1020 \\
\AttentionSquared{} & 0.5669 & 0.1162 & 0.6719 & 0.1467 \\
Content-token mean & 0.5945 & 0.1313 & 0.6667 & 0.1560 \\
Valid-token mean & 0.3370 & 0.0348 & 0.4808 & 0.0714 \\
Ditto & 0.3204 & 0.0381 & 0.5189 & 0.0913 \\
TP & 0.6079 & 0.1326 & 0.6626 & 0.1552 \\
HTP & 0.6097 & 0.1376 & 0.6736 & 0.1598 \\
\bottomrule\end{tabular*}
\end{table}

HTP has the highest point estimates in this Mistral panel. Its gains over \AttentionSquared{} on SciDocs have adjusted intervals $[0.0109,0.0315]$ at L18 and $[0.0021,0.0245]$ at L20; both SciFact intervals include zero. These retrospective paired bootstrap intervals use 20,000 resamples and Bonferroni adjustment over three families, two exits and two datasets.

\paragraph{Readout cost.}
\AttentionSquared{} and content mean preserve the prefix input; attention additionally recomputes one pooling-position row. TP/HTP insert summary tokens and replace prefix states, with sentence grouping for HTP. This A40 panel has no matched TP/HTP timing; the A800 measurements below time the full attention-plus-calibration path.

\subsection{Measured encoding-time savings}\label{app:timing}
Table~\ref{tab:latency-summary} reports all timed configurations; quality is in Tables~\ref{tab:metrics-qwen}--\ref{tab:metrics-gte}.

{\small\AppendixTableStyle\renewcommand{\arraystretch}{1.00}
\begin{longtable}{@{\extracolsep{\fill}}lcccccc@{}}
\caption{Complete query-encoding time on A800 at batch size one, including readout and calibration. Times are medians in milliseconds; savings and speedups use the same-length full-depth reference and unrounded measurements.}\label{tab:latency-summary}\label{tab:timing-qwen}\label{tab:timing-mistral}\label{tab:timing-gte}\\
\toprule
Model & \shortstack{Exit\\layer} & \shortstack{Input length\\(tokens)} & \shortstack{Full depth\\(ms)} & \shortstack{\AttentionSquared{} + calibration\\(ms)} & \shortstack{Time saved\\(\%)} & Speedup \\
\midrule\endfirsthead
\multicolumn{7}{l}{\tablename~\thetable{} (continued)}\\
\toprule
Model & \shortstack{Exit\\layer} & \shortstack{Input length\\(tokens)} & \shortstack{Full depth\\(ms)} & \shortstack{\AttentionSquared{} + calibration\\(ms)} & \shortstack{Time saved\\(\%)} & Speedup \\
\midrule\endhead
\bottomrule\endfoot
Qwen & L22 & 32 & 74.88 & 47.02 & 37.2 & 1.59$\times$ \\*
Qwen & L22 & 128 & 69.92 & 46.29 & 33.8 & 1.51$\times$ \\*
Qwen & L24 & 32 & 74.88 & 51.26 & 31.5 & 1.46$\times$ \\
Qwen & L24 & 128 & 69.92 & 48.94 & 30.0 & 1.43$\times$ \\
Qwen & L25 & 32 & 74.88 & 52.07 & 30.5 & 1.44$\times$ \\
Qwen & L25 & 128 & 69.92 & 51.15 & 26.8 & 1.37$\times$ \\
Mistral & L18 & 32 & 56.30 & 33.71 & 40.1 & 1.67$\times$ \\
Mistral & L18 & 128 & 55.25 & 33.12 & 40.0 & 1.67$\times$ \\
Mistral & L20 & 32 & 56.30 & 37.03 & 34.2 & 1.52$\times$ \\
Mistral & L20 & 128 & 55.25 & 38.70 & 29.9 & 1.43$\times$ \\
Mistral & L22 & 32 & 56.30 & 41.53 & 26.2 & 1.36$\times$ \\
Mistral & L22 & 128 & 55.25 & 41.75 & 24.4 & 1.32$\times$ \\
Gte & L16 & 32 & 43.33 & 27.19 & 37.2 & 1.59$\times$ \\
Gte & L16 & 128 & 42.59 & 26.34 & 38.2 & 1.62$\times$ \\
Gte & L21 & 32 & 43.33 & 35.86 & 17.3 & 1.21$\times$ \\
Gte & L21 & 128 & 42.59 & 33.22 & 22.0 & 1.28$\times$ \\
Gte & L23 & 32 & 43.33 & 38.01 & 12.3 & 1.14$\times$ \\
Gte & L23 & 128 & 42.59 & 37.01 & 13.1 & 1.15$\times$ \\
\end{longtable}}

Measurements use an A800-SXM4-40GB at batch size one, BF16 execution, FP32 calibration, 20 warmups and 100 synchronized rounds, rotating methods within each input length. Timing includes the forward pass, readout, source normalization, map and output normalization, but excludes tokenization, content-mask preparation, transfer and search. Lengths 32 and 128 were timed in separate blocks; their unresolved absolute-time inversion precludes a length-scaling conclusion. Models and maps remain resident. These results measure query-encoding savings, not reduced memory use, document ingestion or end-to-end search.

\FloatBarrier
\section{Both-sided shallow retrieval and readout interpretation}\label{app:bilateral}

\subsection{Bilateral retrieval and document controls}
Both queries and documents use the chosen exit, readout and calibration. A map is shared between the two sides of a configuration and fitted separately for each model, exit and readout. The shallow document index is built once and searched by inner product. Calibration uses 45,000 query-like document anchors and 5,000 held-out rows; their full-depth targets remain an offline cost.

The three corpora are SciFact, NFCorpus and FiQA, with 240, 258 and 518 test queries. Shallow documents use the query-like template; Qwen's maximum length is 192. To separate this input change from the document representation, the input-matched control keeps each query fixed and encodes full-depth native documents with the shallow branch's prompt and truncation. The original deep index retains its document inputs. Anchor texts are drawn from these corpora rather than a verified text-disjoint source.

\paragraph{Full-depth reference scores.}
Retention averages the per-dataset ratios using the denominators below. These differ from the separate seven-dataset study.

{\small\AppendixTableStyle\renewcommand{\arraystretch}{1.00}
\begin{longtable}{@{\extracolsep{\fill}}lccc@{}}
\caption{Native full-depth nDCG@10 references for the three-dataset bilateral study. These denominators differ from the seven-dataset index-reuse study.}\label{tab:bilateral-den}\\
\toprule
Model & SciFact & NFCorpus & FiQA \\\midrule\endfirsthead
\multicolumn{4}{l}{\tablename~\thetable{} (continued)}\\
\toprule
Model & SciFact & NFCorpus & FiQA \\\midrule\endhead
\bottomrule\endfoot
Qwen 4B & 0.768567 & 0.400679 & 0.559520 \\*
Qwen 0.6B & 0.682644 & 0.359179 & 0.438068 \\*
Mistral & 0.707534 & 0.339126 & 0.507221 \\*
GTE 7B & 0.787721 & 0.394943 & 0.602645 \\
\end{longtable}}
Bilateral intervals are pointwise 95\%, using the fixed-denominator bootstrap in Appendix~\ref{app:protocol}. Complete depth grids are in Appendix~\ref{app:depth-framework}.

\subsection{Calibration scale under bilateral retrieval}
Holding the readout and map fixed separates the effect of analytic scaling from the recovery due to calibration. Table~\ref{tab:bilateral-scale} compares unit and analytic scales; uncalibrated baselines and complete analytic-scale depth results are in Appendix~\ref{app:depth-framework}.

{\small\AppendixTableStyle\renewcommand{\arraystretch}{1.00}
\begin{longtable}{@{\extracolsep{\fill}}lccccc@{}}
\caption{Bilateral scale ablation on three datasets. Cells are mean per-dataset nDCG@10 retention ratios (1 = 100\%). Each readout has its own map, held fixed across its two scale columns.}\label{tab:bilateral-scale}\label{tab:both-qwen}\label{tab:both-q06b}\label{tab:both-mistral}\label{tab:both-gte}\\
\toprule
Model & Exit & \shortstack{Native\\unit scale} & \shortstack{Native\\analytic scale} & \shortstack{Attention\\unit scale} & \shortstack{Attention\\analytic scale} \\
\midrule\endfirsthead
\multicolumn{6}{l}{\tablename~\thetable{} (continued)}\\
\toprule
Model & Exit & \shortstack{Native\\unit scale} & \shortstack{Native\\analytic scale} & \shortstack{Attention\\unit scale} & \shortstack{Attention\\analytic scale} \\
\midrule\endhead
\bottomrule\endfoot
Qwen 4B & 12 & 0.1616 & 0.1672 & 0.2205 & 0.2879 \\
Qwen 4B & 16 & 0.2255 & 0.2260 & 0.4997 & 0.5036 \\
Qwen 4B & 20 & 0.2455 & 0.2487 & 0.6443 & 0.6524 \\
Qwen 4B & 22 & 0.3265 & 0.3278 & 0.8026 & 0.8030 \\
Qwen 4B & 24 & 0.7543 & 0.7597 & 0.8530 & 0.8521 \\
Qwen 4B & 25 & 0.8370 & 0.8381 & 0.8749 & 0.8753 \\
Qwen 4B & 27 & 0.8772 & 0.8815 & 0.8968 & 0.8996 \\
Qwen 4B & 28 & 0.8757 & 0.8792 & 0.9068 & 0.9095 \\
Qwen 4B & 32 & 0.9296 & 0.9303 & 0.9380 & 0.9395 \\
Qwen 4B & 36 & 0.9503 & 0.9503 & 0.9516 & 0.9517 \\
\midrule
Qwen 0.6B & 12 & 0.1590 & 0.1619 & 0.3017 & 0.3405 \\
Qwen 0.6B & 16 & 0.1802 & 0.1803 & 0.5106 & 0.5152 \\
Qwen 0.6B & 20 & 0.5191 & 0.5197 & 0.8404 & 0.8461 \\
Qwen 0.6B & 22 & 0.8038 & 0.8030 & 0.8859 & 0.8849 \\
Qwen 0.6B & 24 & 0.8255 & 0.8259 & 0.8645 & 0.8713 \\
Qwen 0.6B & 28 & 0.9564 & 0.9564 & 0.9552 & 0.9554 \\
\midrule
Mistral 7B & 12 & 0.2941 & 0.2941 & 0.5763 & 0.6069 \\
Mistral 7B & 16 & 0.6530 & 0.6576 & 0.8067 & 0.8371 \\
Mistral 7B & 18 & 0.6750 & 0.6804 & 0.9025 & 0.9038 \\
Mistral 7B & 20 & 0.9038 & 0.9056 & 0.9591 & 0.9652 \\
Mistral 7B & 22 & 0.9846 & 0.9828 & 0.9530 & 0.9580 \\
Mistral 7B & 24 & 0.9893 & 0.9893 & 0.9682 & 0.9802 \\
Mistral 7B & 28 & 1.0025 & 1.0019 & 0.9936 & 0.9941 \\
Mistral 7B & 32 & 1.0084 & 1.0084 & 0.9791 & 0.9793 \\
\midrule
GTE 7B & 10 & 0.2013 & 0.2029 & 0.6845 & 0.6876 \\
GTE 7B & 12 & 0.1843 & 0.1822 & 0.6952 & 0.6911 \\
GTE 7B & 16 & 0.3042 & 0.3022 & 0.7922 & 0.7929 \\
GTE 7B & 22 & 0.7761 & 0.7756 & 0.8576 & 0.8629 \\
GTE 7B & 28 & 0.9653 & 0.9645 & 0.9646 & 0.9649 \\
\end{longtable}}
\subsection{Readout gains and document-side effects}
The two contrasts in Table~\ref{tab:bilateral-contrasts} distinguish changing the calibrated readout from changing the document representation. Both benefits vary with model and depth; input-matched document controls follow below.

{\small\AppendixTableStyle\renewcommand{\arraystretch}{1.00}
\begin{longtable}{@{\extracolsep{\fill}}lccc@{}}
\caption{Three-dataset paired changes in nDCG@10 retention points, with pointwise 95\% intervals. The readout contrast uses bilateral analytic-scale calibration. The document contrast fixes the calibrated attention query and map; positive values favor the original full-depth index. Absolute scores are in Appendix~\ref{app:depth-framework}.}\label{tab:bilateral-contrasts}\label{tab:both-ci-qwen}\label{tab:both-ci-q06b}\label{tab:both-ci-mistral}\label{tab:both-ci-gte}\\
\toprule
Model & Exit & \shortstack{Attention $-$ native\\gain (pp) [95\% CI]} & \shortstack{Deep $-$ shallow documents\\difference (pp) [95\% CI]} \\
\midrule\endfirsthead
\multicolumn{4}{l}{\tablename~\thetable{} (continued)}\\
\toprule
Model & Exit & \shortstack{Attention $-$ native\\gain (pp) [95\% CI]} & \shortstack{Deep $-$ shallow documents\\difference (pp) [95\% CI]} \\
\midrule\endhead
\bottomrule\endfoot
Qwen 4B & 12 & +12.07 [+9.69, +14.53] & +12.02 [+8.74, +15.34] \\
Qwen 4B & 16 & +27.76 [+24.55, +31.07] & +10.53 [+7.12, +13.82] \\
Qwen 4B & 20 & +40.37 [+36.79, +43.98] & +11.28 [+8.23, +14.36] \\
Qwen 4B & 22 & +47.52 [+43.80, +51.39] & +4.90 [+2.66, +7.10] \\
Qwen 4B & 24 & +9.24 [+7.08, +11.46] & +7.08 [+5.10, +8.93] \\
Qwen 4B & 25 & +3.72 [+1.90, +5.53] & +7.52 [+5.65, +9.31] \\
Qwen 4B & 27 & +1.81 [+0.22, +3.39] & +5.54 [+4.00, +7.09] \\
Qwen 4B & 28 & +3.03 [+1.38, +4.66] & +5.51 [+3.97, +6.99] \\
Qwen 4B & 32 & +0.92 [-0.07, +1.89] & +4.96 [+3.56, +6.29] \\
Qwen 4B & 36 & +0.14 [-0.30, +0.55] & +4.93 [+3.59, +6.19] \\
\midrule
Qwen 0.6B & 12 & +17.86 [+15.08, +20.68] & +11.35 [+7.84, +14.89] \\
Qwen 0.6B & 16 & +33.49 [+30.01, +37.17] & +12.14 [+8.96, +15.24] \\
Qwen 0.6B & 20 & +32.64 [+29.15, +36.42] & +4.17 [+1.72, +6.57] \\
Qwen 0.6B & 22 & +8.19 [+5.82, +10.64] & +4.41 [+2.54, +6.28] \\
Qwen 0.6B & 24 & +4.54 [+2.86, +6.32] & +5.53 [+3.49, +7.48] \\
Qwen 0.6B & 28 & -0.09 [-0.90, +0.68] & +5.07 [+3.50, +6.68] \\
\midrule
Mistral 7B & 12 & +31.28 [+27.70, +34.84] & -4.29 [-8.37, -0.21] \\
Mistral 7B & 16 & +17.95 [+15.10, +20.81] & -10.41 [-13.95, -6.70] \\
Mistral 7B & 18 & +22.34 [+19.27, +25.56] & -1.75 [-4.64, +1.25] \\
Mistral 7B & 20 & +5.95 [+3.60, +8.33] & -2.49 [-5.43, +0.46] \\
Mistral 7B & 22 & -2.48 [-4.52, -0.47] & -3.35 [-6.13, -0.48] \\
Mistral 7B & 24 & -0.91 [-2.93, +1.11] & -1.08 [-3.80, +1.67] \\
Mistral 7B & 28 & -0.77 [-2.45, +0.89] & -1.71 [-4.33, +0.86] \\
Mistral 7B & 32 & -2.91 [-4.29, -1.57] & -0.75 [-3.44, +1.84] \\
\midrule
GTE 7B & 10 & +48.48 [+44.93, +52.02] & +12.82 [+10.53, +15.18] \\
GTE 7B & 12 & +50.89 [+47.31, +54.55] & +12.27 [+9.90, +14.71] \\
GTE 7B & 16 & +49.06 [+45.29, +52.64] & +9.76 [+7.65, +11.87] \\
GTE 7B & 22 & +8.74 [+6.76, +10.78] & +5.86 [+3.99, +7.78] \\
GTE 7B & 28 & +0.04 [-0.68, +0.75] & +3.20 [+1.89, +4.51] \\
\end{longtable}}
\subsection{Input-matched deep documents and exact difference accounting}\label{app:matched-docs}\label{app:document-control}
With the query readout, map and scale fixed, let $Q_{\mathrm{shallow}}$ denote retention with shallow documents, $Q_{\mathrm{deep}}$ retention with the original full-depth index, and $Q_{\mathrm{matched}}$ retention with input-matched full-depth documents. Then
\[Q_{\mathrm{deep}}-Q_{\mathrm{shallow}}
=(Q_{\mathrm{deep}}-Q_{\mathrm{matched}})
+(Q_{\mathrm{matched}}-Q_{\mathrm{shallow}}).\tag{\thesection.1}\]
The first difference changes document inputs; the second captures the remaining document-representation difference, including depth, readout and calibration. This is an accounting decomposition rather than a causal attribution.

{\small\AppendixTableStyle\renewcommand{\arraystretch}{1.00}
\setlength{\tabcolsep}{2pt}\begin{longtable}{@{\extracolsep{\fill}}lcccccc@{}}
\caption{Document-input controls with the query, map and analytic scale fixed. The first three score columns are nDCG@10 retention ratios; the last two are differences in percentage points. Input change is original minus input-matched deep; representation change is input-matched deep minus shallow, with a pointwise 95\% interval.}\label{tab:input-matched}\\
\toprule
Model & \shortstack{Exit\\layer} & \shortstack{Shallow\\documents\\(ratio)} & \shortstack{Original\\deep index\\(ratio)} & \shortstack{Input-matched\\deep index\\(ratio)} & \shortstack{Input change\\(pp)} & \shortstack{Representation change\\(pp)\\{[95\% CI]}} \\\midrule\endfirsthead
\multicolumn{7}{l}{\tablename~\thetable{} (continued)}\\
\toprule
Model & \shortstack{Exit\\layer} & \shortstack{Shallow\\documents\\(ratio)} & \shortstack{Original\\deep index\\(ratio)} & \shortstack{Input-matched\\deep index\\(ratio)} & \shortstack{Input change\\(pp)} & \shortstack{Representation change\\(pp)\\{[95\% CI]}} \\\midrule\endhead
\bottomrule\endfoot
Qwen 4B & 12 & 0.2879 & 0.4081 & 0.3656 & +4.25 & +7.77 [+4.67, +10.86] \\*
Qwen 4B & 20 & 0.6524 & 0.7652 & 0.7205 & +4.47 & +6.81 [+4.10, +9.38] \\*
Qwen 4B & 22 & 0.8030 & 0.8520 & 0.8003 & +5.17 & -0.27 [-2.10, +1.66] \\*
Qwen 4B & 24 & 0.8521 & 0.9230 & 0.8648 & +5.82 & +1.27 [-0.36, +2.89] \\
Qwen 4B & 28 & 0.9095 & 0.9647 & 0.9129 & +5.17 & +0.34 [-0.91, +1.53] \\*
Qwen 0.6B & 16 & 0.5152 & 0.6366 & 0.5950 & +4.15 & +7.98 [+4.90, +11.04] \\*
Qwen 0.6B & 20 & 0.8461 & 0.8878 & 0.8315 & +5.63 & -1.47 [-3.53, +0.53] \\*
Qwen 0.6B & 22 & 0.8849 & 0.9290 & 0.8711 & +5.79 & -1.38 [-3.06, +0.26] \\
Mistral & 16 & 0.8371 & 0.7331 & 0.8132 & -8.01 & -2.40 [-5.14, +0.48] \\*
Mistral & 18 & 0.9038 & 0.8863 & 0.9143 & -2.80 & +1.05 [-1.24, +3.44] \\*
Mistral & 20 & 0.9652 & 0.9403 & 0.9680 & -2.77 & +0.28 [-1.88, +2.39] \\*
Mistral & 22 & 0.9580 & 0.9245 & 0.9647 & -4.02 & +0.67 [-1.03, +2.38] \\
\end{longtable}}
Matching document inputs reverses the Mistral L18/L20 point ordering relative to bilateral retrieval; the original deep-index differences have intervals spanning zero.

\paragraph{Anchor source at a fixed budget.}
For Qwen L22, we compare 5,000 mixed-corpus anchors with 5,000 anchors excluding the evaluated corpus, using three fixed subsets. Both queries and documents exit early. Table~\ref{tab:anchor-source-budget} reports absolute three-domain macro nDCG under separately replayed local references, not a replacement for the historical 45,000-anchor depth tables.

\begin{table}[!htbp]\centering\small\AppendixTableStyle\renewcommand{\arraystretch}{1.00}
\caption{Qwen 4B, layer 22: anchor-source control with queries and documents exiting together. Cells are absolute macro nDCG@10 across three fixed subsets. The difference is attention minus native pooling. The two fitted rows use separate maps for each readout; exclusion also uses a separate map per evaluated corpus.}\label{tab:anchor-source-budget}
\begin{tabular*}{\linewidth}{@{\extracolsep{\fill}}lcccc@{}}\toprule
Anchor source & \shortstack{Fitting\\anchors} & \shortstack{Native pooling\\nDCG@10} & \shortstack{Attention readout\\nDCG@10} & \shortstack{Attention $-$ native\\{[95\% CI]}} \\
\midrule
No calibration & 0 & 0.0104 & 0.0798 & +0.0695 [0.0561, 0.0825] \\
Mixed corpora & 5,000 & 0.0958 & 0.4403 & +0.3445 [0.3244, 0.3647] \\
Evaluated corpus excluded & 5,000 & 0.0450 & 0.4030 & +0.3580 [0.3373, 0.3789] \\
\bottomrule\end{tabular*}
\end{table}

Excluding the evaluated corpus lowers \AttentionSquared{} macro nDCG by 0.0373 (paired interval $[0.0291,0.0455]$), chiefly on FiQA (0.0986), while preserving its gain over calibrated native pooling. Unadjusted intervals use 5,000 paired within-dataset resamples with maps fixed; they exclude anchor-population uncertainty. The historical ridge floor affects readouts differently, so this retrospective comparison measures complete pipelines.

\subsection{Recall alongside nDCG}
Recall complements the ranking-focused nDCG comparisons by measuring relevant-document coverage at larger cutoffs. Table~\ref{tab:bilateral-recall} retains all measured Qwen configurations; the corresponding Mistral and GTE measurements are unavailable.

{\small\AppendixTableStyle\renewcommand{\arraystretch}{1.00}
\begin{longtable}{@{\extracolsep{\fill}}lclcc@{}}
\caption{Absolute bilateral Recall@100 and Recall@1000 on three datasets. Unit and analytic scales share a map within each readout. The corresponding nDCG results are in the depth tables.}\label{tab:bilateral-recall}\label{tab:both-metrics-qwen}\label{tab:both-metrics-q06b}\\
\toprule
Model & Exit & Readout and calibration & Recall@100 & Recall@1000 \\
\midrule\endfirsthead
\multicolumn{5}{l}{\tablename~\thetable{} (continued)}\\
\toprule
Model & Exit & Readout and calibration & Recall@100 & Recall@1000 \\
\midrule\endhead
\bottomrule\endfoot
Qwen 4B & 22 & Native pooling, no calibration & 0.0510 & 0.2576 \\
Qwen 4B & 22 & Native pooling, unit scale & 0.4792 & 0.7779 \\
Qwen 4B & 22 & Native pooling, analytic scale & 0.4730 & 0.7795 \\
Qwen 4B & 22 & \AttentionSquared{}, no calibration & 0.1908 & 0.4555 \\
Qwen 4B & 22 & \AttentionSquared{}, unit scale & 0.6586 & 0.8613 \\
Qwen 4B & 22 & \AttentionSquared{}, analytic scale & 0.6649 & 0.8618 \\
Qwen 4B & 24 & Native pooling, no calibration & 0.2053 & 0.5480 \\
Qwen 4B & 24 & Native pooling, unit scale & 0.6547 & 0.8634 \\
Qwen 4B & 24 & Native pooling, analytic scale & 0.6565 & 0.8660 \\
Qwen 4B & 24 & \AttentionSquared{}, no calibration & 0.3893 & 0.6396 \\
Qwen 4B & 24 & \AttentionSquared{}, unit scale & 0.6882 & 0.8773 \\
Qwen 4B & 24 & \AttentionSquared{}, analytic scale & 0.6893 & 0.8788 \\
Qwen 4B & 28 & Native pooling, no calibration & 0.6193 & 0.8369 \\
Qwen 4B & 28 & Native pooling, unit scale & 0.7011 & 0.8835 \\
Qwen 4B & 28 & Native pooling, analytic scale & 0.7019 & 0.8845 \\
Qwen 4B & 28 & \AttentionSquared{}, no calibration & 0.5642 & 0.7914 \\
Qwen 4B & 28 & \AttentionSquared{}, unit scale & 0.7082 & 0.8819 \\
Qwen 4B & 28 & \AttentionSquared{}, analytic scale & 0.7091 & 0.8829 \\
\midrule
Qwen 0.6B & 20 & Native pooling, no calibration & 0.2251 & 0.5500 \\
Qwen 0.6B & 20 & Native pooling, unit scale & 0.5087 & 0.7777 \\
Qwen 0.6B & 20 & Native pooling, analytic scale & 0.5097 & 0.7778 \\
Qwen 0.6B & 20 & \AttentionSquared{}, no calibration & 0.3538 & 0.6169 \\
Qwen 0.6B & 20 & \AttentionSquared{}, unit scale & 0.6188 & 0.8337 \\
Qwen 0.6B & 20 & \AttentionSquared{}, analytic scale & 0.6207 & 0.8360 \\
Qwen 0.6B & 22 & Native pooling, no calibration & 0.5385 & 0.7832 \\
Qwen 0.6B & 22 & Native pooling, unit scale & 0.6231 & 0.8403 \\
Qwen 0.6B & 22 & Native pooling, analytic scale & 0.6221 & 0.8400 \\
Qwen 0.6B & 22 & \AttentionSquared{}, no calibration & 0.5189 & 0.7661 \\
Qwen 0.6B & 22 & \AttentionSquared{}, unit scale & 0.6326 & 0.8475 \\
Qwen 0.6B & 22 & \AttentionSquared{}, analytic scale & 0.6335 & 0.8452 \\
\end{longtable}}
\subsection{Why a shared calibration can change bilateral similarity}\label{app:bilateral-theory}
For a fixed source readout and layer, set $y_x=W^\top(u(x)-\mu_x)$, $m=\mu_z$ and $v_x=\alpha y_x+m$, with all $v_x$ nonzero. The exact bilateral score is
\[
\frac{v_q^\top v_d}{\|v_q\|\|v_d\|}
=\frac{\alpha^2 y_q^\top y_d+\alpha m^\top(y_q+y_d)+\|m\|^2}
{\|\alpha y_q+m\|\|\alpha y_d+m\|}.\tag{\thesection.2}\label{eq:shared-bilateral-map}
\]
The centered term is $y_q^\top y_d=(u_q-\mu_x)^\top WW^\top(u_d-\mu_x)$, where $WW^\top$ is positive semidefinite. A shared ridge map can therefore change how source directions contribute to similarity. Mean restoration and normalization also affect scores. An orthogonal map without shifts preserves cosine similarity; ridge need not. Retrieval gains are measured empirically and do not isolate an individual term.

Proposition~\ref{prop:scale} and Theorem~\ref{thm:threshold} assume a fixed document index. In bilateral retrieval, document vectors and their norms also change with calibration. For normalized shallow vectors $z+e,d_j+f_j$, direct expansion gives
\begin{equation}\label{eq:bilateral-score}
\widehat s_j-s_j=e^\top d_j+z^\top f_j+e^\top f_j.
\end{equation}
Thus for $\gamma_{ij}=s_i-s_j$ and $\widehat\gamma_{ij}=\widehat s_i-\widehat s_j$,
\begin{equation}\label{eq:bilateral-margin}
\widehat\gamma_{ij}-\gamma_{ij}
=e^\top(d_i-d_j)+z^\top(f_i-f_j)+e^\top(f_i-f_j).
\end{equation}
Equation~\ref{eq:bilateral-margin} separates the margin change into query error, document error and their interaction. The latter two vanish when the index is fixed. Query-side reconstruction error alone therefore cannot characterize bilateral retrieval.

\subsection{Attention-squared means a second aggregation}\label{app:name}
\AttentionSquared{} reuses attention to aggregate the block outputs a second time; it does not generally square the attention matrix.

Let $A_h$ be an attention matrix for head $h$, $\bar A=H^{-1}\sum_h A_h$, and $H_{\rm out}$ the block-output matrix. Before final vector normalization, \AttentionSquared{} is exactly
\[u_{\rm pre}^\top=e_p^\top\bar A H_{\rm out}.\tag{\thesection.3}\]
Only the row $e_p^\top\bar A$ is needed for the readout. For a pre-normalized residual block with $T$ tokens, let $V_h\in\mathbb R^{T\times d_h}$ contain head $h$\textquotesingle s token value vectors and $O_h\in\mathbb R^{d_h\times d_{\mathrm{model}}}$ be its output projection. Then
\[H_{\rm out}=H_{\rm in}+\sum_h A_hV_hO_h+G,\]
where $G$ is the actual post-attention feed-forward/residual contribution. Then
\[u_{\rm pre}^\top=e_p^\top\bar A H_{\rm in}
+\sum_h e_p^\top\bar A A_hV_hO_h+e_p^\top\bar A G.\tag{\thesection.4}\]
Only a single-head block without residual or feed-forward paths reduces to $e_p^\top A^2VO$, where $V$ contains token values and $O$ is the output projection. This special case motivates the name; the full-block expression above defines the general readout. It is distinct from the trained gathering/distribution operator of A$^2$-Nets \citep{doubleattention}.

\subsection{Empirical connection to score-level theory}\label{app:empirical-theory}
The Quora analysis compares $\hat\alpha$ with $\alpha=1$ using the same map and 8,000 queries. The plot shows changes in centered score error, normalized by each query\textquotesingle s native score energy, against changes in nDCG. At L22, 928 of the 1,098 improved queries also have higher cosine and centered score errors (counting changes above $10^{-6}$).

\begin{figure}[!htbp]\centering
\includegraphics[width=\linewidth]{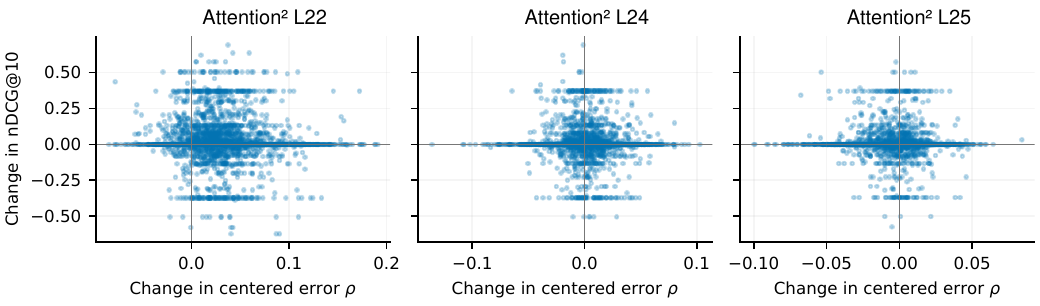}
\caption{Same-query retrieval and distortion changes, $\hat\alpha$ minus one. Upper-right points improve nDCG despite larger centered distortion. All 8,000 queries per panel are drawn; many have unchanged retrieval. This is an empirical mismatch between the surrogate and retrieval, not a frequency estimate of the arbitrarily small-error counterexample.}
\end{figure}
This example shows why average reconstruction error is insufficient to predict retrieval. Applying Theorem~\ref{thm:threshold} would additionally require margins and error projections for the same document pairs.

\FloatBarrier
\section{Additional depth, scale and transfer analyses}\label{app:additional}

\subsection{Scale, restored means and retrieval geometry}\label{app:scale-detail}

\begin{figure}[!htbp]\centering
\includegraphics[width=\linewidth]{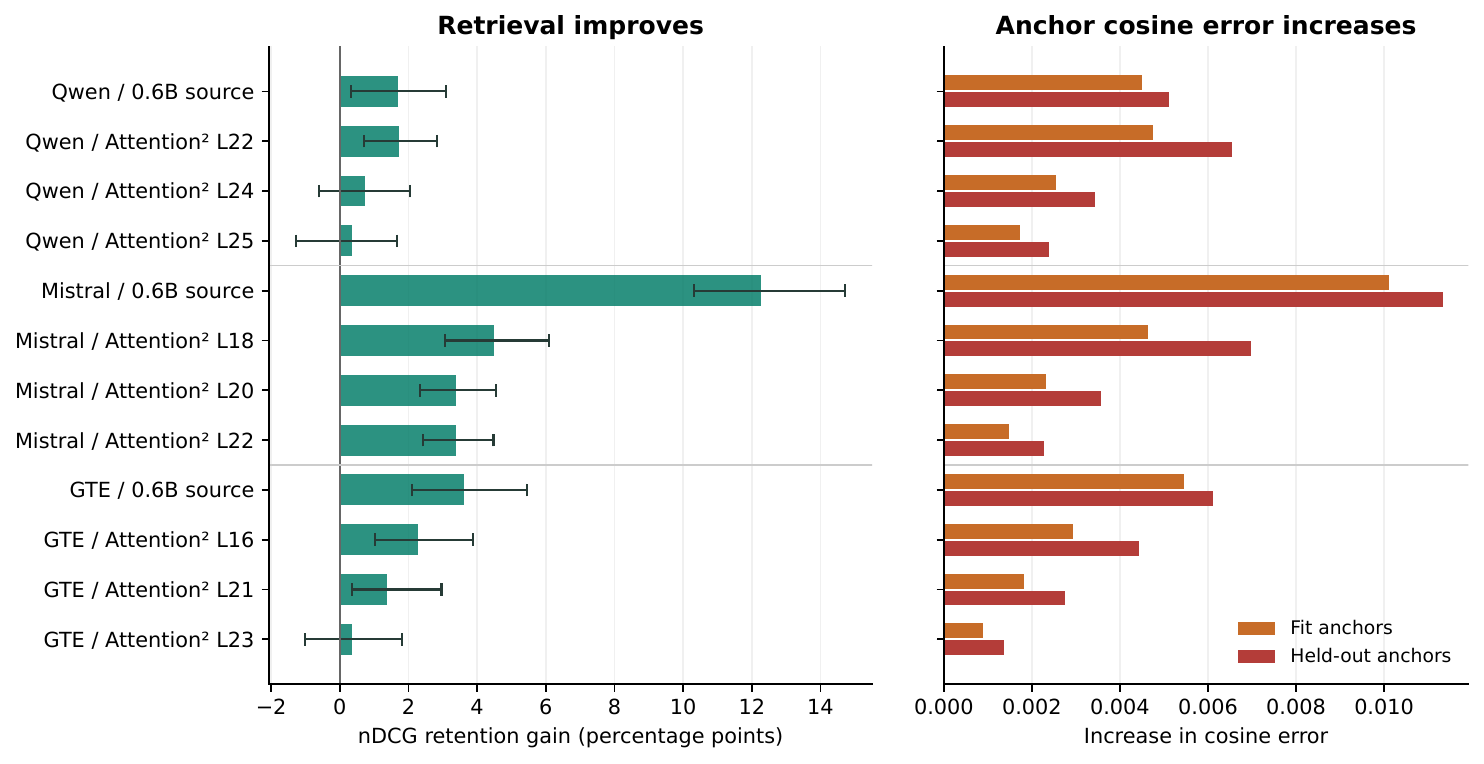}
\caption{\textbf{Analytic scaling improves retrieval while increasing anchor cosine error.} Each row fixes the map and both means and changes only $\alpha=1$ to $\hat\alpha$. Left: all twelve retrieval point gains are positive; nine intervals exclude zero after the original twelve-comparison adjustment. Right: fitting and held-out cosine errors increase in every case. The 0.6B rows align a small query encoder to the named target index. No fitted head or new optimization is introduced.}\label{fig:scale-geometry}
\end{figure}

\begin{table}[!htbp]\centering\small
\caption{\textbf{Fixed-map scale controls.} Qwen on the separate 8,000-query Quora study; nDCG retention (\%). Matrix and source/target means are fixed. The last column omits target-mean restoration consistently from the centered transform.}\label{tab:scale-controls}
\AppendixTableStyle\renewcommand{\arraystretch}{1.00}
\begin{tabular*}{\linewidth}{@{\extracolsep{\fill}}lccccc@{}}\toprule
 & & \multicolumn{4}{c}{nDCG@10 retention (\%)} \\\cmidrule(lr){3-6}
Readout and exit & \shortstack{Estimated\\scale $\hat\alpha$} & \shortstack{Unit scale\\$\alpha=1$} & \shortstack{Analytic scale\\$\alpha=\hat\alpha$} & \shortstack{Fixed scale\\$\alpha=1.5$} & \shortstack{Without target\\mean restoration} \\
\midrule
\AttentionSquared{} L22 & 1.380 & 89.3 & 90.4 & 90.5 & 87.1 \\
\AttentionSquared{} L24 & 1.270 & 95.4 & 95.7 & 95.6 & 92.8 \\
\AttentionSquared{} L25 & 1.219 & 96.4 & 96.7 & 96.5 & 94.1 \\
\AttentionSquared{} L27 & 1.191 & 96.1 & 96.5 & 96.5 & 94.3 \\
Native L24 & 1.386 & 81.8 & 84.5 & 84.8 & 80.5 \\
Native L27 & 1.243 & 93.3 & 93.7 & 93.7 & 90.3 \\
Content mean L27 & 1.234 & 94.7 & 94.8 & 94.6 & 91.8 \\
Qwen 0.6B L28 & 1.290 & 92.8 & 94.3 & 94.8 & 92.7 \\
\bottomrule\end{tabular*}
\par\smallskip\begin{minipage}{\linewidth}\footnotesize All eight configurations favor mean restoration. Fixed scale 1.5 is better for native L24 and Qwen 0.6B alignment; the other six comparisons are unresolved after adjustment. Thus $\hat\alpha$ is an unlabeled rule, not an estimated retrieval optimum. The 0.6B row maps its full-depth vector into the Qwen-4B index.\end{minipage}
\end{table}

For $q_\alpha=\operatorname{Normalize}(\alpha W^\top(x-\mu_x)+\mu_z)$,
removing target-mean restoration means using
$\operatorname{Normalize}(\alpha W^\top(x-\mu_x))$ consistently. A positive scalar
then cancels. 

Paired query-level distortion/quality diagnostics are in Appendix~\ref{app:empirical-theory}; the additional document-error and interaction terms for bilateral retrieval are derived in Appendix~\ref{app:bilateral-theory}.

\FloatBarrier
\section{Complete results across layers and retrieval settings}\label{app:depth-framework}
The tables report every measured layer, including reversals absent from representative main-text rows. Cells give macro nDCG@10 (mean per-dataset retention, \%). The bilateral tables compare uncalibrated readouts and calibrated combinations; fixed-index and combined-system results follow.

Token and bilateral results share the three-dataset full-depth references, but were obtained in separate evaluations; full-curve comparisons are descriptive. The token study used different stored precision, encoding batches and scoring implementation. Paired shallow comparisons are in Appendix~\ref{app:shallow-three}. The decoder tables include supplementary single-vector measurements below L8. On NFCorpus, native calibration at Qwen 0.6B L4--L6 and attention calibration at Mistral L2/L3 underperform their uncalibrated readouts; these diagnostic values are excluded from row maxima. The seven-dataset ladders use their own maps and references and remain separate from the later pooling comparison in Appendix~\ref{app:complete}.

\Needspace{12\baselineskip}
\subsection{Both queries and documents shallow: all measured depths}
{\small\AppendixTableStyle\renewcommand{\arraystretch}{1.00}\setlength{\tabcolsep}{3pt}
\begin{longtable}{@{}>{\centering\arraybackslash}p{.05\linewidth}*{5}{>{\centering\arraybackslash}p{\dimexpr.19\linewidth-6pt\relax}}@{}}
\caption{Qwen 4B: all layers with queries and documents exiting together, on three datasets. Cells give macro nDCG@10 (retention, \%). Bold marks the highest unrounded retention per row. Calibration uses a separate map for each readout.}\label{tab:depth-all-qwen}\\
\toprule
\shortstack{Exit\\layer} & \shortstack{Native pooling\\no calibration} & MaxSim & \shortstack{\AttentionSquared{}\\no calibration} & \shortstack{\AttentionSquared{}\\+ calibration} & \shortstack{Native pooling\\+ calibration} \\
\midrule\endfirsthead
\multicolumn{6}{l}{\tablename~\thetable{} (continued)}\\
\toprule
\shortstack{Exit\\layer} & \shortstack{Native pooling\\no calibration} & MaxSim & \shortstack{\AttentionSquared{}\\no calibration} & \shortstack{\AttentionSquared{}\\+ calibration} & \shortstack{Native pooling\\+ calibration} \\
\midrule\endhead
\bottomrule\endfoot
\bottomrule
\multicolumn{6}{@{}p{\linewidth}@{}}{\footnotesize The same fixed full-depth references are used across methods. Boldface does not imply statistical significance.}\\
\endlastfoot
1 & 0.009 (1.8) & 0.310 (\textbf{51.4}) & 0.013 (2.4) & 0.203 (33.4) & 0.071 (11.2) \\
2 & 0.008 (1.7) & 0.335 (\textbf{56.2}) & 0.005 (1.1) & 0.139 (23.6) & 0.068 (10.9) \\
3 & 0.005 (1.3) & 0.335 (\textbf{56.1}) & 0.006 (1.5) & 0.187 (31.2) & 0.062 (9.9) \\
4 & 0.005 (1.2) & 0.347 (\textbf{58.2}) & 0.006 (1.5) & 0.227 (38.9) & 0.086 (14.0) \\
5 & 0.005 (1.1) & 0.364 (\textbf{61.4}) & 0.009 (2.0) & 0.197 (34.4) & 0.082 (13.0) \\
6 & 0.006 (1.4) & 0.372 (\textbf{62.9}) & 0.005 (1.2) & 0.217 (37.5) & 0.066 (10.8) \\
7 & 0.006 (1.5) & 0.384 (\textbf{64.6}) & 0.007 (1.7) & 0.205 (36.6) & 0.094 (15.7) \\
8 & 0.006 (1.4) & 0.389 (\textbf{65.4}) & 0.004 (0.9) & 0.041 (6.9) & 0.070 (11.8) \\
9 & 0.006 (1.4) & 0.401 (\textbf{67.7}) & 0.005 (1.0) & 0.096 (15.6) & 0.066 (10.9) \\
10 & 0.006 (1.4) & 0.417 (\textbf{70.8}) & 0.004 (1.0) & 0.078 (12.9) & 0.074 (12.6) \\
11 & 0.006 (1.4) & 0.422 (\textbf{71.9}) & 0.003 (0.8) & 0.137 (22.7) & 0.089 (14.7) \\
12 & 0.006 (1.6) & 0.422 (\textbf{71.9}) & 0.006 (1.4) & 0.166 (28.8) & 0.097 (16.7) \\
13 & 0.007 (1.7) & 0.419 (\textbf{71.4}) & 0.007 (1.6) & 0.219 (37.5) & 0.132 (22.0) \\
14 & 0.006 (1.6) & 0.401 (\textbf{68.0}) & 0.005 (1.2) & 0.174 (29.7) & 0.124 (20.6) \\
15 & 0.007 (1.6) & 0.395 (\textbf{66.5}) & 0.006 (1.5) & 0.306 (51.9) & 0.156 (25.9) \\
16 & 0.007 (1.6) & 0.374 (\textbf{62.9}) & 0.006 (1.4) & 0.298 (50.4) & 0.138 (22.6) \\
17 & 0.007 (1.6) & 0.371 (\textbf{62.1}) & 0.008 (1.6) & 0.331 (57.0) & 0.140 (23.4) \\
18 & 0.007 (1.7) & 0.362 (\textbf{60.6}) & 0.014 (2.8) & 0.336 (57.7) & 0.157 (26.0) \\
19 & 0.008 (1.9) & 0.356 (\textbf{59.5}) & 0.014 (2.7) & 0.310 (52.8) & 0.158 (26.3) \\
20 & 0.008 (1.9) & 0.336 (56.2) & 0.004 (1.0) & 0.384 (\textbf{65.2}) & 0.147 (24.9) \\
21 & 0.011 (2.2) & 0.340 (56.8) & 0.047 (7.6) & 0.426 (\textbf{73.1}) & 0.179 (29.5) \\
22 & 0.010 (2.2) & 0.344 (57.5) & 0.066 (11.2) & 0.464 (\textbf{80.3}) & 0.196 (32.8) \\
23 & 0.017 (3.4) & 0.360 (60.6) & 0.035 (6.2) & 0.441 (\textbf{75.8}) & 0.235 (38.9) \\
24 & 0.050 (8.3) & 0.391 (65.9) & 0.168 (27.8) & 0.496 (\textbf{85.2}) & 0.449 (76.0) \\
25 & 0.228 (37.4) & 0.432 (73.6) & 0.169 (28.3) & 0.506 (\textbf{87.5}) & 0.489 (83.8) \\
26 & 0.247 (40.1) & 0.433 (73.4) & 0.236 (37.7) & 0.514 (\textbf{89.0}) & 0.497 (85.2) \\
27 & 0.350 (57.5) & 0.451 (76.9) & 0.214 (32.6) & 0.520 (\textbf{90.0}) & 0.512 (88.2) \\
28 & 0.403 (66.8) & 0.458 (78.3) & 0.348 (56.8) & 0.525 (\textbf{91.0}) & 0.511 (87.9) \\
29 & 0.407 (67.6) & 0.457 (77.9) & 0.387 (64.3) & 0.528 (\textbf{91.5}) & 0.513 (88.0) \\
30 & 0.486 (82.8) & 0.469 (80.6) & 0.364 (62.1) & 0.539 (\textbf{93.3}) & 0.535 (92.5) \\
31 & 0.488 (83.1) & 0.472 (81.1) & 0.386 (65.0) & 0.538 (\textbf{93.0}) & 0.537 (92.8) \\
32 & 0.498 (85.2) & 0.479 (82.3) & 0.405 (68.8) & 0.542 (\textbf{94.0}) & 0.536 (93.0) \\
33 & 0.505 (86.6) & 0.483 (83.1) & 0.320 (52.4) & 0.538 (93.3) & 0.540 (\textbf{93.6}) \\
34 & 0.505 (86.2) & 0.481 (82.7) & 0.316 (51.9) & 0.541 (\textbf{93.6}) & 0.541 (93.5) \\*
35 & 0.513 (87.9) & 0.481 (82.7) & 0.524 (90.5) & 0.551 (\textbf{95.4}) & 0.544 (94.1) \\*
36 & 0.549 (94.9) & 0.499 (86.2) & 0.548 (94.9) & 0.550 (\textbf{95.2}) & 0.549 (95.0) \\
\end{longtable}}

\Needspace{12\baselineskip}
{\small\AppendixTableStyle\renewcommand{\arraystretch}{1.00}\setlength{\tabcolsep}{3pt}
\begin{longtable}{@{}>{\centering\arraybackslash}p{.05\linewidth}*{5}{>{\centering\arraybackslash}p{\dimexpr.19\linewidth-6pt\relax}}@{}}
\caption{Mistral 7B: all layers with queries and documents exiting together, on three datasets. Cells give macro nDCG@10 (retention, \%). Bold marks the highest unrounded retention per row. Calibration uses a separate map for each readout.}\label{tab:depth-all-mistral}\\
\toprule
\shortstack{Exit\\layer} & \shortstack{Native pooling\\no calibration} & MaxSim & \shortstack{\AttentionSquared{}\\no calibration} & \shortstack{\AttentionSquared{}\\+ calibration} & \shortstack{Native pooling\\+ calibration} \\
\midrule\endfirsthead
\multicolumn{6}{l}{\tablename~\thetable{} (continued)}\\
\toprule
\shortstack{Exit\\layer} & \shortstack{Native pooling\\no calibration} & MaxSim & \shortstack{\AttentionSquared{}\\no calibration} & \shortstack{\AttentionSquared{}\\+ calibration} & \shortstack{Native pooling\\+ calibration} \\
\midrule\endhead
\bottomrule\endfoot
\bottomrule
\multicolumn{6}{@{}p{\linewidth}@{}}{\footnotesize The same fixed full-depth references are used across methods. Boldface does not imply statistical significance.}\\
\endlastfoot
1 & 0.011 (2.4) & 0.338 (\textbf{65.1}) & 0.006 (1.8) & 0.165 (26.8) & 0.181 (31.3) \\
2 & 0.009 (2.0) & 0.363 (\textbf{69.4}) & 0.005 (1.5) & 0.005 (1.5) & 0.136 (23.4) \\
3 & 0.005 (1.4) & 0.367 (\textbf{70.4}) & 0.005 (1.5) & 0.006 (1.6) & 0.145 (25.3) \\
4 & 0.007 (1.7) & 0.377 (\textbf{72.1}) & 0.005 (1.3) & 0.028 (5.5) & 0.110 (20.4) \\
5 & 0.006 (1.5) & 0.384 (\textbf{73.5}) & 0.005 (1.3) & 0.059 (11.9) & 0.109 (20.7) \\
6 & 0.008 (2.0) & 0.397 (\textbf{76.1}) & 0.003 (0.9) & 0.041 (8.7) & 0.133 (26.2) \\
7 & 0.007 (1.9) & 0.387 (\textbf{74.5}) & 0.004 (1.3) & 0.113 (23.4) & 0.140 (27.7) \\
8 & 0.006 (1.8) & 0.384 (\textbf{74.0}) & 0.003 (1.0) & 0.231 (43.9) & 0.160 (32.0) \\
9 & 0.007 (2.0) & 0.369 (\textbf{70.9}) & 0.007 (1.6) & 0.284 (55.5) & 0.158 (31.3) \\
10 & 0.007 (1.9) & 0.349 (\textbf{66.8}) & 0.002 (0.6) & 0.233 (44.8) & 0.152 (30.3) \\
11 & 0.006 (1.8) & 0.312 (59.5) & 0.003 (1.0) & 0.307 (\textbf{60.2}) & 0.154 (30.7) \\
12 & 0.005 (1.4) & 0.301 (57.1) & 0.005 (1.3) & 0.309 (\textbf{60.7}) & 0.147 (29.4) \\
13 & 0.005 (1.4) & 0.277 (\textbf{52.5}) & 0.004 (1.0) & 0.211 (43.4) & 0.146 (29.6) \\
14 & 0.006 (1.7) & 0.262 (49.6) & 0.007 (1.8) & 0.349 (\textbf{69.6}) & 0.152 (30.3) \\
15 & 0.007 (2.0) & 0.270 (51.3) & 0.008 (2.2) & 0.310 (\textbf{60.3}) & 0.152 (30.3) \\
16 & 0.013 (3.4) & 0.300 (57.0) & 0.052 (10.0) & 0.434 (\textbf{83.7}) & 0.336 (65.8) \\
17 & 0.017 (4.2) & 0.329 (62.7) & 0.040 (8.2) & 0.365 (\textbf{69.7}) & 0.345 (67.4) \\
18 & 0.018 (4.1) & 0.345 (65.8) & 0.104 (21.4) & 0.466 (\textbf{90.4}) & 0.348 (68.0) \\
19 & 0.050 (11.1) & 0.390 (74.6) & 0.078 (15.7) & 0.462 (\textbf{89.5}) & 0.419 (81.7) \\
20 & 0.196 (40.9) & 0.412 (79.1) & 0.353 (67.0) & 0.497 (\textbf{96.5}) & 0.465 (90.6) \\
21 & 0.336 (66.1) & 0.422 (81.1) & 0.281 (51.6) & 0.500 (\textbf{96.8}) & 0.488 (94.8) \\
22 & 0.435 (85.0) & 0.432 (83.1) & 0.294 (52.8) & 0.494 (95.8) & 0.505 (\textbf{98.3}) \\
23 & 0.454 (88.6) & 0.435 (83.8) & 0.085 (19.1) & 0.487 (94.6) & 0.506 (\textbf{98.5}) \\
24 & 0.460 (90.0) & 0.433 (83.6) & 0.183 (39.1) & 0.503 (98.0) & 0.507 (\textbf{98.9}) \\
25 & 0.478 (93.8) & 0.437 (84.6) & 0.148 (32.6) & 0.502 (98.0) & 0.507 (\textbf{99.2}) \\
26 & 0.486 (95.4) & 0.434 (83.9) & 0.128 (29.3) & 0.495 (96.8) & 0.512 (\textbf{99.8}) \\
27 & 0.494 (96.7) & 0.434 (83.9) & 0.177 (34.2) & 0.475 (92.5) & 0.515 (\textbf{100.5}) \\
28 & 0.496 (97.2) & 0.429 (82.9) & 0.219 (46.6) & 0.510 (99.4) & 0.514 (\textbf{100.2}) \\
29 & 0.497 (97.1) & 0.421 (81.3) & 0.349 (67.6) & 0.499 (97.2) & 0.511 (\textbf{99.7}) \\
30 & 0.508 (99.1) & 0.414 (79.8) & 0.363 (70.3) & 0.508 (99.2) & 0.517 (\textbf{100.9}) \\*
31 & 0.512 (100.1) & 0.406 (78.0) & 0.329 (63.4) & 0.496 (96.3) & 0.518 (\textbf{101.1}) \\*
32 & 0.517 (\textbf{100.9}) & 0.399 (76.5) & 0.394 (74.7) & 0.503 (97.9) & 0.517 (100.8) \\
\end{longtable}}

\Needspace{12\baselineskip}
{\small\AppendixTableStyle\renewcommand{\arraystretch}{1.00}\setlength{\tabcolsep}{3pt}
\begin{longtable}{@{}>{\centering\arraybackslash}p{.05\linewidth}*{5}{>{\centering\arraybackslash}p{\dimexpr.19\linewidth-6pt\relax}}@{}}
\caption{Qwen 0.6B: all layers with queries and documents exiting together, on three datasets. Cells give macro nDCG@10 (retention, \%). Bold marks the highest unrounded retention per row. Calibration uses a separate map for each readout.}\label{tab:depth-all-q06b}\\
\toprule
\shortstack{Exit\\layer} & \shortstack{Native pooling\\no calibration} & MaxSim & \shortstack{\AttentionSquared{}\\no calibration} & \shortstack{\AttentionSquared{}\\+ calibration} & \shortstack{Native pooling\\+ calibration} \\
\midrule\endfirsthead
\multicolumn{6}{l}{\tablename~\thetable{} (continued)}\\
\toprule
\shortstack{Exit\\layer} & \shortstack{Native pooling\\no calibration} & MaxSim & \shortstack{\AttentionSquared{}\\no calibration} & \shortstack{\AttentionSquared{}\\+ calibration} & \shortstack{Native pooling\\+ calibration} \\
\midrule\endhead
\bottomrule\endfoot
\bottomrule
\multicolumn{6}{@{}p{\linewidth}@{}}{\footnotesize The same fixed full-depth references are used across methods. Boldface does not imply statistical significance.}\\
\endlastfoot
1 & 0.006 (1.5) & 0.311 (\textbf{59.0}) & 0.008 (1.8) & 0.160 (29.2) & 0.056 (10.2) \\
2 & 0.005 (1.5) & 0.323 (\textbf{61.6}) & 0.007 (1.7) & 0.132 (24.7) & 0.040 (7.5) \\
3 & 0.006 (1.6) & 0.335 (\textbf{64.1}) & 0.005 (1.4) & 0.101 (18.5) & 0.024 (4.8) \\
4 & 0.006 (1.5) & 0.347 (\textbf{66.8}) & 0.003 (0.9) & 0.012 (2.8) & 0.017 (3.3) \\
5 & 0.006 (1.6) & 0.350 (\textbf{67.6}) & 0.003 (0.8) & 0.007 (1.8) & 0.016 (3.3) \\
6 & 0.006 (1.5) & 0.365 (\textbf{70.8}) & 0.004 (1.1) & 0.015 (3.2) & 0.018 (3.4) \\
7 & 0.006 (1.6) & 0.371 (\textbf{72.1}) & 0.003 (0.7) & 0.013 (2.7) & 0.011 (2.5) \\
8 & 0.005 (1.5) & 0.382 (\textbf{74.4}) & 0.003 (0.9) & 0.073 (14.7) & 0.030 (6.0) \\
9 & 0.006 (1.6) & 0.377 (\textbf{73.5}) & 0.003 (0.8) & 0.023 (4.4) & 0.024 (4.8) \\
10 & 0.005 (1.5) & 0.375 (\textbf{73.2}) & 0.007 (1.5) & 0.136 (26.6) & 0.049 (9.8) \\
11 & 0.006 (1.6) & 0.380 (\textbf{74.2}) & 0.005 (1.1) & 0.094 (19.4) & 0.047 (9.4) \\
12 & 0.006 (1.5) & 0.377 (\textbf{73.4}) & 0.005 (1.4) & 0.175 (34.1) & 0.085 (16.2) \\
13 & 0.005 (1.3) & 0.378 (\textbf{73.4}) & 0.005 (1.3) & 0.225 (45.0) & 0.079 (15.7) \\
14 & 0.005 (1.5) & 0.374 (\textbf{72.3}) & 0.004 (1.2) & 0.143 (27.5) & 0.064 (12.4) \\
15 & 0.006 (1.6) & 0.364 (\textbf{70.5}) & 0.014 (2.9) & 0.201 (40.2) & 0.073 (14.5) \\
16 & 0.007 (1.9) & 0.351 (\textbf{67.9}) & 0.020 (3.8) & 0.259 (51.5) & 0.091 (18.0) \\
17 & 0.009 (2.1) & 0.370 (\textbf{71.9}) & 0.050 (9.8) & 0.303 (60.7) & 0.100 (20.4) \\
18 & 0.051 (9.8) & 0.382 (\textbf{74.4}) & 0.132 (23.2) & 0.339 (67.2) & 0.187 (36.3) \\
19 & 0.059 (11.5) & 0.390 (\textbf{76.1}) & 0.079 (15.3) & 0.373 (73.7) & 0.204 (39.4) \\
20 & 0.065 (12.3) & 0.401 (78.8) & 0.174 (33.3) & 0.424 (\textbf{84.6}) & 0.269 (52.0) \\
21 & 0.187 (34.9) & 0.424 (83.5) & 0.291 (56.5) & 0.426 (\textbf{85.0}) & 0.355 (70.3) \\
22 & 0.311 (59.4) & 0.429 (84.5) & 0.300 (56.9) & 0.445 (\textbf{88.5}) & 0.405 (80.3) \\
23 & 0.339 (65.0) & 0.431 (85.3) & 0.391 (77.5) & 0.452 (\textbf{90.6}) & 0.419 (83.1) \\
24 & 0.332 (63.2) & 0.428 (84.6) & 0.284 (54.8) & 0.436 (\textbf{87.1}) & 0.416 (82.6) \\
25 & 0.372 (72.5) & 0.433 (85.8) & 0.175 (33.6) & 0.446 (\textbf{89.2}) & 0.440 (87.7) \\
26 & 0.420 (83.0) & 0.444 (88.1) & 0.211 (41.0) & 0.456 (91.5) & 0.459 (\textbf{91.5}) \\*
27 & 0.450 (89.7) & 0.443 (88.3) & 0.281 (54.3) & 0.469 (94.2) & 0.473 (\textbf{94.7}) \\*
28 & 0.477 (95.6) & 0.467 (93.2) & 0.462 (92.4) & 0.477 (95.5) & 0.477 (\textbf{95.6}) \\
\end{longtable}}

{\small\AppendixTableStyle\renewcommand{\arraystretch}{1.00}
\begin{longtable}{@{\extracolsep{\fill}}ccccc@{}}
\caption{GTE 7B: all five measured bilateral exits, on three datasets. Cells give macro nDCG@10 (mean per-dataset retention, \%). Bold marks the highest unrounded retention per row. Each calibrated readout has its own map. MaxSim was not evaluated.}\label{tab:depth-all-gte}\\
\toprule
Exit & \shortstack{Native pooling\\no calibration} & \shortstack{Attention\\no calibration} & \shortstack{Attention\\+ calibration} & \shortstack{Native pooling\\+ calibration} \\
\midrule\endfirsthead
\multicolumn{5}{l}{\tablename~\thetable{} (continued)}\\
\toprule
Exit & \shortstack{Native pooling\\no calibration} & \shortstack{Attention\\no calibration} & \shortstack{Attention\\+ calibration} & \shortstack{Native pooling\\+ calibration} \\
\midrule\endhead
\bottomrule\endfoot
\bottomrule
\multicolumn{5}{@{}p{\linewidth}@{}}{\footnotesize The same fixed full-depth references are used across methods. Boldface does not imply statistical significance.}\\
\endlastfoot
10 & 0.004 (1.0) & 0.038 (6.4) & 0.411 (\textbf{68.8}) & 0.126 (20.3) \\
12 & 0.004 (1.0) & 0.035 (6.5) & 0.412 (\textbf{69.1}) & 0.113 (18.2) \\
16 & 0.004 (0.8) & 0.023 (4.1) & 0.470 (\textbf{79.3}) & 0.192 (30.2) \\
22 & 0.256 (40.4) & 0.223 (36.7) & 0.517 (\textbf{86.3}) & 0.473 (77.6) \\
28 & 0.575 (\textbf{96.6}) & 0.567 (95.4) & 0.573 (96.5) & 0.574 (96.4) \\
\end{longtable}}

\paragraph{Scope of the independent readout result.}
Across the 80 original bilateral configurations, uncalibrated \AttentionSquared{} exceeds native pooling at 28 exits: 8/29 Qwen 4B, 7/25 Mistral, 10/21 Qwen 0.6B and 3/5 GTE. It exceeds calibrated native pooling at none and leads at none of the 63 exits with all three independent interventions. These are descriptive layer counts. At Mistral L20, retention is 40.9\% for native pooling, 67.0\% for uncalibrated attention, 90.6\% for calibrated native pooling and 96.5\% for calibrated attention. Attention\textquotesingle s largest additional gains therefore occur with readout-specific calibration; the winning ranges overlap.

\paragraph{Readout and geometry.}\label{app:unfinished}
Native calibration probes geometric recovery; calibrated attention tests the added benefit of changing the readout under the same fitting recipe. Token selection, attention weights and the readout-specific map jointly define that change (mean-pooling controls: Appendix~\ref{app:complete}); the comparison neither isolates attention weighting nor rules out other maps. With both sides shallow, a shared non-orthogonal map also changes similarity, as derived in Appendix~\ref{app:bilateral-theory}.

\subsection{Deep-index reuse: readouts with and without calibration}
The fixed-index tables distinguish readout changes from geometric alignment. Native and \AttentionSquared{} are evaluated both without a map and with readout-specific analytic-scale calibration. All columns within a model use the same seven-dataset study and native full-depth index. MaxSim requires a token index and is evaluated in the preceding bilateral tables.

{\small\AppendixTableStyle\renewcommand{\arraystretch}{1.00}
\begin{longtable}{@{\extracolsep{\fill}}ccccc@{}}
\caption{Qwen 4B: all measured query exits against the native full-depth document index, on seven datasets. Cells give macro nDCG@10 (mean per-dataset retention, \%). Each calibrated readout has its own map.}\label{tab:reuse-all-qwen}\\
\toprule
Exit & \shortstack{Native pooling\\no calibration} & \shortstack{Attention\\no calibration} & \shortstack{Attention\\+ calibration} & \shortstack{Native pooling\\+ calibration} \\
\midrule\endfirsthead
\multicolumn{5}{l}{\tablename~\thetable{} (continued)}\\
\toprule
Exit & \shortstack{Native pooling\\no calibration} & \shortstack{Attention\\no calibration} & \shortstack{Attention\\+ calibration} & \shortstack{Native pooling\\+ calibration} \\
\midrule\endhead
\bottomrule\endfoot
12 & 0.002 (0.5) & 0.002 (0.6) & 0.206 (37.5) & 0.128 (23.2) \\
13 & 0.003 (0.7) & 0.002 (0.6) & 0.280 (50.9) & 0.158 (27.1) \\
14 & 0.003 (0.6) & 0.002 (0.6) & 0.214 (38.7) & 0.146 (25.4) \\
15 & 0.003 (0.6) & 0.002 (0.5) & 0.361 (65.2) & 0.170 (29.6) \\
16 & 0.004 (0.8) & 0.002 (0.5) & 0.328 (58.0) & 0.154 (26.8) \\
17 & 0.003 (0.8) & 0.002 (0.5) & 0.360 (64.4) & 0.144 (25.1) \\
18 & 0.003 (0.7) & 0.002 (0.6) & 0.387 (68.6) & 0.154 (26.3) \\
19 & 0.003 (0.7) & 0.002 (0.6) & 0.370 (66.0) & 0.160 (27.7) \\
20 & 0.003 (0.6) & 0.002 (0.5) & 0.410 (73.3) & 0.152 (26.2) \\
21 & 0.003 (0.8) & 0.002 (0.6) & 0.431 (76.7) & 0.174 (29.5) \\
22 & 0.003 (0.8) & 0.003 (0.6) & 0.455 (80.8) & 0.196 (33.4) \\
23 & 0.006 (1.3) & 0.002 (0.6) & 0.448 (80.0) & 0.232 (39.4) \\
24 & 0.031 (5.9) & 0.003 (0.7) & 0.493 (89.0) & 0.435 (77.2) \\
25 & 0.121 (22.1) & 0.004 (0.8) & 0.506 (91.6) & 0.475 (85.2) \\
26 & 0.138 (25.4) & 0.004 (0.8) & 0.506 (91.8) & 0.480 (86.0) \\
27 & 0.228 (41.1) & 0.004 (0.8) & 0.521 (94.7) & 0.497 (90.1) \\
28 & 0.285 (51.8) & 0.004 (0.9) & 0.521 (95.0) & 0.502 (91.2) \\
29 & 0.315 (57.2) & 0.009 (1.9) & 0.528 (96.6) & 0.508 (92.5) \\
30 & 0.418 (77.1) & 0.009 (2.0) & 0.532 (97.5) & 0.525 (96.0) \\
31 & 0.442 (81.4) & 0.016 (3.2) & 0.534 (97.9) & 0.533 (97.4) \\
32 & 0.479 (88.3) & 0.047 (8.9) & 0.537 (98.2) & 0.535 (97.7) \\
33 & 0.505 (93.1) & 0.006 (1.2) & 0.540 (98.7) & 0.539 (98.1) \\
34 & 0.524 (96.2) & 0.144 (26.1) & 0.543 (99.3) & 0.540 (98.7) \\
35 & 0.532 (97.4) & 0.371 (64.6) & 0.548 (100.2) & 0.544 (99.6) \\
36 & 0.545 (99.8) & 0.444 (77.5) & 0.546 (99.9) & 0.546 (99.9) \\
\end{longtable}}

{\small\AppendixTableStyle\renewcommand{\arraystretch}{1.00}
\begin{longtable}{@{\extracolsep{\fill}}ccccc@{}}
\caption{Mistral 7B: all measured query exits against the native full-depth document index, on seven datasets. Cells give macro nDCG@10 (mean per-dataset retention, \%). Each calibrated readout has its own map.}\label{tab:reuse-all-mistral}\\
\toprule
Exit & \shortstack{Native pooling\\no calibration} & \shortstack{Attention\\no calibration} & \shortstack{Attention\\+ calibration} & \shortstack{Native pooling\\+ calibration} \\
\midrule\endfirsthead
\multicolumn{5}{l}{\tablename~\thetable{} (continued)}\\
\toprule
Exit & \shortstack{Native pooling\\no calibration} & \shortstack{Attention\\no calibration} & \shortstack{Attention\\+ calibration} & \shortstack{Native pooling\\+ calibration} \\
\midrule\endhead
\bottomrule\endfoot
12 & 0.005 (1.2) & 0.002 (0.5) & 0.255 (51.8) & 0.128 (25.4) \\
13 & 0.005 (1.1) & 0.002 (0.5) & 0.202 (41.5) & 0.117 (23.5) \\
14 & 0.005 (1.2) & 0.002 (0.4) & 0.309 (60.9) & 0.118 (23.1) \\
15 & 0.006 (1.2) & 0.001 (0.4) & 0.272 (53.4) & 0.111 (21.3) \\
16 & 0.021 (5.1) & 0.002 (0.5) & 0.349 (67.7) & 0.217 (42.7) \\
17 & 0.023 (5.3) & 0.002 (0.5) & 0.302 (59.2) & 0.238 (46.2) \\
18 & 0.016 (3.8) & 0.002 (0.5) & 0.435 (83.7) & 0.262 (50.0) \\
19 & 0.044 (9.7) & 0.002 (0.7) & 0.422 (81.6) & 0.332 (63.5) \\
20 & 0.095 (20.6) & 0.005 (1.3) & 0.461 (89.2) & 0.395 (75.8) \\
21 & 0.167 (36.0) & 0.005 (1.2) & 0.456 (89.4) & 0.445 (85.6) \\
22 & 0.245 (52.1) & 0.004 (1.1) & 0.466 (91.2) & 0.472 (91.5) \\
23 & 0.269 (56.6) & 0.002 (0.6) & 0.458 (89.9) & 0.478 (93.3) \\
24 & 0.275 (58.1) & 0.002 (0.6) & 0.478 (93.3) & 0.482 (94.0) \\
25 & 0.322 (66.4) & 0.003 (1.0) & 0.476 (93.7) & 0.486 (94.9) \\
26 & 0.342 (69.6) & 0.002 (0.7) & 0.479 (93.7) & 0.488 (95.3) \\
27 & 0.363 (73.5) & 0.004 (1.1) & 0.459 (90.0) & 0.493 (96.7) \\
28 & 0.370 (75.0) & 0.004 (1.0) & 0.488 (95.4) & 0.494 (96.6) \\
29 & 0.396 (79.9) & 0.026 (5.8) & 0.483 (94.7) & 0.497 (97.4) \\
30 & 0.440 (88.3) & 0.046 (9.8) & 0.490 (96.3) & 0.506 (99.5) \\
31 & 0.469 (93.5) & 0.097 (19.7) & 0.490 (95.7) & 0.506 (99.4) \\
32 & 0.507 (99.9) & 0.440 (88.3) & 0.487 (96.0) & 0.507 (99.9) \\
\end{longtable}}

{\small\AppendixTableStyle\renewcommand{\arraystretch}{1.00}
\begin{longtable}{@{\extracolsep{\fill}}ccccc@{}}
\caption{Qwen 0.6B: all measured query exits against the native full-depth document index, on seven datasets. Cells give macro nDCG@10 (mean per-dataset retention, \%). Each calibrated readout has its own map.}\label{tab:reuse-all-q06b}\\
\toprule
Exit & \shortstack{Native pooling\\no calibration} & \shortstack{Attention\\no calibration} & \shortstack{Attention\\+ calibration} & \shortstack{Native pooling\\+ calibration} \\
\midrule\endfirsthead
\multicolumn{5}{l}{\tablename~\thetable{} (continued)}\\
\toprule
Exit & \shortstack{Native pooling\\no calibration} & \shortstack{Attention\\no calibration} & \shortstack{Attention\\+ calibration} & \shortstack{Native pooling\\+ calibration} \\
\midrule\endhead
\bottomrule\endfoot
12 & 0.003 (0.6) & 0.002 (0.5) & 0.247 (44.4) & 0.100 (16.6) \\
13 & 0.001 (0.4) & 0.002 (0.5) & 0.312 (56.6) & 0.089 (15.8) \\
14 & 0.001 (0.4) & 0.002 (0.5) & 0.210 (36.0) & 0.077 (13.0) \\
15 & 0.005 (0.9) & 0.002 (0.6) & 0.315 (57.8) & 0.086 (15.0) \\
16 & 0.007 (1.2) & 0.002 (0.6) & 0.360 (65.6) & 0.117 (20.3) \\
17 & 0.004 (0.9) & 0.002 (0.6) & 0.393 (72.4) & 0.156 (27.7) \\
18 & 0.048 (7.6) & 0.002 (0.6) & 0.422 (77.7) & 0.271 (48.4) \\
19 & 0.050 (7.9) & 0.002 (0.6) & 0.439 (81.3) & 0.275 (49.7) \\
20 & 0.053 (8.2) & 0.002 (0.6) & 0.467 (86.2) & 0.362 (64.9) \\
21 & 0.150 (26.3) & 0.002 (0.6) & 0.481 (89.5) & 0.431 (79.7) \\
22 & 0.293 (52.7) & 0.003 (0.7) & 0.489 (91.7) & 0.466 (86.3) \\
23 & 0.330 (60.1) & 0.003 (0.7) & 0.498 (93.9) & 0.472 (87.9) \\
24 & 0.363 (65.9) & 0.003 (0.8) & 0.491 (91.9) & 0.485 (90.3) \\
25 & 0.436 (80.4) & 0.003 (0.9) & 0.500 (94.0) & 0.506 (94.8) \\
26 & 0.494 (92.0) & 0.008 (1.7) & 0.512 (97.0) & 0.517 (97.7) \\
27 & 0.523 (98.9) & 0.018 (3.7) & 0.519 (98.7) & 0.526 (99.9) \\
28 & 0.527 (100.1) & 0.254 (41.1) & 0.529 (100.9) & 0.526 (99.9) \\
\end{longtable}}

\Needspace{8\baselineskip}
\subsection{Detailed scale, neighboring-method and encoder results}\label{app:detailed-extensions}
\paragraph{Transfer to a larger index.}\label{app:scale-transfer-record} Full-depth scores for dev MRR@10, DL19 nDCG@10 and DL20 nDCG@10 are 0.3590, 0.7564 and 0.7296 for Qwen 4B, and 0.3167, 0.6692 and 0.6754 for Qwen 0.6B, respectively. Table~\ref{tab:msmarco-scale} compares the two readouts at each scale on the 8,841,823-passage index. These quality measurements have no matched large-index latency measurement; the A800 timings use the separate workload in Appendix~\ref{app:timing}.

\begin{table}[H]\centering\small
\caption{\textbf{The recovery persists on an 8.84-million-passage index.} MS MARCO and TREC DL quality retained (\%). Each pair compares native pooling and \AttentionSquared{} at the same scale recipe on the same full-depth index.}\label{tab:msmarco-scale}
\AppendixTableStyle\renewcommand{\arraystretch}{1.00}
\begin{tabular*}{\linewidth}{@{\extracolsep{\fill}}llcccc@{}}\toprule
 & & \multicolumn{2}{c}{Ridge, $\alpha=1$} & \multicolumn{2}{c}{Ridge + analytic scale} \\
\cmidrule(lr){3-4}\cmidrule(lr){5-6}
Model and exit & Evaluation & Native & \AttentionSquared & Native & \AttentionSquared \\
\midrule
Qwen 4B L24 & Dev MRR@10 & 46.6 & 80.6 & 52.0 & 83.1 \\
 & DL19 nDCG@10 & 69.1 & 87.2 & 74.1 & 89.1 \\
 & DL20 nDCG@10 & 57.3 & 86.7 & 60.4 & 88.0 \\
\midrule
Qwen 0.6B L20 & Dev MRR@10 & 35.7 & 78.3 & 38.4 & 81.1 \\
 & DL19 nDCG@10 & 50.8 & 85.3 & 50.6 & 86.9 \\
 & DL20 nDCG@10 & 45.0 & 84.6 & 47.6 & 87.4 \\
\bottomrule\end{tabular*}
\par\smallskip\begin{minipage}{\linewidth}\footnotesize\raggedright This scale study uses 6,980 dev, 43 DL19 and 54 DL20 queries. Dev reports MRR@10; DL19/DL20 report nDCG@10. Anchors are the original core-corpus documents, with no MS MARCO relevance labels used for fitting. These fixed-exit results do not use the optional readout selector. Full-depth references are in Appendix~\ref{app:scale-transfer-record}.\end{minipage}
\end{table}
\begin{table}[H]\centering\small
\caption{Qwen 4B, layer 27: Quora test scores for calibrated readouts selected on development queries. TP: Token Prepending; HTP: Hierarchical Token Prepending. Full-depth nDCG@10 is 0.8812; gain is attention minus each alternative.}\label{tab:neighbors}
\AppendixTableStyle\renewcommand{\arraystretch}{1.00}
\begin{tabular*}{\linewidth}{@{\extracolsep{\fill}}lcccc@{}}\toprule
Readout & \shortstack{Calibration\\scale $\alpha$} & nDCG@10 & \shortstack{Quality\\retained (\%)} & \shortstack{\AttentionSquared{} gain (pp)\\{[95\% interval]}} \\
\midrule
Ditto & $\hat\alpha$ & 0.5811 & 65.9 & +30.53 [29.46, 31.61] \\
TP & $\hat\alpha$ & 0.8361 & 94.9 & +1.59 [1.08, 2.11] \\
HTP & $1$ & 0.8418 & 95.5 & +0.95 [0.49, 1.41] \\
\AttentionSquared & $\hat\alpha$ & 0.8501 & \textbf{96.5} & -- \\
\bottomrule\end{tabular*}
\par\smallskip\begin{minipage}{\linewidth}\footnotesize Gain is \AttentionSquared{} minus the readout in that row. Configuration selection uses development queries and the declared grid. The original intervals adjust over the three selected-family comparisons; selected variants are in Appendix~\ref{app:neighbors}.\end{minipage}
\end{table}
\paragraph{CLS-pooled encoder transfer.}\label{app:encoder-aar} The CLS-row readout uses unprompted anchors, a separate unit-scale ridge map at each exit, and the native L24 document index. Across L4--L23, it improves over calibrated CLS in the pointwise paired analysis. Table~\ref{tab:bge-aar} gives all 21 measured exits.

{\small\AppendixTableStyle\renewcommand{\arraystretch}{1.00}
\begin{longtable}{@{\extracolsep{\fill}}ccc@{}}
\caption{\textbf{BGE-large: all 21 measured exits, L4--L24.} Three datasets, full-depth documents. Cells are macro nDCG@10 (retained \%). Both readouts use their own unit-scale ridge calibration; this is an encoder composition study.}\label{tab:bge-aar}\\
\toprule
Exit layer & Native pooling + calibration & \AttentionSquared{} + calibration \\
\midrule\endfirsthead
\multicolumn{3}{l}{\tablename~\thetable{} (continued)}\\
\toprule
Exit layer & Native pooling + calibration & \AttentionSquared{} + calibration \\
\midrule\endhead
\bottomrule\endfoot
4 & 0.147 (26.9) & 0.189 (34.3) \\*
5 & 0.155 (28.6) & 0.231 (42.7) \\*
6 & 0.170 (31.7) & 0.232 (43.4) \\
7 & 0.178 (33.3) & 0.245 (45.5) \\
8 & 0.218 (40.6) & 0.269 (50.0) \\
9 & 0.232 (43.5) & 0.297 (55.0) \\
10 & 0.223 (40.8) & 0.304 (56.5) \\
11 & 0.213 (39.5) & 0.327 (61.8) \\
12 & 0.154 (28.0) & 0.254 (46.8) \\
13 & 0.105 (18.7) & 0.210 (39.8) \\
14 & 0.055 (10.7) & 0.163 (33.2) \\
15 & 0.047 (8.9) & 0.249 (47.0) \\
16 & 0.026 (5.7) & 0.117 (24.3) \\
17 & 0.027 (5.7) & 0.145 (27.8) \\
18 & 0.029 (6.3) & 0.214 (41.2) \\
19 & 0.035 (7.5) & 0.299 (57.8) \\
20 & 0.066 (13.4) & 0.321 (62.3) \\
21 & 0.264 (50.9) & 0.417 (79.9) \\
22 & 0.401 (75.9) & 0.467 (89.8) \\*
23 & 0.489 (94.6) & 0.501 (97.0) \\*
24 & 0.517 (100.0) & 0.520 (100.6) \\
\end{longtable}}
\subsection{Recovering encoder representations with a frozen readout}\label{app:encoder-ftae}
FTAE tests whether encoder states also retain retrieval evidence that their native pooling fails to expose. Unlike current-layer \AttentionSquared{}, Frozen Terminal Attention Exit applies the frozen last-layer attention, output projection and LayerNorm to $H_\ell$, omits the residual and feed-forward sublayer, then pools and L2-normalizes. It uses no fitted map or calibration anchors.

Table~\ref{tab:encoder-ftae} separates bilateral retrieval from reuse of the native full-depth index. At L10 with full-depth documents, BGE-base rises from 0.046 to 0.459 nDCG@10 and e5-base-v2 from 0.255 to 0.421. The recovery depends on the readout and index: e5-base-v2 L6 declines under bilateral retrieval. This extends the evidence for accessible intermediate information beyond the particular calibrated readout used in the main experiments.

\begin{table}[H]\centering\small
\caption{\textbf{FTAE: all three measured exits per encoder.} Absolute macro nDCG@10 on SciFact, NFCorpus and FiQA. Full depth is L12. No alignment map or calibration anchors are used.}\label{tab:encoder-ftae}
\AppendixTableStyle\renewcommand{\arraystretch}{1.00}\setlength{\tabcolsep}{3pt}
\begin{tabular*}{\linewidth}{@{\extracolsep{\fill}}lcccccc@{}}\toprule
 &  & \multicolumn{2}{c}{Both sides shallow} & \multicolumn{2}{c}{Deep documents} &  \\
Model & \shortstack{Exit\\layer} & Native & \shortstack{Frozen terminal\\attention} & Native & \shortstack{Frozen terminal\\attention} & \shortstack{Native full\\depth} \\
\midrule
BGE-base & 6/12 & 0.005 & 0.256 & 0.003 & 0.301 & 0.489 \\
 & 8/12 & 0.003 & 0.281 & 0.005 & 0.378 & 0.489 \\
 & 10/12 & 0.041 & 0.400 & 0.046 & 0.459 & 0.489 \\
\midrule
e5-base-v2 & 6/12 & 0.136 & 0.089 & 0.139 & 0.292 & 0.468 \\
 & 8/12 & 0.028 & 0.108 & 0.165 & 0.391 & 0.468 \\
 & 10/12 & 0.038 & 0.216 & 0.255 & 0.421 & 0.468 \\
\bottomrule\end{tabular*}
\end{table}
BGE-base-en-v1.5 uses CLS pooling and e5-base-v2 uses mean pooling, both with maximum length 128 and padding masked. BGE prefixes queries with \texttt{Represent this sentence for searching relevant passages: } and leaves documents unprefixed; E5 uses \texttt{query: } / \texttt{passage: }. At BGE L10 on the three core datasets, token mean obtains 0.162 nDCG, uniform mixing with the same terminal value/output projections and LayerNorm obtains 0.332, and FTAE obtains 0.459. The uniform-mixing control separates the contribution of attention weighting from the terminal transformation.

The seven-dataset extension below keeps native full-depth documents and uses its own full-depth references. It includes ArguAna instead of Touch\'{e} and therefore differs from the main seven-dataset study. These quality results do not establish an encoding-time advantage; FTAE requires an additional attention computation.

{\small\AppendixTableStyle\renewcommand{\arraystretch}{1.00}
\begin{tabular*}{\linewidth}{@{\extracolsep{\fill}}lcccc@{}}
\toprule
& \multicolumn{2}{c}{BGE-base} & \multicolumn{2}{c}{e5-base-v2} \\
Dataset & \shortstack{Frozen terminal\\attention, L10} & \shortstack{Native full\\depth, L12} & \shortstack{Frozen terminal\\attention, L10} & \shortstack{Native full\\depth, L12} \\
\midrule
SciFact & 0.682 & 0.722 & 0.632 & 0.676 \\
NFCorpus & 0.359 & 0.373 & 0.334 & 0.357 \\
FiQA & 0.335 & 0.371 & 0.296 & 0.370 \\
ArguAna & 0.396 & 0.420 & 0.326 & 0.295 \\
SciDocs & 0.201 & 0.219 & 0.176 & 0.185 \\
Quora & 0.869 & 0.887 & 0.787 & 0.862 \\
TREC-COVID & 0.647 & 0.732 & 0.694 & 0.654 \\
\midrule
Macro nDCG@10 & 0.498 & 0.532 & 0.463 & 0.486 \\
\bottomrule
\end{tabular*}}

\subsection{Readout gains across document settings}
\begin{figure}[H]\centering
\includegraphics[width=0.85\linewidth]{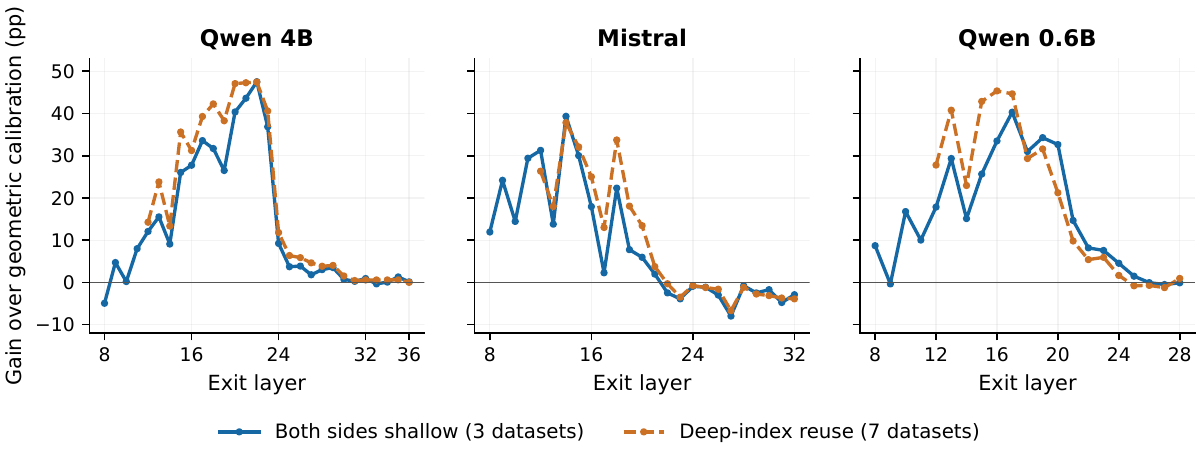}
\caption{\textbf{Readout gain across depth.} Retention of \AttentionSquared{} + calibration minus retention of calibrated native pooling, in percentage points. Solid: both sides shallow, three datasets; dashed: the separate seven-dataset deep-index study. Each difference stays within its own study, and each readout has its own fitted map. All measured exits are plotted.}\label{fig:readout-gain}
\end{figure}

Changing the readout and changing the document index address distinct parts of the retrieval problem. Figure~\ref{fig:readout-gain} shows the attention gain within each study. Table~\ref{tab:composed-deep-three} supplies the three-dataset full-depth-document scores corresponding to the bilateral attention queries and maps; input-matched controls are in Appendix~\ref{app:document-control}. Bilateral scores and the separate seven-dataset results appear only in their respective depth tables.

{\small\AppendixTableStyle\renewcommand{\arraystretch}{1.00}
\begin{longtable}{@{\extracolsep{\fill}}ccccc@{}}
\caption{Calibrated attention queries against the original full-depth document index, on three datasets. Cells give macro nDCG@10 (retention, \%) relative to each model\textquotesingle s own reference. Queries and maps match the bilateral study; document inputs are controlled in Table~\ref{tab:input-matched}. Dashes mark unmeasured exits or exits beyond the model\textquotesingle s depth.}\label{tab:composed-deep-three}\label{tab:composed-all-qwen}\label{tab:composed-all-q06b}\label{tab:composed-all-mistral}\label{tab:composed-all-gte}\\
\toprule
Exit layer & Qwen 4B & Mistral 7B & Qwen 0.6B & GTE 7B \\
\midrule\endfirsthead
\multicolumn{5}{l}{\tablename~\thetable{} (continued)}\\
\toprule
Exit layer & Qwen 4B & Mistral 7B & Qwen 0.6B & GTE 7B \\
\midrule\endhead
\bottomrule\endfoot
10 & -- & -- & -- & 0.487 (81.6) \\
12 & 0.224 (40.8) & 0.280 (56.4) & 0.218 (45.4) & 0.484 (81.4) \\
13 & 0.279 (50.7) & 0.234 (48.4) & 0.275 (57.3) & -- \\
14 & 0.219 (40.2) & 0.327 (66.3) & 0.194 (39.8) & -- \\
15 & 0.369 (65.3) & 0.299 (59.0) & 0.261 (55.0) & -- \\
16 & 0.348 (60.9) & 0.377 (73.3) & 0.306 (63.7) & 0.527 (89.0) \\
17 & 0.393 (69.1) & 0.352 (69.3) & 0.340 (70.1) & -- \\
18 & 0.408 (71.4) & 0.453 (88.6) & 0.379 (77.0) & -- \\
19 & 0.391 (68.8) & 0.449 (86.4) & 0.404 (81.5) & -- \\
20 & 0.438 (76.5) & 0.488 (94.0) & 0.440 (88.8) & -- \\
21 & 0.466 (80.8) & 0.489 (93.8) & 0.449 (90.7) & -- \\
22 & 0.493 (85.2) & 0.482 (92.4) & 0.461 (92.9) & 0.552 (92.2) \\
23 & 0.478 (82.6) & 0.490 (94.3) & 0.468 (94.9) & -- \\
24 & 0.534 (92.3) & 0.504 (96.9) & 0.458 (92.7) & -- \\
25 & 0.548 (95.0) & 0.493 (95.1) & 0.475 (96.5) & -- \\
26 & 0.544 (94.4) & 0.501 (96.7) & 0.480 (97.4) & -- \\
27 & 0.550 (95.5) & 0.488 (93.6) & 0.490 (99.5) & -- \\
28 & 0.555 (96.5) & 0.507 (97.7) & 0.496 (100.6) & 0.593 (99.7) \\
29 & 0.558 (96.8) & 0.500 (96.4) & -- & -- \\
30 & 0.566 (98.1) & 0.511 (98.6) & -- & -- \\
31 & 0.566 (98.5) & 0.506 (97.5) & -- & -- \\
32 & 0.569 (98.9) & 0.505 (97.2) & -- & -- \\
33 & 0.569 (98.8) & -- & -- & -- \\
34 & 0.572 (99.2) & -- & -- & -- \\
35 & 0.578 (100.2) & -- & -- & -- \\
36 & 0.577 (100.1) & -- & -- & -- \\
\end{longtable}}

\Needspace{10\baselineskip}
\subsection{Effect of the regularization floor at shallow exits}\label{app:ridge-floor-note}
At Qwen 4B L8/L12, the floor in Equation~\ref{eq:ridge} imposes a strong penalty relative to the variance of the attention readout. We test its effect on seven datasets with early-exit queries and the original full-depth document index fixed. We refit the same readouts with $\lambda=0.01\operatorname{tr}(S_{xx})/d_x$, removing the floor, and recompute the analytic scale after each fit.

\begin{table}[!htbp]\centering\small
\caption{Qwen 4B: effect of the ridge floor on calibrated \AttentionSquared{}. Seven-dataset query-only nDCG@10 retention (\%); documents remain at full depth.}\label{tab:ridge-floor-control}
\AppendixTableStyle\renewcommand{\arraystretch}{1.00}
\begin{tabular*}{0.75\linewidth}{@{\extracolsep{\fill}}ccc@{}}\toprule
Exit layer & Original recipe & Without ridge floor \\
\midrule
8 & 12.0 & 51.4 \\
12 & 37.5 & 65.4 \\
\bottomrule\end{tabular*}
\end{table}

The gains in Table~\ref{tab:ridge-floor-control} identify a calibration-induced loss in this query-only setting. In the same study, removing the first token from the attention readout also changes its variance. Under matched relative regularization, the remaining gain is small and the bilateral L20 difference is unresolved. First-token removal is not part of \AttentionSquared{}.

\paragraph{Matched bilateral controls.}
We repeat the three-dataset setting of Table~\ref{tab:depth-strategies} at Qwen 4B L8/L12/L22/L30, changing only the ridge floor within each readout. Inputs, anchors, normalization and fitting arithmetic are fixed, and each fit uses the same analytic-scale rule. The additional content-mean control averages tokens overlapping the input text, excluding prompt-only and special tokens; empty text uses the last valid token. All maps use the same 45,000 unlabeled anchors and closed-form fit. These controls and their full-depth references are measured together on an RTX 5080. Intervals use 10,000 paired query resamples within datasets, with fitted maps fixed.

\begin{table}[H]\centering\small
\caption{Matched Qwen 4B readout and ridge controls. Queries and documents exit together on the three core datasets. Cells give macro nDCG@10 (retention, \%), using full-depth references recomputed in the same run. Gain is the retention change after removing the floor, computed before rounding; brackets give pointwise 95\% paired-bootstrap intervals.}
\label{tab:matched-ridge-controls}
\AppendixTableStyle
\setlength{\tabcolsep}{3pt}
\begin{tabular*}{\linewidth}{@{\extracolsep{\fill}}clrrrr@{}}
\toprule
 & & & \multicolumn{2}{c}{Calibrated} & \\
\cmidrule(lr){4-5}
\shortstack{Exit\\layer} & Readout & \shortstack{No\\calibration} & \shortstack{Original\\floor} & \shortstack{Without\\floor} & \shortstack{Gain (pp)\\{[pointwise 95\% CI]}} \\
\midrule
8 & Native & \makebox[2.4em][r]{0.006}\,\makebox[3.3em][r]{(1.4)} & \makebox[2.4em][r]{0.070}\,\makebox[3.3em][r]{(11.8)} & \makebox[2.4em][r]{0.070}\,\makebox[3.3em][r]{(11.8)} & $+0.00\;[+0.00,\,+0.00]$ \\
 & Content mean & \makebox[2.4em][r]{0.260}\,\makebox[3.3em][r]{(43.2)} & \makebox[2.4em][r]{0.377}\,\makebox[3.3em][r]{(64.2)} & \makebox[2.4em][r]{0.377}\,\makebox[3.3em][r]{(64.2)} & $+0.00\;[+0.00,\,+0.00]$ \\
 & \AttentionSquared{} & \makebox[2.4em][r]{0.004}\,\makebox[3.3em][r]{(0.9)} & \makebox[2.4em][r]{0.041}\,\makebox[3.3em][r]{(6.9)} & \makebox[2.4em][r]{0.189}\,\makebox[3.3em][r]{(32.8)} & $+25.87\;[+23.30,\,+28.54]$ \\
\addlinespace[2pt]
12 & Native & \makebox[2.4em][r]{0.006}\,\makebox[3.3em][r]{(1.6)} & \makebox[2.4em][r]{0.097}\,\makebox[3.3em][r]{(16.7)} & \makebox[2.4em][r]{0.097}\,\makebox[3.3em][r]{(16.7)} & $+0.00\;[+0.00,\,+0.00]$ \\
 & Content mean & \makebox[2.4em][r]{0.293}\,\makebox[3.3em][r]{(49.6)} & \makebox[2.4em][r]{0.399}\,\makebox[3.3em][r]{(69.1)} & \makebox[2.4em][r]{0.399}\,\makebox[3.3em][r]{(69.1)} & $+0.00\;[+0.00,\,+0.00]$ \\
 & \AttentionSquared{} & \makebox[2.4em][r]{0.007}\,\makebox[3.3em][r]{(1.6)} & \makebox[2.4em][r]{0.165}\,\makebox[3.3em][r]{(28.6)} & \makebox[2.4em][r]{0.305}\,\makebox[3.3em][r]{(54.1)} & $+25.52\;[+23.13,\,+27.87]$ \\
\addlinespace[2pt]
22 & Native & \makebox[2.4em][r]{0.010}\,\makebox[3.3em][r]{(2.2)} & \makebox[2.4em][r]{0.197}\,\makebox[3.3em][r]{(32.9)} & \makebox[2.4em][r]{0.197}\,\makebox[3.3em][r]{(32.9)} & $+0.00\;[+0.00,\,+0.00]$ \\
 & Content mean & \makebox[2.4em][r]{0.112}\,\makebox[3.3em][r]{(17.9)} & \makebox[2.4em][r]{0.409}\,\makebox[3.3em][r]{(69.8)} & \makebox[2.4em][r]{0.409}\,\makebox[3.3em][r]{(69.8)} & $+0.00\;[+0.00,\,+0.00]$ \\
 & \AttentionSquared{} & \makebox[2.4em][r]{0.063}\,\makebox[3.3em][r]{(10.7)} & \makebox[2.4em][r]{0.464}\,\makebox[3.3em][r]{(80.3)} & \makebox[2.4em][r]{0.467}\,\makebox[3.3em][r]{(80.7)} & $+0.37\;[+0.08,\,+0.68]$ \\
\addlinespace[2pt]
30 & Native & \makebox[2.4em][r]{0.486}\,\makebox[3.3em][r]{(82.8)} & \makebox[2.4em][r]{0.535}\,\makebox[3.3em][r]{(92.5)} & \makebox[2.4em][r]{0.535}\,\makebox[3.3em][r]{(92.5)} & $+0.00\;[+0.00,\,+0.00]$ \\
 & Content mean & \makebox[2.4em][r]{0.405}\,\makebox[3.3em][r]{(68.5)} & \makebox[2.4em][r]{0.461}\,\makebox[3.3em][r]{(78.8)} & \makebox[2.4em][r]{0.461}\,\makebox[3.3em][r]{(78.8)} & $+0.00\;[+0.00,\,+0.00]$ \\
 & \AttentionSquared{} & \makebox[2.4em][r]{0.365}\,\makebox[3.3em][r]{(62.3)} & \makebox[2.4em][r]{0.540}\,\makebox[3.3em][r]{(93.3)} & \makebox[2.4em][r]{0.540}\,\makebox[3.3em][r]{(93.3)} & $+0.00\;[+0.00,\,+0.00]$ \\
\bottomrule
\end{tabular*}
\end{table}

Removing the floor raises \AttentionSquared{} retention by 25.9 and 25.5~pp at L8 and L12. The change is 0.4~pp at L22; all other entries are unchanged because the floor is inactive. Under either ridge rule, calibrated content mean outperforms \AttentionSquared{} at L8/L12, and this ordering reverses at L22/L30. Thus regularization explains part of the shallow attention gap, while simple aggregation also recovers substantial shallow retrieval evidence.

\subsection{Retrieval gains beyond input embeddings}\label{app:lexical-input-controls}
To measure what contextualization adds, we apply the same MaxSim scorer to input embeddings (L0) and L8/L12 states, retaining the prompted 192-token inputs and token masks. BM25 uses fixed regex tokenization, stopwords and no stemming ($k_1=0.9$, $b=0.4$), on either full text or text decoded from the tokens visible to MaxSim. All methods use the same test queries and full corpora.

\begin{table}[H]\centering\small
\caption{Input-embedding controls with auxiliary lexical references, on the same test queries and full corpora. Cells give nDCG@10; Macro weights datasets equally. Qwen 4B L0 is the embedding lookup before any transformer block. Visible-text BM25 uses the text retained by the MaxSim input mask.}
\label{tab:lexical-input-controls}
\AppendixTableStyle
\begin{tabular*}{\linewidth}{@{\extracolsep{\fill}}lrrrr@{}}
\toprule
Readout or baseline & SciFact & NFCorpus & FiQA & Macro \\
\midrule
Input embeddings (L0 MaxSim) & 0.542 & 0.168 & 0.115 & 0.275 \\
L8 MaxSim & 0.665 & 0.280 & 0.221 & 0.389 \\
L12 MaxSim & 0.681 & 0.322 & 0.262 & 0.422 \\
\midrule
BM25 full text & 0.662 & 0.312 & 0.244 & 0.406 \\
BM25 visible text & 0.561 & 0.155 & 0.203 & 0.306 \\
\bottomrule
\end{tabular*}
\end{table}

L8/L12 MaxSim adds 0.114/0.146 macro nDCG@10 over L0 (pointwise 95\% paired intervals [0.099, 0.128]/[0.130, 0.163]). Input embeddings already support retrieval, and contextual layers add measurable quality. The BM25 rows provide an auxiliary lexical reference.

\paragraph{Mistral token-matching inputs.}\label{app:mistral-shallow}
The L1--L12 token comparison removes the instruction prefix from matching positions and retains the appended EOS. Query and document token vectors are normalized individually; intermediate states precede terminal normalization. Results and uncertainty are summarized in Appendix~\ref{app:shallow-three}.

\Needspace{8\baselineskip}
\subsection{Paired shallow-layer comparisons}\label{app:shallow-three}\label{app:qwen-token-extension}
The three-model comparison uses SciFact, NFCorpus and FiQA, with 240, 258 and 518 test queries. The preceding depth tables contain all MaxSim measurements; the paired comparisons below use the established L8--L12 calibrated results.

\paragraph{Paired uncertainty.}
Intervals use 5,000 paired query resamples within each corpus and fixed full-depth denominators. The simultaneous adjustment retains the full planned family of 24 contrasts per model (12 layers and two competitors), although only the validated L8--L12 comparisons are shown.

\begin{table}[!htbp]\centering\small
\caption{MaxSim minus calibrated single-vector retrieval in nDCG@10 retention percentage points (pp). Positive values favor MaxSim. Intervals are simultaneous 95\% for the recorded recipes.}\label{tab:shallow-three-ci}\label{tab:mistral-prefix-ci}
\AppendixTableStyle\renewcommand{\arraystretch}{1.00}\setlength{\tabcolsep}{3pt}
\begin{tabular*}{\linewidth}{@{\extracolsep{\fill}}lccc@{}}\toprule
Model & Exit layer & \shortstack{MaxSim $-$ calibrated attention\\gain (pp) [95\% interval]} & \shortstack{MaxSim $-$ calibrated native\\gain (pp) [95\% interval]} \\
\midrule
Qwen 4B & 8 & +58.4 [+52.8, +64.1] & +53.5 [+47.9, +59.1] \\
 & 9 & +52.0 [+46.4, +57.7] & +56.8 [+51.1, +62.4] \\
 & 10 & +58.0 [+52.4, +63.6] & +58.2 [+52.6, +63.8] \\
 & 11 & +49.1 [+43.5, +54.7] & +57.1 [+51.5, +62.7] \\
 & 12 & +43.1 [+37.5, +48.8] & +55.2 [+49.6, +60.8] \\
\midrule
Mistral & 8 & +30.1 [+23.9, +36.2] & +42.0 [+35.9, +48.1] \\
 & 9 & +15.4 [+9.3, +21.5] & +39.6 [+33.5, +45.7] \\
 & 10 & +22.0 [+15.9, +28.1] & +36.5 [+30.3, +42.6] \\
 & 11 & -0.7 [-6.8, +5.4] & +28.7 [+22.6, +34.8] \\
 & 12 & -3.6 [-9.7, +2.5] & +27.6 [+21.5, +33.7] \\
\midrule
Qwen 0.6B & 8 & +59.7 [+53.6, +65.8] & +68.4 [+62.3, +74.5] \\
 & 9 & +69.1 [+63.0, +75.2] & +68.7 [+62.7, +74.8] \\
 & 10 & +46.6 [+40.6, +52.7] & +63.4 [+57.4, +69.5] \\
 & 11 & +54.8 [+48.7, +60.9] & +64.8 [+58.7, +70.9] \\
 & 12 & +39.3 [+33.3, +45.4] & +57.2 [+51.1, +63.3] \\
\bottomrule\end{tabular*}\end{table}

MaxSim exceeds both calibrated alternatives at Qwen 4B and 0.6B L8--L12 and Mistral L8--L10 under these simultaneous intervals. At Mistral L11--L12, the contrast with calibrated \AttentionSquared{} is unresolved. These comparisons apply to the stated recipes; the regularization dependence is discussed in Appendix~\ref{app:ridge-floor-note}.

\clearpage
\section{Training, readout controls and retrieval cost}\label{app:added-experiments}

\subsection{Training a separate model for each exit}\label{app:added-training}
We trained the first $\ell$ blocks of each encoder by ranking distillation on MS~MARCO, using 5,200 queries and 5,200 passages from a 32,000-passage pool. Each exit was trained separately for two epochs (1,304 steps). Table~\ref{tab:additional-trained-exits} compares the resulting exit with TRIM at the same depth. The best measured frozen configuration scored higher at all six model--depth combinations on both SciFact and NFCorpus. On Quora, the trained Qwen exits at L12 and L22 scored higher, while Qwen L30 gave similar scores.

\begin{table}[H]\centering\small
\caption{Exit retrieval after MS~MARCO ranking distillation and with frozen TRIM. Values are absolute nDCG@10. Each trained model targets one exit. Each TRIM score is the best evaluated frozen configuration for its exit and dataset.}\label{tab:additional-trained-exits}
\AppendixTableStyle\renewcommand{\arraystretch}{1.05}
\begin{tabular*}{\linewidth}{@{\extracolsep{\fill}}llrrrrrr@{}}\toprule
& & \multicolumn{2}{c}{SciFact} & \multicolumn{2}{c}{NFCorpus} & \multicolumn{2}{c}{Quora}\\
\cmidrule(lr){3-4}\cmidrule(lr){5-6}\cmidrule(lr){7-8}
Model & Exit & Trained & TRIM & Trained & TRIM & Trained & TRIM \\
\midrule
Qwen 4B & L12 & 0.6220 & 0.6985 & 0.3495 & 0.3619 & 0.8237 & 0.7856 \\
Qwen 4B & L22 & 0.6025 & 0.6569 & 0.3408 & 0.3597 & 0.8288 & 0.8162 \\
Qwen 4B & L30 & 0.6985 & 0.7474 & 0.3599 & 0.3972 & 0.8571 & 0.8584 \\
\midrule
Mistral 7B & L8 & 0.3927 & 0.6667 & 0.2058 & 0.3322 & 0.2846 & 0.6599 \\
Mistral 7B & L20 & 0.6071 & 0.7145 & 0.2878 & 0.3778 & 0.7119 & 0.8249 \\
Mistral 7B & L26 & 0.6255 & 0.7197 & 0.2864 & 0.3841 & 0.7244 & 0.8213 \\
\bottomrule\end{tabular*}
\end{table}

On SciFact and NFCorpus, Qwen used MaxSim at L12, calibrated \AttentionSquared{} at L22, and calibrated original pooling at L30. Mistral used content-token MaxSim on both sides at L8. At L20 and L26, its best readout on both datasets pooled content tokens with \AttentionSquared{} on the query and document sides. On SciFact this readout was calibrated with MS~MARCO anchors. On NFCorpus the best score at each depth came from the uncalibrated readout. The six Quora comparisons use the best measured TRIM score at each exit on that dataset.

\paragraph{Effect on the full-depth model.}
We also re-encoded the documents with each trained model and evaluated its final layer. On SciFact, Qwen L36 scored 0.7698 before training and 0.7579, 0.7366 and 0.7245 after training the L12, L22 and L30 exits, respectively. The frozen exits retain the original full-depth encoder and document vectors.

\subsection{Attention weights and the position supplying them}\label{app:added-weight-position}
At a fixed position, we first vary how the weights are assigned. Table~\ref{tab:additional-weight-control} compares uniform weights, the original attention weights and a permutation of those weights over the same content tokens, excluding prompt and special tokens. All maps were fitted on the same unlabeled anchor texts. The shuffled baseline preserves the weights and reassigns them among the content tokens. Scores average three shuffles for that baseline. The original weights give the highest nDCG@10 on both datasets.

\begin{table}[H]\centering\small
\caption{Effect of token weights at Qwen L22 on the same content tokens and full-depth document index. Each readout has its own calibration. Scores are nDCG@10.}\label{tab:additional-weight-control}
\AppendixTableStyle\renewcommand{\arraystretch}{1.05}
\begin{tabular*}{\linewidth}{@{\extracolsep{\fill}}lrrr@{}}\toprule
Dataset & Uniform & Shuffled & \AttentionSquared{} \\
\midrule
SciFact & 0.6585 & 0.5730 & 0.6858 \\
NFCorpus & 0.3145 & 0.2923 & 0.3428 \\
\bottomrule\end{tabular*}
\end{table}

\Needspace{15\baselineskip}
We kept the pooling operation fixed and compared two sources of attention weights, the model's designated pooling position and a randomly selected earlier token. For each input and seed we used the same sampled position across all six layers. Each readout was separately calibrated on the same 5,200 anchors and searched the same full-depth document index. The model's designated position gave higher mean scores in both encoders (Table~\ref{tab:additional-position-control}). An earlier token sees a shorter prefix in these causal models.

\begin{table}[H]\centering\small
\caption{Position supplying the attention weights. Entries are mean nDCG@10 across exits L20--L25 on the full-depth document index. Random-position scores average three seeds.}\label{tab:additional-position-control}
\AppendixTableStyle\renewcommand{\arraystretch}{1.05}
\begin{tabular*}{\linewidth}{@{\extracolsep{\fill}}llrr@{}}\toprule
Model & Dataset & Designated position & Random token position \\
\midrule
Qwen 4B & SciFact & 0.6749 & 0.1698 \\
Qwen 4B & NFCorpus & 0.3424 & 0.0461 \\
\midrule
Mistral 7B & SciFact & 0.6718 & 0.2087 \\
Mistral 7B & NFCorpus & 0.3220 & 0.0494 \\
\bottomrule\end{tabular*}
\end{table}

\subsection{TREC passage retrieval with a lexical baseline}\label{app:added-trec}
Table~\ref{tab:additional-bm25-trec} adds BM25 to the Qwen comparison in Table~\ref{tab:msmarco-scale} using the same judged queries and 8,841,823 passages. BM25 scores complete passage text with $k_1=0.9$, $b=0.4$, lowercased alphanumeric tokens, stopword removal and no stemming. The two L24 readouts each use their own calibration fitted on BEIR anchors and search the full-depth Qwen index. On DL20, using \AttentionSquared{} at L24 raises nDCG@10 from 0.4408 with last-token pooling to 0.6424. BM25 scores 0.5146.

\begin{table}[H]\centering\small
\caption{Full-text BM25 and calibrated Qwen 4B L24 on TREC passage retrieval. Values are nDCG@10, with the percentage of the corresponding full-depth Qwen score in parentheses.}\label{tab:additional-bm25-trec}
\AppendixTableStyle\renewcommand{\arraystretch}{1.05}
\begin{tabular*}{\linewidth}{@{\extracolsep{\fill}}lrrrrr@{}}\toprule
Test & Queries & BM25 & L24 last token & L24 \AttentionSquared{} & L36 reference \\
\midrule
DL19 & 43 & 0.4818 (63.7) & 0.5608 (74.1) & 0.6739 (89.1) & 0.7564 \\
DL20 & 54 & 0.5146 (70.5) & 0.4408 (60.4) & 0.6424 (88.0) & 0.7296 \\
\bottomrule\end{tabular*}
\end{table}

\Needspace{12\baselineskip}
\subsection{End-to-end retrieval against a fixed index}\label{app:added-fixed-time}
We timed 128 queries per dataset in batches of eight on an A100. SciFact and NFCorpus use exact CPU Flat search. Natural Questions (NQ) uses CPU IVF-Flat search over 2,681,468 document vectors with 64 lists probed per query. Table~\ref{tab:additional-fixed-index-time} reports retrieval quality and time on the same queries. Offline index construction and calibration are excluded.

\begin{table}[H]\centering\small
\caption{Fixed query exits against existing Qwen 4B document vectors. Times include query preparation, encoding, transfers, search and sorting. Throughput equals eight queries divided by the mean batch time.}\label{tab:additional-fixed-index-time}
\AppendixTableStyle\renewcommand{\arraystretch}{1.05}
\begin{tabular*}{\linewidth}{@{\extracolsep{\fill}}llrrr@{}}\toprule
Dataset & Query encoder & nDCG@10 & ms/batch & queries/s \\
\midrule
SciFact & L36 original & 0.7711 & 41.87 & 191.1 \\
SciFact & L24 \AttentionSquared{} + cal. & 0.7231 & 30.75 & 260.2 \\
SciFact & L25 \AttentionSquared{} + cal. & 0.7541 & 31.79 & 251.7 \\
\midrule
NFCorpus & L36 original & 0.4325 & 30.05 & 266.2 \\
NFCorpus & L24 \AttentionSquared{} + cal. & 0.3945 & 21.44 & 373.2 \\
NFCorpus & L25 \AttentionSquared{} + cal. & 0.4129 & 22.15 & 361.1 \\
\midrule
NQ & L36 original & 0.6241 & 516.93 & 15.5 \\
NQ & L32 original + cal. & 0.5796 & 508.35 & 15.7 \\
\bottomrule\end{tabular*}
\end{table}

Relative to L36, the calibrated L25 exit retains 97.8\% of nDCG@10 on the timed SciFact sample and 95.5\% on NFCorpus. Mean batch time falls by 24.1\% and 26.3\%, and throughput rises by 31.7\% and 35.7\%, respectively. Of the 128 SciFact queries, 21 scored lower at L25, 95 tied and 12 improved. At L24, the corresponding counts were 31, 82 and 15. On NQ, index search accounts for 482.74 of 516.93\,ms per full-depth batch and 477.44 of 508.35\,ms at L32. Batch time and throughput each improve by about 1.7\%.

\subsection{Token matching and single-vector scoring cost}\label{app:added-maxsim-cost}
We compared mean pooling with MaxSim on the same corpus and queries, with both encoders exiting at the indicated layer and no fitted calibration. Queries used the retrieval instruction and documents were unprompted. Both readouts used content tokens with an input limit of 192 tokens. The timing set contains 240 queries and 5,183 documents on SciFact and 258 queries and 3,633 documents on NFCorpus. The A100 cost test used a query batch size of one, FP32 mean-vector scoring, and FP16 token scoring with FP32 aggregation for MaxSim. Document vectors were prepared offline.

\begin{table}[H]\centering\small
\caption{Exhaustive retrieval with Qwen 4B at a matched query and document depth. Score time includes sorting. Total time is the sum of input preparation, query encoding and scoring, in milliseconds per query.}\label{tab:additional-maxsim-cost}
\AppendixTableStyle\renewcommand{\arraystretch}{1.05}
\begin{tabular*}{\linewidth}{@{\extracolsep{\fill}}lllrrr@{}}\toprule
Dataset & Exit & Readout & nDCG@10 & Score time & Total time \\
\midrule
SciFact & L8 & Content mean & 0.0430 & 1.13 & 7.57 \\
SciFact & L8 & MaxSim & 0.6587 & 16.16 & 22.60 \\
SciFact & L22 & Content mean & 0.0924 & 1.15 & 17.12 \\
SciFact & L36 & Content mean & 0.6590 & 1.00 & 17.02 \\
\midrule
NFCorpus & L8 & Content mean & 0.0937 & 0.84 & 7.33 \\
NFCorpus & L8 & MaxSim & 0.3095 & 10.54 & 17.04 \\
NFCorpus & L22 & Content mean & 0.0718 & 0.82 & 16.04 \\
\bottomrule\end{tabular*}
\end{table}

On SciFact, L8 MaxSim reached 0.6587 nDCG@10 versus 0.6590 for L36 content mean, at a cost of 22.60 versus 17.02\,ms per query. On NFCorpus, L8 MaxSim scored 0.3095 in 17.04\,ms, compared with 0.0718 in 16.04\,ms for L22 content mean. The additional matching time therefore buys higher quality than the deeper mean-pooled baseline on NFCorpus.

\paragraph{Matching the bilateral input template.}
A separate L8 quality control gave both queries and documents the query-style instruction used in the bilateral study. Content mean and MaxSim shared the same BF16 forward pass and content-token mask, and both used FP32 scoring without calibration. Across 240 SciFact queries, content mean scored 0.4989 and MaxSim scored 0.6491. Across 258 NFCorpus queries, the scores were 0.2089 and 0.2943, respectively. Table~\ref{tab:additional-maxsim-cost} reports timing for its own input and scoring settings.

\end{document}